\documentclass[10pt,a4paper,reqno]{amsart}

\usepackage[utf8]{inputenc}
\usepackage[T1]{fontenc}
\IfFileExists{libertine.sty}{%
  \usepackage{libertine}
  \usepackage[libertine]{newtxmath}
}{%
  \usepackage{mathpazo}
  \usepackage{amssymb}
}
\usepackage{microtype}
\usepackage[a4paper,textwidth=15cm,textheight=23cm,hcentering,vmarginratio=1:1]{geometry}
\usepackage{amsthm}
\usepackage{mathtools}
\usepackage{thmtools}
\usepackage{booktabs}
\usepackage{longtable}
\usepackage{array}
\usepackage{enumitem}
\usepackage{xcolor}
\usepackage{tikz}
\usepackage[colorlinks=true,linkcolor=blue!60!black,citecolor=green!40!black,urlcolor=blue!60!black]{hyperref}
\usepackage[capitalise,noabbrev]{cleveref}

\declaretheorem[style=plain,numberwithin=section,name=Theorem]{theorem}
\declaretheorem[style=plain,sibling=theorem,name=Proposition]{proposition}
\declaretheorem[style=plain,sibling=theorem,name=Lemma]{lemma}
\declaretheorem[style=plain,sibling=theorem,name=Corollary]{corollary}
\declaretheorem[style=plain,sibling=theorem,name=Conjecture]{conjecture}
\declaretheorem[style=definition,sibling=theorem,name=Definition]{definition}
\declaretheorem[style=definition,sibling=theorem,name=Convention]{convention}
\declaretheorem[style=remark,sibling=theorem,name=Remark]{remark}

\numberwithin{equation}{section}

\newcommand{\g}{\mathfrak{g}}
\newcommand{\rk}{r}

\newcommand{\I}{\mathcal{I}}
\newcommand{\PE}{\operatorname{PE}}
\newcommand{\Tr}{\operatorname{Tr}}

\newcommand{\Zinst}{Z^{G}_{\mathrm{inst}}}
\newcommand{\astar}{a_{*}}

\makeatletter
\renewcommand\paragraph{\@startsection{paragraph}{4}{\z@}{.5\linespacing\@plus.7\linespacing}{-.5em}{\normalfont\bfseries}}
\makeatother
\newcommand{\citeloc}[2]{\cite{#2}}

\newcommand{\PaperII}[1]{\cite{BullimoreMouland2026II}}

\title[The Exact M5-brane Index I]{The Exact M5-brane Index I: Instanton Formula}
\author{Mathew Bullimore}
\address{Department of Mathematical Sciences, Durham University, Durham DH1 3LE, UK}
\email{mathew.r.bullimore@durham.ac.uk}
\author{Rishi Mouland}
\address{Abdus Salam Centre for Theoretical Physics, Imperial College London, London SW7 2AZ, UK}
\email{r.mouland@imperial.ac.uk}
\date{\today}

\begin{document}

\begin{abstract}
We propose an exact formula for the superconformal index on $S^1\times S^5$ of the 6d $\mathcal N=(2,0)$ theory on
$N$ M5-branes, that is the theory of type $A_{N-1}$ together with a free tensor multiplet, for every $N$ and generic
fugacities. The formula is an elementary prefactor times a sum over sequences of $N$ nested Young diagrams, each
weighted by an explicit rational function of the
fugacities. It involves no Coulomb branch integral and no sum over fluxes. The sum is the instanton part of the
partition function of the 5d $\mathcal N=1^*$ $U(N)$ theory at a single point of its Coulomb branch. The formula is a
conjecture. We motivate it by a physical argument, with one step open: the $(2,0)$ theory is reduced on a circle that
shrinks on a codimension-two locus, where a principal Nahm pole fixes the Coulomb branch parameters. We prove the
formula for $N=1$. We prove that it reproduces the supergravity index on AdS$_7\times S^4$ as $N\to\infty$ and, for
every $N$, three of the six chiral algebra limits and three of the six twisted limits; the other three of each are
checked at small $N$. For $N\le5$ it agrees to high order with the known single-giant terms of the giant graviton
expansion, and, under further assumptions, a bootstrap of the multi-giant terms extends the agreement. It passes
direct tests of the $S_3\times\mathbb Z_2$ symmetry of the index, most of which is hidden in the formula, for
$N\le4$. For $N\le8$ it decomposes to high order into superconformal multiplets, which tests the symmetry again.
\end{abstract}

\maketitle

\setcounter{tocdepth}{1}
\tableofcontents

\section{Introduction}
\label{sec:intro}

The superconformal index of the 6d $\mathcal N=(2,0)$ theory on $S^1\times S^5$ counts the protected states of the theory on
$N$ M5-branes. It is known in closed form for a single free tensor multiplet \cite{BhattacharyaBhattacharyyaMinwallaRaju2008},
and for general $N$ in several limits: the chiral-algebra limits, where it is the vacuum character of a $W$-algebra
\cite{BeemRastellivanRees2014}; the large-$N$ limit, where it is the index of supergravity on $AdS_7\times S^4$
\cite{BhattacharyaBhattacharyyaMinwallaRaju2008}; and order by order in the giant-graviton expansion
\cite{AraiFujiwaraImamuraMoriYokoyama2020,GaiottoLee2021,Imamura2022,HayashiNosakaOkazaki2024}. Localisation of 5d maximally
supersymmetric Yang--Mills theory expresses the full index as an integral over the Coulomb branch of products of three
Nekrasov partition functions on $S^5$ \cite{KimKim2012,KimKimKim2012,LockhartVafa2012,HaghighatIqbalKozcazLockhartVafa2013},
or as a sum over fluxes on $\mathbb{CP}^2$ \cite{KimKimKimLee2013}; neither has been evaluated in general. Here we propose
a formula that evaluates the index at finite $N$: a single Nekrasov function at a special point, with no integral or flux
sum.

\paragraph{The formula.}
The index is $\I=\Tr\,(-1)^F\,t^{\,2E-R_1-R_2}\,u^{R_1-R_2}\,z_1^{J_1}z_2^{J_2}z_3^{J_3}$ with $z_1z_2z_3=1$, and it is
invariant under the $S_3$ permuting the $z_a$ and the $\mathbb Z_2$ inverting $u$. In the letters $p_1=t^2z_1$,
$p_2=t^2z_2$, $Q=t^2z_3$ and $x=t^3u$ (\Cref{sec:conventions}), we propose that the
index of the $A_{N-1}$ theory together with one free tensor multiplet is (\Cref{conj:main})
\begin{equation*}
  \I_{U(N)}=\PE\Big[\frac{x-p_1p_2}{(1-p_1)(1-p_2)}\sum_{n=0}^{N-1}x^n\Big]\sum_{Y_1\subseteq\cdots\subseteq Y_N}Q^{|Y|}
  \prod_{i,j=1}^N\prod_{s\in Y_i}
  \frac{\big(1-X/x\big)\big(1-X\,x/(p_1p_2)\big)}{\big(1-X\big)\big(1-X/(p_1p_2)\big)},
\end{equation*}
with $X=x^{\,i-j}\,p_1^{-L_{Y_j}(s)}\,p_2^{A_{Y_i}(s)+1}$ built from arms and legs. The sum runs over nested chains of $N$
Young diagrams, equivalently over plane partitions of height at most $N$, and every term is an explicit rational
function. To reach order $t^D$ only chains with at most $(D-1)/2$ boxes are needed (\Cref{prop:degree}), so the formula
is as explicit at $N=8$ as at $N=2$. The form of the formula suggests an extension to types $D$ and $E$ and to twists by outer automorphisms
(\Cref{sec:status}), which will be explored elsewhere.

\paragraph{Evidence.}
\Cref{tab:evidence} lists what we prove about the formula and what we check. Four points stand out.
\begin{itemize}
  \item \emph{The chiral algebra.} At $x=p_1p_2$ every weight equals $1$, and the sum is MacMahon's count of plane
        partitions of height at most $N$, $\prod_n(1-Q^n)^{-\min(n,N)}$: the vacuum character of $W_{\mathfrak{gl}(N)}$
        (\Cref{prop:inst-W}).
  \item \emph{Large $N$.} As $N\to\infty$ the formula converges, order by order in $t$, to the index of supergravity on
        $AdS_7\times S^4$ (\Cref{thm:sugra}). The weights become those of the K-theoretic Donaldson--Thomas
        vertex of $\mathbb C^3$, whose sum is known in closed form \cite{Nekrasov2005,Okounkov2015}.
  \item \emph{Finite $N$.} For $N=2,\dots,5$ the formula agrees through $t^{6N+8}$ with the single-giant expansion of
        \cite{AraiFujiwaraImamuraMoriYokoyama2020}, a comparison that involves no assumption of ours. A bootstrap of
        the multi-giant terms, under the assumptions of \Cref{app:bootstrap}, extends the agreement to $t^{6N+20}$:
        $t^{50}$ for $N=5$ (\Cref{sec:gg-comparison}).
  \item \emph{Symmetry and multiplets.} The formula singles out one of three planes and one of two R-symmetry Cartans,
        so the $S_3\times\mathbb Z_2$ symmetry of the index is not manifest. It holds in every test: directly for
        $N\le4$, and through the multiplet fits for $N\le8$ (\Cref{sec:symmetry}). To the orders checked, the formula
        decomposes into characters of $\mathfrak{osp}(8^*|4)$ multiplets, sorted by the instanton number at which
        they first appear. The one-instanton term has a closed form for every $N$, which, given the decomposition, is
        an explicit tower of multiplets (\Cref{sec:multiplets}).
\end{itemize}

\begin{table}[h]
\centering
\small
\begin{tabular}{@{}ll@{}}
\toprule
\emph{Proved, for the right-hand side of the formula} & \\
\midrule
$N=1$: the free tensor multiplet & exact \\
coefficients are Laurent polynomials (\Cref{prop:degree-zero}) & every $N$ \\
large $N$: supergravity on $AdS_7\times S^4$ (\Cref{thm:sugra}) & order by order in $t$ \\
chiral algebra at $x=p_1,\ p_2,\ p_1p_2$ (\Cref{prop:perturbative,prop:inst-W}) & every $N$ \\
closed form on the slice $p_2=0$, as predicted by $p_2\leftrightarrow Q$ (\Cref{prop:slice}) & every $N$ \\
half-BPS and twisted limits keeping $x$ (\Cref{cor:twisted}) & every $N$ \\
symmetry $p_1\leftrightarrow p_2$ (\Cref{prop:tau1}) & every $N$ \\
\midrule
\emph{Checked order by order} & \\
\midrule
chiral algebra at $x=Q,\ p_1Q,\ p_2Q$ & $N=2,3,4$ through $q^{9},q^7,q^5$ \\
twisted limits keeping $y$ & $N=2,\dots,5$ through $t^{42},t^{38},t^{34},t^{28}$ \\
leading correction to supergravity \eqref{eq:leading-finite-N} & $N\le10$ \\
$S_3\times\mathbb Z_2$ symmetry, direct tests & $N=2,3,4$ through $t^{32},t^{38},t^{20}$ \\
multiplet fits: only invariant characters, only $\mu_3\ge0$ (\Cref{conj:FN}) & $N\le4$ through $t^{50}$; $N\le8$ through $t^{38}$ \\
single-giant expansion \cite{AraiFujiwaraImamuraMoriYokoyama2020} & $N=2,\dots,5$ through $t^{6N+8}$ \\
giant-graviton bootstrap, assumptions (G1)--(G7) (\Cref{app:bootstrap}) & $N=2,\dots,5$ through $t^{6N+20}$ \\
$\mathbb{CP}^2$ brackets of \cite{KimKimKimLee2013} & $U(2)$, $d\le3$ \\
\bottomrule
\end{tabular}
\caption{The evidence for \Cref{conj:main}. Checks are in exact arithmetic or at random points modulo primes
(\Cref{app:data}). The multiplet fits do not assume the symmetry.}
\label{tab:evidence}
\end{table}

\paragraph{Origin.}
The summand is that of the 5d $\mathcal N=1^*$ $U(N)$ instanton partition function on $\mathbb R^4\times S^1$ at the point
$v_i/v_j=x^{i-j}$ of its Coulomb branch, where the adjoint hypermultiplet becomes massless along the principal nilpotent;
there every tuple of diagrams that is not a nested chain drops out, by a known mechanism (\Cref{sec:nesting}). We give a physical derivation
of the formula by reducing the $(2,0)$ theory on the circle generated by $J_3+R_2$ (\Cref{sec:instantons}). A conformal map sends its fixed
locus $S^1\times S^3$ to the boundary of $\mathrm{AdS}_5$, and the reduced theory sees the fugacities of the index
itself, not their modular transforms as on $S^5$. The boundary condition is the principal Nahm pole of
\cite{Witten2011}: it fixes the Coulomb parameters at $v_i/v_j=x^{i-j}$, so there is no integral, selects the nested
chains and, modulo one step, accounts for the prefactor. The three choices of plane and two of R-symmetry twist give six such reductions, whose agreement is the hidden
symmetry. In the ultra-spinning limit the same instanton function appears integrated over its Coulomb branch
\cite{KimKimKohLeeLee2011,DoreyMouland2023}; here it is evaluated at a single point.

\paragraph{Status.}
The formula is a conjecture. Its derivation is a physics argument resting on four assumptions, (L0)--(L3) of
\Cref{sec:instantons}: that 5d SYM captures the index, which is the standing assumption of the $S^5$ and
$\mathbb{CP}^2$ computations, and three on localisation on thermal $\mathrm{AdS}_5$. One step is open: the contribution
of the modes made massive by the Nahm pole (\Cref{sec:pert-factor}). The symmetry beyond $p_1\leftrightarrow p_2$ and
the multiplet decomposition are also conjectural.

\paragraph{Other approaches.}
For $U(2)$ the formula supplies the $d=4$ bracket of the $\mathbb{CP}^2$ computation, where the contour prescription of
\cite{KimKimKimLee2013}, as we read and implement it, does not give a Laurent polynomial. It is also the natural target
of a modular identity for the $S^5$ computation, which holds for $N=1$ (\Cref{sec:other}).

\paragraph{Plan.}
\Cref{sec:conventions} sets up the index. \Cref{sec:formula} states the formula, tests it against the symmetries and
limits of the index, proves that its large-$N$ limit is the supergravity index, and decomposes it into multiplets.
\Cref{sec:instantons} gives its physical derivation from a principal Nahm pole, and \Cref{sec:other} compares it with the giant-graviton
expansion and with localisation on $\mathbb{CP}^2$ and $S^5$. In a companion paper \PaperII{sec:intro2} we extend the
sum to plane partitions of every height, which gives a single function $\Phi(X)$ whose value at $X=x^N$ is the formula
for every $N$, and relate its $N$-dependence to giant gravitons. The results of this paper and of its companions
were announced in \cite{BullimoreMouland2026S}.

\section{The index}
\label{sec:conventions}

\subsection{The superconformal index}

The bosonic subalgebra of $\mathfrak{osp}(8^*|4)$ contains the energy $E$, or equivalently
the scaling dimension, the Cartan generators $J_1,J_2,J_3$ of $\mathfrak{so}(6)$ rotating
$S^5\subset\mathbb R^6$, and the Cartan generators $R_1,R_2$ of the $\mathfrak{so}(5)_R$
R-symmetry. We choose a supercharge $\mathcal Q$ with charges
\begin{equation}
  (E;J_1,J_2,J_3;R_1,R_2) = \big(\tfrac12;-\tfrac12,-\tfrac12,-\tfrac12;\tfrac12,\tfrac12\big),
\end{equation}
and take $(-1)^F=e^{2\pi i J_1}$. The Cartan combinations that commute with $\mathcal Q$ and
$\mathcal Q^\dagger$ are spanned by $\{\mathcal Q,\mathcal Q^\dagger\}$, $2E-(R_1+R_2)$, $R_1-R_2$, $J_1-J_3$ and
$J_2-J_3$. These are the combinations that appear in the index below.

\begin{definition}[Superconformal index]
\label{def:index}
\begin{equation}
\label{eq:index-grading}
  \I = \Tr\,(-1)^F\,
  t^{\,2E-(R_1+R_2)}\,u^{R_1-R_2}\,z_1^{J_1}z_2^{J_2}z_3^{J_3},
  \qquad z_1z_2z_3=1 ,
\end{equation}
where the trace is over states in radial quantisation that saturate the BPS bound
\begin{equation}
  \{\mathcal Q,\mathcal Q^\dagger\} = E - 2(R_1+R_2) - (J_1+J_2+J_3) \ge 0 .
\end{equation}
\end{definition}

\begin{convention}[Letters]
\label{conv:letters}
We express everything in four letters
\begin{equation}
  p_1=t^2z_1,\qquad p_2=t^2z_2,\qquad Q=t^2z_3,\qquad x=t^3u,
\end{equation}
together with
\begin{equation}
  y=t^3u^{-1}=\frac{p_1p_2Q}{x}.
\end{equation}
The letters have $t$-degrees $2,2,2,3$, so any plethystic
exponential of a series in the letters with no constant term is a formal power series in $t$.
\end{convention}

\begin{remark}[Symmetries]
\label{rem:symmetries}
The index is invariant under the part of the Weyl group of $\mathfrak{so}(6)\oplus\mathfrak{so}(5)_R$
that commutes with $\mathcal Q$. This is the group $S_3\times\mathbb Z_2$,
the Weyl group of the commutant $\mathfrak{su}(3)\oplus\mathfrak{su}(2)_R$ of $\mathcal Q$. Writing $p_3:=Q$ when
treating the three letters on an equal footing:
\begin{itemize}
  \item $S_3$ permutes
        $(z_1,z_2,z_3)$ at fixed $t,u$. Equivalently, it permutes $(p_1,p_2,p_3)$ at fixed $x$.
  \item $\mathbb Z_2$ acts as $u\mapsto 1/u$ at
        fixed $t,z_i$. Equivalently, it acts as $x\leftrightarrow y$ at fixed $p_1,p_2,p_3$.
\end{itemize}
\end{remark}

\subsection{The free tensor multiplet}

\begin{definition}
The single-letter index of the abelian $(2,0)$ tensor multiplet \cite{BhattacharyaBhattacharyyaMinwallaRaju2008} is
\begin{equation}
\label{eq:f1}
  f = \frac{x + y - p_1Q - p_2Q - p_1p_2 + p_1p_2Q}{(1-p_1)(1-p_2)(1-Q)},
\end{equation}
and the index of the free theory is $\I_{U(1)}=\PE[f]$.
\end{definition}

\subsection{Superconformal multiplets}
\label{sec:multiplet-conventions}

Unitary multiplets of $\mathfrak{osp}(8^*|4)$ are labelled, following \cite{CordovaDumitrescuIntriligator2016},
as $\mathcal X[d_1,d_2,d_3]^{[a,b]}$, where $\mathcal X\in\{\mathcal L,\mathcal A,\mathcal B,\mathcal C,\mathcal D\}$
is the shortening type, $[d_1,d_2,d_3]$ are the $\mathfrak{so}(6)$ Dynkin labels of the superconformal primary, and
$[a,b]$ its $\mathfrak{so}(5)_R$ Dynkin labels. We order the $\mathfrak{so}(6)$ labels as for $D_3$, with $d_1$ the vector
node; in the $\mathfrak{su}(4)$ labels $[j_1,j_2,j_3]$ of \cite{CordovaDumitrescuIntriligator2016},
$[d_1,d_2,d_3]=[j_2,j_1,j_3]$. We write $\mathcal D[k,0]$ for $\mathcal D[0,0,0]^{[k,0]}$, the half-BPS multiplets. $\mathcal D[1,0]$ is the free
tensor multiplet, and for $k\ge2$ the superconformal primary of $\mathcal D[k,0]$ is a Casimir of degree $k$ in the
scalars.

The index of a long multiplet vanishes. At the unitarity bound a long multiplet decomposes into short multiplets
whose indices cancel \cite{CordovaDumitrescuIntriligator2016}. The index therefore sees only recombination classes:
sets of short multiplets connected by such decompositions, whose indices agree up to sign. We label a class by a chosen
representative, and write $\chi_{\mathcal X}$ for the contribution of a multiplet $\mathcal X$ to the index. All the
characters below can be expressed as
\begin{equation}
\label{eq:chi-N}
  \chi_{\mathcal X}=\frac{N_{\mathcal X}}{(1-p_1)(1-p_2)(1-p_3)} ,
\end{equation}
with $N_{\mathcal X}$ a Laurent polynomial in the letters: the derivatives that survive on the BPS locus have letters
$p_1,p_2,p_3$. We write $e_1,e_2,e_3$ for the elementary symmetric polynomials of $(p_1,p_2,p_3)$, so that $e_3=xy$, and
\begin{equation}
\label{eq:chars}
  \chi_n(x,y)=\frac{x^{n+1}-y^{\,n+1}}{x-y}
\end{equation}
for the $\mathfrak{su}(2)_R$ character of spin $n/2$ weighted by $(xy)^{n/2}$.

\begin{proposition}[Half-BPS characters]
\label{prop:halfbps}
For $k\ge1$,
\begin{equation}
\label{eq:ND}
\begin{aligned}
  N_{\mathcal D[k,0]}&=\frac{x^{k+1}\prod_{a}(1-y/p_a)-y^{\,k+1}\prod_a(1-x/p_a)}{x-y}\\
  &=\frac{x^{k-2}\prod_{a<b}(x-p_ap_b)-y^{\,k-2}\prod_{a<b}(y-p_ap_b)}{x-y}.
\end{aligned}
\end{equation}
In particular $N_{\mathcal D[1,0]}=x+y-e_2+e_3$, so that $\chi_{\mathcal D[1,0]}=f$.
\end{proposition}

The proof is in \Cref{app:characters}. The two forms in \eqref{eq:ND} agree because $y/p_a=p_bp_c/x$ for
$\{a,b,c\}=\{1,2,3\}$. The characters of the other multiplets that appear in the index are given in \Cref{sec:characters}.

\section{The formula}
\label{sec:formula}

\subsection{Statement of the formula}
\label{sec:nested}
\label{sec:free}

The formula involves the $Q^0$ part of the free tensor letter,
\begin{equation}
\label{eq:F0}
  f_0 = f\big|_{Q=0} = \frac{x-p_1p_2}{(1-p_1)(1-p_2)}.
\end{equation}
For a box $s=(r,c)$ and a Young diagram $Y$ with row lengths $\lambda$ and column lengths $\lambda'$, set
$A_Y(s)=\lambda_r-c$ and $L_Y(s)=\lambda'_c-r$, the arm and leg of $s$ with respect to $Y$. They may be negative
if $s\notin Y$. A nested chain of length $N$ is a sequence of Young diagrams
$Y=(Y_1\subseteq Y_2\subseteq\cdots\subseteq Y_N)$, and $|Y|=\sum_i|Y_i|$.

\begin{conjecture}
\label{conj:main}
For every $N\ge1$, the superconformal index of the 6d $(2,0)$ theory of type $A_{N-1}$ together with one free
tensor multiplet is
\begin{equation}
\label{eq:main}
  \boxed{\;
  \I_{U(N)}=\PE\Big[f_0\sum_{n=0}^{N-1}x^n\Big]\sum_{Y_1\subseteq\cdots\subseteq Y_N}Q^{|Y|}\,w(Y)
  \;}
\end{equation}
with weight
\begin{equation}
\label{eq:wY}
  w(Y)=\prod_{i,j=1}^N\prod_{s\in Y_i}
  \frac{\big(1-X_{ij}(s)/x\big)\big(1-X_{ij}(s)\,x/(p_1p_2)\big)}
       {\big(1-X_{ij}(s)\big)\big(1-X_{ij}(s)/(p_1p_2)\big)},
\end{equation}
where
\begin{equation}
\label{eq:Xprincipal}
  X_{ij}(s) = x^{\,i-j}\,p_1^{-L_{Y_j}(s)}\,p_2^{A_{Y_i}(s)+1},\qquad s\in Y_i .
\end{equation}
\end{conjecture}

From now on $\I_{U(N)}$ denotes the right-hand side of \eqref{eq:main}, and we write $\mathcal Z_N=\sum_YQ^{|Y|}w(Y)$ for
the sum over chains; its origin as an instanton sum is the subject of \Cref{sec:instantons}.

For $N=1$ the chains are single diagrams, and the sum is known in closed form
\cite{CarlssonNekrasovOkounkov2013}:
\begin{equation}
\label{eq:ZN1}
  \mathcal Z_1 = \PE\Big[\frac{Q\,(x-p_1)(x-p_2)}{x\,(1-p_1)(1-p_2)(1-Q)}\Big],
\end{equation}
so $\PE[f_0]\,\mathcal Z_1=\PE[f]$, and \Cref{conj:main} holds for $N=1$. For every $N$ the first term of the sum, the
weight of a single box, is
\begin{equation}
\label{eq:Z1}
  [Q^1]\,\mathcal Z_N=\frac{(x-p_1)(x-p_2)(1-p_1p_2)(1-x^N)}{x(1-p_1)(1-p_2)(1-x)(1-x^{N-1}p_1p_2)} ,
\end{equation}
in which $N$ enters only through $x^N$.

For $N\ge2$, $\I_{U(N)}$ includes the free tensor multiplet of the centre of mass, and we write
$\I_{A_{N-1}}=\I_{U(N)}/\I_{U(1)}$ for the index of the $(2,0)$ theory of type $A_{N-1}$ alone.

\paragraph{The expansion in $t$.}
The sum over chains is a power series in $Q$ whose coefficients are rational functions of $p_1,p_2,x$. It is also a
power series in $t$, as the index must be.

\begin{lemma}
\label{lem:nopoles}
For every nested chain, no factor of $w(Y)$ vanishes. So $w(Y)$ is a well-defined, non-zero rational function of
$p_1,p_2,x$.
\end{lemma}

\begin{proposition}[Lowest degree]
\label{prop:degree}
Let $Y$ be a nested chain with $|Y|=k\ge1$. Expanded in $t$, the term $Q^kw(Y)$ starts at exactly $t^{2k+c(Y)}$, where
\begin{equation*}
  c(Y)=\#\big\{(i,j,s):\ s\in Y_i,\ \big|3(i-j)+2\big(A_{Y_i}(s)-L_{Y_j}(s)\big)\big|\le1\big\}\ \ge1 .
\end{equation*}
In particular the $Q^k$ term of $\mathcal Z_N$ has no terms below $t^{2k+1}$.
\end{proposition}

The proofs are in \Cref{app:expansion}. So to reach $t^D$ the sum over chains can be truncated at $k\le(D-1)/2$; every
statement of this paper made order by order in $t$ uses this. Each coefficient of the $t$-expansion is a rational function of $(u,z_1,z_2)$,
which must be a Laurent polynomial if \eqref{eq:main} is the index. Single chains have poles at monomials of $t$-degree
zero, such as $z_1=z_2$; they cancel in the sum over chains with $|Y|=k$, for every $N$ (\Cref{prop:degree-zero}).

\subsection{Symmetry}
\label{sec:symmetry}

By \Cref{rem:symmetries} the index is invariant under $S_3\times\mathbb Z_2$, which is generated by
\begin{equation}
  \tau_1:\ p_1\leftrightarrow p_2,\qquad
  \tau_2:\ p_2\leftrightarrow Q,\qquad
  \iota:\ x\leftrightarrow y .
\end{equation}
The formula singles out $Q$ and $x$, so this symmetry is not manifest. For $N=1$ one sees how it is nevertheless
restored. By \eqref{eq:ZN1}, the formula splits the invariant letter $f$ into a perturbative and an instanton letter,
\begin{equation}
\label{eq:f-split}
  f=f_0+\frac{Q\,(x-p_1)(x-p_2)}{x\,(1-p_1)(1-p_2)(1-Q)} .
\end{equation}
Each term is invariant under $\tau_1$, and neither under $\tau_2$ or $\iota$: the $y$-dependence of $f$ comes entirely
from the instanton letter. Invariance under $\tau_2$ and $\iota$ is thus a relation between the prefactor and the sum over
chains.

\begin{conjecture}
\label{conj:symmetry}
For every $N\ge1$, $\I_{U(N)}$ is invariant under $S_3\times\mathbb Z_2$.
\end{conjecture}

Invariance under $\tau_1$ holds separately for the prefactor and the sum over chains (\Cref{sec:tau1}). For $\tau_2$
and $\iota$ we have an all-orders result on the slice $p_2=0$ (\Cref{sec:slice}) and tests order by order in $t$
(\Cref{sec:sym-tests}).

\subsubsection{Invariance under \texorpdfstring{$\tau_1$}{tau1}}
\label{sec:tau1}

The prefactor of \eqref{eq:main} is symmetric in $p_1,p_2$. On the sum over chains, $\tau_1$ is realised by
transposing every diagram.

\begin{proposition}
\label{prop:tau1}
For every nested chain $Y$, with $Y^T=(Y_1^T\subseteq\cdots\subseteq Y_N^T)$,
\begin{equation*}
  w(Y^T)=\tau_1w(Y).
\end{equation*}
In particular $\mathcal Z_N$, and so $\I_{U(N)}$, is invariant under $\tau_1$.
\end{proposition}

The proof, in \Cref{app:tau1}, uses that the four factors of \eqref{eq:wY} are unchanged when $X_{ij}(s)$ is replaced
by $p_1p_2/X_{ij}(s)$, and an identity for arms and legs (\Cref{lem:armleg}).

\subsubsection{The slice \texorpdfstring{$p_2=0$}{p2=0}}
\label{sec:slice}

The sum over chains is $1$ at $Q=0$, so there the formula is its prefactor. Since $\tau_2$ exchanges $p_2$ and $Q$, the
symmetry predicts a closed form at $p_2=0$, to all orders in $Q$:

\begin{proposition}
\label{prop:slice}
For every $N$,
\begin{equation}
\label{eq:slice}
  \I_{U(N)}\big|_{p_2=0}=\PE\Big[\frac{x-p_1Q}{(1-p_1)(1-Q)}\sum_{n=0}^{N-1}x^n\Big].
\end{equation}
\end{proposition}

The right-hand side of \eqref{eq:slice} is the prefactor of \eqref{eq:main} with $p_2$ replaced by $Q$. So the formula
is invariant under $\tau_2$ on the slice $p_2=0$, and, by $\tau_1$, on the slice $p_1=0$. On the slice it is also
invariant under $p_1\leftrightarrow Q$.

The proof, in \Cref{app:slice}, uses the instanton sum of \Cref{sec:instantons}, of which $\mathcal Z_N$ is a
specialisation of the Coulomb parameters. At $p_2=0$ the instanton sum does not depend on these parameters, and in a
limit of them it factorises into $N$ sums over single Young diagrams, each summed by the $q$-binomial theorem.

\subsubsection{Tests order by order}
\label{sec:sym-tests}

We have tested \Cref{conj:symmetry} order by order in $t$, in three ways (\Cref{tab:sym-tests} in \Cref{app:data}).
\begin{enumerate}[label=(\roman*)]
  \item We compare $\I_{U(N)}$ with its images under all twelve elements of $S_3\times\mathbb Z_2$, at random points
        modulo primes: $N=2,3$ through $t^{32},t^{38}$.
  \item We compare $\I_{U(N)}$ with its images under $\tau_2$ and $\iota$ in exact rational arithmetic: $N=2,3,4$
        through $t^{30},t^{24},t^{20}$.
  \item The decompositions of \Cref{sec:multiplets} fit the formula by $S_3\times\mathbb Z_2$-invariant characters, at
        many more random points than there are characters, without assuming the symmetry. A non-invariant term would
        make the linear system inconsistent; none does, for $N\le4$ through $t^{50}$ and $N\le8$ through $t^{38}$.
\end{enumerate}
Every test passes. As a control, for $N=2$ omitting the sum over chains breaks $\tau_2$ at order $t^4$ and $\iota$ at
order $t^3$.

\subsection{Limits}
\label{sec:limits}

We treat the chiral-algebra limits and the twisted limits, which include the half-BPS limit. Their common origin in
the multiplet structure is \eqref{eq:Psi-zero}.

\subsubsection{Chiral-algebra limits}
\label{sec:chiral}

The $A_{N-1}$ theory has a protected chiral algebra, the $W_N$ algebra \cite{BeemRastellivanRees2014}; with the free tensor
multiplet, whose chiral algebra is a Heisenberg algebra, this is $W_{\mathfrak{gl}(N)}$, with vacuum character
\begin{equation}
\label{eq:chiW}
  \chi_{W_{\mathfrak{gl}(N)}}(q)=\PE\Big[\sum_{k=1}^N\frac{q^{k}}{1-q}\Big]
  =\prod_{n\ge1}\frac{1}{(1-q^n)^{\min(n,N)}}.
\end{equation}

The index should reduce to \eqref{eq:chiW} when the scalar letter $x$, or its Weyl image $y$,
equals one of $p_1,p_2,Q$. These are six specialisations, each with a chiral variable $q$:
\begin{equation}
  x=q\quad\text{or}\quad y=q,\qquad q\in\{p_1,p_2,Q\}.
\end{equation}
Write $\mathbb R^6=\mathbb C_1\times\mathbb C_2\times\mathbb C_3$, with $J_a$ rotating $\mathbb C_a$, so that $p_1,p_2,Q$
are the letters of the holomorphic derivatives along $\mathbb C_1,\mathbb C_2,\mathbb C_3$. Each limit identifies a
scalar with the derivative along one plane: this is the twisted translation of \cite{BeemRastellivanRees2014} on that
plane, and $q$ is its rotation fugacity. The twist is $R_1$ for $x=q$ and $R_2$ for $y=q$, so the six limits are the
pairs (plane, twist), permuted transitively by $S_3\times\mathbb Z_2$.

In the formula the reduction happens by three different mechanisms (\Cref{tab:chiral}).

\begin{table}[h]
\centering
\begin{tabular}{@{}llccl@{}}
\toprule
specialisation & in terms of $x$ & plane & twist & mechanism \\
\midrule
$x=p_1$ & $x=p_1$ & $\mathbb C_1$ & $R_1$ & perturbative \\
$x=p_2$ & $x=p_2$ & $\mathbb C_2$ & $R_1$ & perturbative \\
$y=Q$ & $x=p_1p_2$ & $\mathbb C_3$ & $R_2$ & instantonic \\
$x=Q$ & $x=Q$ & $\mathbb C_3$ & $R_1$ & mixed \\
$y=p_1$ & $x=p_2Q$ & $\mathbb C_1$ & $R_2$ & mixed \\
$y=p_2$ & $x=p_1Q$ & $\mathbb C_2$ & $R_2$ & mixed \\
\bottomrule
\end{tabular}
\caption{The six chiral-algebra specialisations. The chiral variable $q$ is the letter on the right of the
first column.}
\label{tab:chiral}
\end{table}

\emph{Perturbative: $x=p_1$ or $x=p_2$.} At $x=p_1$ we have $f_0x^{n}=p_1^{n+1}/(1-p_1)$, so the prefactor of
\eqref{eq:main} is exactly $\chi_{W_{\mathfrak{gl}(N)}}(p_1)$, and the sum over chains must be $1$:

\begin{proposition}[Perturbative limit]
\label{prop:perturbative}
For every $N$, the weight $w(Y)$ of every non-empty nested chain in \eqref{eq:main} is
regular at $x=p_1$ and vanishes there, to order at least the number of removable corners of $Y_N$. Hence
\begin{equation}
  \mathcal Z_N\big|_{x=p_1}=1
\end{equation}
order by order in $Q$, as rational functions of $p_1,p_2$, and similarly at $x=p_2$ by $\tau_1$.
\end{proposition}

The proof, which matches the poles of $w(Y)$ at $x=p_1$ injectively to its zeros, is in \Cref{app:perturbative}.

\emph{Instantonic: $x=p_1p_2$.} Here $f_0=0$ and the prefactor is $1$. The sum over chains alone must produce the
$W_{\mathfrak{gl}(N)}$ character, independently of $p_1,p_2$. It does, because every term equals $1$:

\begin{proposition}
\label{prop:inst-W}
For every $N$,
\begin{equation}
  \mathcal Z_N\big|_{x=p_1p_2}=\sum_{Y_1\subseteq\cdots\subseteq Y_N}Q^{|Y|}
  =\prod_{n\ge1}\frac{1}{(1-Q^n)^{\min(n,N)}}.
\end{equation}
\end{proposition}

At $x=p_1p_2$ the numerator and denominator of each block of four factors in \eqref{eq:wY} coincide, and nesting
ensures that neither vanishes (\Cref{app:perturbative}). The count of nested chains, or plane partitions of height at
most $N$ (\Cref{sec:pp}), is MacMahon's \cite{MacMahon1915}, \cite{StanleyEC2}.

\emph{Mixed: $x\in\{Q,p_1Q,p_2Q\}$.} Neither the prefactor nor the sum over chains is trivial, and the sum must cancel
the dependence of the prefactor on the two letters other than $q$. We have checked this in exact arithmetic at random
rational fugacities, for each of $x=Q$, $x=p_1Q$ and $x=p_2Q$, through order $q^9$ $(N=2)$, $q^7$ $(N=3)$ and $q^5$
$(N=4)$. At $x=Q$, where $q=Q$, we have also checked $N\le4$ through $Q^{10}$ at random points modulo primes. This
specialisation is the partial unrefinement of \cite{KimKimKimLee2013}, and contains the maximally supersymmetric point
of \cite{KimKimKim2012}.

\subsubsection{Twisted and half-BPS limits}
\label{sec:twisted}
\label{sec:halfbps-limit}

A twisted limit holds fixed one of $x,y$ and one letter $a\in\{p_1,p_2,Q\}$, and scales the other two letters to zero;
since $xy=p_1p_2Q$, the other of $x,y$ goes to zero with them. The prediction of
\citeloc{(5.23)}{GaiottoLee2021} and \citeloc{(4.20)}{HayashiNosakaOkazaki2024}, in whose variables $x_1=x$ and
$x_1x_2=a$, is
\begin{equation}
\label{eq:twisted}
  \I_{U(N)}\big|_{\mathrm{twist}}=\prod_{k=1}^N\prod_{n\ge0}\frac{1}{1-x^ka^n}.
\end{equation}
At $a=0$ this is the half-BPS limit, $\prod_{k=1}^N(1-x^k)^{-1}$, the Hilbert series of the ring of Casimir invariants of
$\mathfrak{gl}(N)$, generated by the half-BPS scalars. For the formula this case is immediate: at $Q=0$ the sum over
chains is $1$, and at $p_1=p_2=0$ the prefactor letter is $\sum_{k=1}^Nx^k$.

\begin{corollary}[Twisted limits]
\label{cor:twisted}
For every $N$ and $a\in\{p_1,p_2,Q\}$, the limits keeping $x$ satisfy \eqref{eq:twisted}, coefficient by coefficient in $Q$.
\end{corollary}

The proof (\Cref{app:slice}) is short. For $a=p_1,p_2$ every non-empty chain vanishes in the limit, and the prefactor
alone gives \eqref{eq:twisted}; for $a=Q$ every chain survives, and the result follows from \Cref{prop:slice}. The limits
keeping $y$ follow by $\iota$, given \Cref{conj:symmetry}. We have also checked them directly, without assuming the
symmetry: for each $a$, at random points modulo primes, the limit exists and equals \eqref{eq:twisted} with $x$
replaced by $y$, through $t^{42},t^{38},t^{34},t^{28}$ for $N=2,3,4,5$.

\subsection{Large \texorpdfstring{$N$}{N}}
\label{sec:pp}
\label{sec:largeN}

\subsubsection{Plane partitions}

To compare different $N$ we label the terms of $\mathcal Z_N$ by plane partitions, which, unlike chains, do not
change when an empty diagram is added.

Nested chains $Y_1\subseteq\cdots\subseteq Y_N$ are in bijection with plane partitions $\pi$ of height $h(\pi)$ (largest
entry) at most $N$, via $\pi(s)=\#\{i:s\in Y_i\}$ and $Y_i=\{s:\pi(s)\ge N+1-i\}$. Under this bijection $|Y|=|\pi|$, and we
write $w_N(\pi)$ for $w(Y)$. We label the boxes of $\pi$ by $(r,c,k)$, where $(r,c)$ is the position in the plane and
$k\ge1$ the layer counted from the floor, so that the floor $k=1$ is the largest diagram $Y_N$.

The weight $w_N(\pi)$ still depends on $N$, through the empty layers of $\pi$. For example, $w_N(\square)$ has the factor
$(1-x^N)(1-p_1p_2)/\big((1-x)(1-x^{N-1}p_1p_2)\big)$. This dependence has a simple structure: adding an empty diagram to the chain leaves the factors between non-empty
diagrams unchanged, since they depend only on differences of indices, and the new factors, which pair each box with
the empty diagram, telescope in $N$ (\Cref{lem:layer}).

\begin{proposition}[Large-$N$ weights]
\label{prop:closed}
For every plane partition $\pi$ there is a non-zero rational function $w_\infty(\pi)$ of $p_1,p_2,x$ such that, for
every $N\ge h(\pi)$,
\begin{equation}
\label{eq:closed}
  w_N(\pi)=w_\infty(\pi)\,\zeta_N(\pi),\qquad
  \zeta_N(\pi)=\prod_{(r,c,k)\in\pi}\frac{1-x^{N+1-k}\,p_1^{\,r-1}p_2^{\,c-1}}{1-x^{N-k}\,p_1^{\,r}p_2^{\,c}} .
\end{equation}
\end{proposition}

The proof is in \Cref{app:closed}. Here $w_\infty(\pi)=w_{h(\pi)}(\pi)/\zeta_{h(\pi)}(\pi)$. Each factor of
$\zeta_N(\pi)$ is $1+O(t^{3(N-k)})$, so $\zeta_N(\pi)\to1$ as $N\to\infty$, and $w_\infty(\pi)$ is the large-$N$ limit of
the weight.

The weight $w_\infty(\pi)$ is that of $\pi$ in the K-theoretic Donaldson--Thomas vertex of $\mathbb C^3$
(\Cref{prop:vertex}).

\begin{corollary}
\label{cor:XN}
For $N\ge k$, the $Q^k$ term of $\mathcal Z_N$ is $\sum_{|\pi|=k}w_\infty(\pi)\,\zeta_N(\pi)$, a sum over a set of plane
partitions that does not depend on $N$. In particular it depends on $N$ only through $x^N$.
\end{corollary}

\begin{proof}
Every $\pi$ with $|\pi|=k$ has $h(\pi)\le k\le N$; apply \Cref{prop:closed}.
\end{proof}

\subsubsection{The supergravity index}

By \Cref{prop:closed}, as $N\to\infty$ each weight tends to $w_\infty(\pi)$ and the constraint $h(\pi)\le N$
disappears,\footnote{\label{rem:Phi}At finite $N$ the constraint can also be dropped: for $h(\pi)>N$, $\zeta_N(\pi)=0$,
by the box $(1,1,N+1)$, so the sum over chains extends to all plane partitions. This is the pit reduction of
\cite{FeiginJimboMiwaMukhin2011,BershteinFeiginMerzon2015,KimuraNoshita2023}, and the starting point of
\PaperII{sec:Phi}.} while the prefactor of \eqref{eq:main} tends to $\PE[f_0/(1-x)]$. This suggests the large-$N$ index
\begin{equation}
\label{eq:Iinf}
  \I_{U(\infty)}:=\PE\Big[\frac{f_0}{1-x}\Big]\sum_\pi Q^{|\pi|}\,w_\infty(\pi),
\end{equation}
a sum over all plane partitions, of any height.

\begin{theorem}
\label{thm:sugra}
\leavevmode
\begin{enumerate}[label=(\roman*)]
  \item As $N\to\infty$, $\I_{U(N)}\to\I_{U(\infty)}$ order by order in $t$: for every $D$ there is $N_0$ such that
        $\I_{U(N)}$ and $\I_{U(\infty)}$ agree through $t^D$ for all $N\ge N_0$.
  \item The large-$N$ index is generated by the half-BPS multiplets, one for each $k\ge1$:
\begin{equation}
\label{eq:sugra}
  \I_{U(\infty)}=\PE\Big[\sum_{k\ge1}\chi_{\mathcal D[k,0]}\Big]
  =\PE\Big[\frac{\PE[x+y-e_2]-1+e_3}{(1-p_1)(1-p_2)(1-Q)}\Big].
\end{equation}
\end{enumerate}
\end{theorem}

The proof is in \Cref{app:largeN}. For (i), the limit can be taken term by term: \Cref{prop:degree} bounds the powers of
$Q$ needed at each order in $t$ uniformly in $N$, and the poles of $t$-degree zero of single weights, such as $z_1=z_2$,
cancel at each order in $Q$ for all $N$ at once (\Cref{lem:Rk}, from \Cref{prop:degree-zero}). For (ii), the sum over
plane partitions in \eqref{eq:Iinf} has a closed form, conjectured by Nekrasov \cite{Nekrasov2005} and proved by Okounkov
\cite{Okounkov2015}; adding the letter of the prefactor and resumming the half-BPS characters \eqref{eq:ND} gives
\eqref{eq:sugra}.

The right-hand side of \eqref{eq:sugra} is the multi-graviton index of eleven-dimensional supergravity on
$AdS_7\times S^4$ \cite{BhattacharyaBhattacharyyaMinwallaRaju2008}. Its term $k=1$ is $\chi_{\mathcal D[1,0]}=f$, the
free tensor multiplet of the centre of mass, which appears as the singleton, and the terms with $k\ge2$ are the
Kaluza--Klein tower of the graviton multiplet on $S^4$:
\begin{equation*}
  \I_{U(\infty)}=\I_{U(1)}\;\PE\Big[\sum_{k\ge2}\chi_{\mathcal D[k,0]}\Big].
\end{equation*}

At finite $N$ the tower stops at $k=N$, and the first deviation from supergravity is the first missing Casimir:
\begin{equation}
\label{eq:leading-finite-N}
  \frac{\I_{U(N)}}{\I_{U(\infty)}}=1-\chi_{N+1}(x,y)+O(t^{3N+4}),
\end{equation}
which we have checked for $N\le10$; the correction is the leading term of $-\chi_{\mathcal D[N+1,0]}$. The proof
of \Cref{thm:sugra}(i) gives no explicit $N_0$. Corrections
of this kind, non-perturbative in $N$, have been studied from M2-branes wrapped on $S^1\times S^2$
\cite{BeccariaGiombiTseytlin2023}. The rest of the finite-$N$ content is organised by multiplets in
\Cref{sec:multiplets}.

\subsection{Superconformal multiplets}
\label{sec:multiplets}

We now decompose the formula into characters of $\mathfrak{osp}(8^*|4)$. An index fixes the multiplet content only up
to recombination, and for this index the recombination classes are simple to read off: apart from the absolutely
protected multiplets, of which the formula needs only the half-BPS $\mathcal D[k,0]$, the character of every class is a universal factor $\Psi$ times an irreducible character of
$\mathfrak{su}(2)_R\oplus\mathfrak{su}(3)$ (\Cref{thm:factorization}). So after the Casimir multiplets are removed and
$\Psi$ is divided out, the multiplet decomposition is an ordinary character expansion.

\subsubsection{Characters}
\label{sec:characters}

The characters are built from those of the commutant of $\mathcal Q$ (\Cref{rem:symmetries}): the
$\mathfrak{su}(2)_R$ characters $\chi_a(x,y)$, $a\ge0$, of \eqref{eq:chars} and the $\mathfrak{su}(3)$ characters
$s_\mu(p_1,p_2,p_3)$. For $\mu=(\mu_1\ge\mu_2\ge\mu_3)\in\mathbb Z^3$,
$s_\mu=e_3^{\mu_3}\,s_{(\mu_1-\mu_3,\,\mu_2-\mu_3)}$ is the $\mathfrak{su}(3)$ character weighted by $e_3^{\mu_3}$, where
$\mu_3$ may be negative. Their product is multiplied by the universal factor
\begin{equation}
\label{eq:Psi}
  \Psi=\prod_{c=1}^{3}\frac{(x-p_c)(y-p_c)}{1-p_c},
\end{equation}
which is invariant under $S_3\times\mathbb Z_2$. The following theorem takes as given the Racah--Speiser form of the
short multiplets \cite{BuicanHaylingPapageorgakis2016} and their recombination rules
\cite{CordovaDumitrescuIntriligator2016}.

\begin{theorem}[Factorized characters]
\label{thm:factorization}
Let $\mathcal X$ be a short multiplet of $\mathfrak{osp}(8^*|4)$ in a recombination class that contains a
multiplet of type $\mathcal A$. Then
\begin{equation}
\label{eq:factorized}
  \chi_{\mathcal X}=\varepsilon\,\chi_a(x,y)\,s_\mu(p_1,p_2,p_3)\,\Psi,\qquad\varepsilon=\pm1,
\end{equation}
where, for an $\mathcal A$-type member $\mathcal A[d_1,d_2,d_3]^{[a,b]}$ of the class,
\begin{equation}
  \mu_1-\mu_2=d_1,\qquad \mu_2-\mu_3=d_2,\qquad \mu_3=\tfrac12(d_3-d_2+b).
\end{equation}
The pair $(a,\mu)$ is the same for every member of the class, and determines the class.
\end{theorem}

The proof is in \Cref{app:characters}. In the index $\mathcal Q$ has character $1$, so in the Weyl-character
formula for an $\mathcal A$-type multiplet only the Weyl elements fixing $\mathcal Q$ survive: the Weyl group
$S_3\times\mathbb Z_2$ of the commutant. The other supercharges cancel the remaining roots of the Weyl denominators up to
$\Psi$, leaving $s_\mu$ and $\chi_a$. The theorem covers every short multiplet that is not absolutely protected in the
sense of \cite{CordovaDumitrescuIntriligator2016}; it does not cover absolutely protected multiplets such as the
half-BPS $\mathcal D[k,0]$. Each class has a distinguished representative, the non-$\mathcal A$ end of
its chain of recombinations; \Cref{tab:types} in \Cref{app:characters} lists it, with the sign $\varepsilon$, in
terms of $(a,\mu)$.

\subsubsection{The decomposition}
\label{sec:decomposition}

Write
\begin{equation}
\label{eq:DeltaN}
  \Delta_N=\mathrm{PLog}\,\I_{U(N)}-\sum_{k=1}^{N}\chi_{\mathcal D[k,0]}
  =\mathrm{PLog}\,\I_{A_{N-1}}-\sum_{k=2}^{N}\chi_{\mathcal D[k,0]} .
\end{equation}
The plethystic logarithm of the index is the generating function of its single-particle content, and the
$\mathcal D[k,0]$ with $k\le N$ are the multiplets of the $N$ Casimirs of $\mathfrak{gl}(N)$.

\begin{proposition}[The prefactor]
\label{prop:level0}
The prefactor of \eqref{eq:main} is the $Q^0$ part of the Casimir multiplets,
\begin{equation}
  \PE\Big[f_0\sum_{n=0}^{N-1}x^n\Big]=\PE\Big[\sum_{k=1}^N\chi_{\mathcal D[k,0]}\Big]\Big|_{Q=0},
\end{equation}
so $\Delta_N$ has no $Q^0$ term.
\end{proposition}

\begin{proof}
At $Q=0$ we have $y=0$, and \eqref{eq:ND} gives $N_{\mathcal D[k,0]}|_{Q=0}=x^{k-1}(x-p_1p_2)$, so
$\chi_{\mathcal D[k,0]}|_{Q=0}=f_0\,x^{k-1}$ with $f_0$ as in \eqref{eq:F0}. The sum over chains is $1$ at $Q=0$.
\end{proof}

\begin{conjecture}[Reduced character]
\label{conj:FN}
There are integers $f_N(a,\mu)$, for $a\ge0$ and $\mu=(\mu_1\ge\mu_2\ge\mu_3\ge0)$, such that
\begin{equation}
\label{eq:FN}
  \Delta_N=\Psi\,F_N,\qquad F_N=\sum_{a,\mu}f_N(a,\mu)\,\chi_a(x,y)\,s_\mu(p_1,p_2,p_3).
\end{equation}
\end{conjecture}

Given \Cref{conj:symmetry}, an expansion of this form always exists if $\mu_3$ may be negative
(\Cref{prop:FN-reduction-full}); the content of \Cref{conj:FN} is that only $\mu_3\ge0$ occurs. Then $F_N$ is an
ordinary character of $\mathfrak{su}(3)\oplus\mathfrak{su}(2)_R$, and by \Cref{thm:factorization} its expansion is the
multiplet decomposition: the multiplicity of the class $(a,\mu)$ is $\varepsilon f_N(a,\mu)$, with $\varepsilon$ the
sign of \Cref{tab:types}. The data support \Cref{conj:FN} as follows; the ranges are $N=2,\dots,8$ through $t^{38}$
and, for the direct solution, $N=2,3,4$ through $t^{50}$ (\Cref{app:data}).
\begin{itemize}
  \item The decomposition of $\mathrm{PLog}\,\I_{A_{N-1}}$ into $\mathfrak{osp}(8^*|4)$ classes, computed from
        \Cref{conj:main} at random points modulo two primes, has $\mu_3\ge0$ for every class other than the
        $\mathcal D[k,0]$.
  \item Solving directly for the $f_N(a,\mu)$, the system is overdetermined at each order, so the existence of an
        integer solution is a test of \eqref{eq:FN}.
  \item In the decomposition of the index itself, as opposed to its plethystic logarithm, every class has coefficient
        $\varepsilon$ times a non-negative integer.
\end{itemize}
Given \Cref{conj:symmetry}, \Cref{conj:FN} is equivalent to two conditions on the $Q$-expansion of $\Delta_N$
(\Cref{prop:FN-reduction-full}). The first, that every $[Q^k]\,\Delta_N$ vanishes at the three chiral-algebra points
$x=p_1$, $x=p_2$ and $x=p_1p_2$, holds for every $N$, by \Cref{prop:perturbative,prop:inst-W}. The second, that
$\Delta_N/\Psi$ computed as a power series in $Q$ is a power series in $t$, is open.

By \eqref{eq:DeltaN} and \Cref{thm:sugra}, given \Cref{conj:FN},
\begin{equation}
\label{eq:bridge}
  \Psi\,F_N=\mathrm{PLog}\,\frac{\I_{U(N)}}{\I_{U(\infty)}}+\sum_{k>N}\chi_{\mathcal D[k,0]} ,
\end{equation}
so $F_N$ is the finite-$N$ content of the index: the truncation of the Kaluza--Klein tower at the $N$-th Casimir,
together with corrections that are interpreted as giant gravitons in \PaperII{sec:gg-multiplets}.

\label{sec:Psi-zero}
The factor $\Psi$ vanishes on the six chiral-algebra loci $x=p_c$ and $y=p_c$, on the slices $p_c=0$, and in the
twisted and half-BPS scalings of \Cref{sec:twisted}; the half-BPS characters do not. So, given \Cref{conj:FN}, on each
of these loci the index is generated by the Casimir multiplets alone,
\begin{equation}
\label{eq:Psi-zero}
  \I_{U(N)}\big|_{\text{locus}}=\PE\Big[\sum_{k=1}^{N}\chi_{\mathcal D[k,0]}\big|_{\text{locus}}\Big],
\end{equation}
which is the common origin of the limits of \Cref{sec:limits}.

The expansion in $Q$, the instanton expansion of \Cref{sec:instantons}, sorts the classes by $\mu_3$: given
\Cref{conj:FN}, the classes with $\mu_3=k-1$ first appear at $Q^k$ and are fixed by the terms of the formula through
$Q^k$ (\Cref{prop:triangular}), so each instanton number adds one family of multiplets. The first family is known for
every $N$. At order $Q$ the only plane partition is a single box, and subtracting the Casimir multiplets from its weight
gives, for every $N\ge2$ and without assuming \Cref{conj:FN},
\begin{equation}
\label{eq:level1-gf}
  [Q^1]\,\Delta_N=-\Psi_1\,\frac{x^{N-2}\,(1-x^{N-1})}{(1-x)(1-x^{N-1}p_1p_2)},\qquad
  \Psi_1=[Q^1]\,\Psi=-\frac{p_1p_2\,(x-p_1)(x-p_2)(x-p_1p_2)}{(1-p_1)(1-p_2)} .
\end{equation}
Given \Cref{conj:FN}, this is an explicit tower of multiplets, each with multiplicity $\pm1$ (\Cref{prop:layer0}), and
it depends on $N$ only through $x^N$. The same holds at two instantons, where for $N\ge3$ the multiplicities are
generated by a single rational function of $x$, $p_1$, $p_2$ and $x^N$; this is related to giant gravitons in
\PaperII{sec:gg-gradings}. Both families agree with the multiplet decomposition of the formula for $N=2,\dots,8$ through
$t^{38}$, and with $F_N$ for $N=2,3,4$ through $t^{50}$. The towers and the proofs are in \Cref{app:level1}.

\section{Origin of the formula}
\label{sec:instantons}

This section gives a physical derivation of \Cref{conj:main} from the $(2,0)$ theory, by reducing on a circle whose
fixed locus carries the principal Nahm pole of \cite{Witten2011}. The propositions and lemmas are theorems about the
formula. The steps from six dimensions are physics arguments, resting on four assumptions, (L0)--(L3), and leaving one
gap (\Cref{sec:pert-factor}).

\subsection{Reduction and boundary condition}
\label{sec:reduction}

\paragraph{The reduction circle.}
We reduce on the circle generated by $J_3+R_2$, the exponent of the fugacity $Q$ on BPS states: the rotation of
$\mathbb C_3$ combined with the R-symmetry rotation $R_2$. Among the combinations of $J_3$ with $R_1$ and $R_2$ that
commute with $\mathcal Q$, only this one and its image $J_3+R_1$ under $\iota$ have a fixed locus of codimension four
in eleven dimensions (\Cref{rem:branes}). As in \cite{Witten2011}, the
generator becomes instanton number. The exponents $J_1+R_2$ and $J_2+R_2$ of $p_1$ and $p_2$ become the rotations of the Omega background, and the
exponent $R_1-R_2$ of $x$ the adjoint mass.

\paragraph{Six reductions.}
\label{sec:instantons-physics}
The circle is one of six, the pairs (plane, twist) of \Cref{tab:chiral}, permuted by $S_3\times\mathbb Z_2$; each
gives a formula of the form \eqref{eq:main}, and \Cref{conj:symmetry} says that the six agree. Only $\tau_1$, which
preserves the plane and the twist, is manifest; \Cref{prop:slice} proves the agreement under $\tau_2$ on the slice
$p_2=0$.

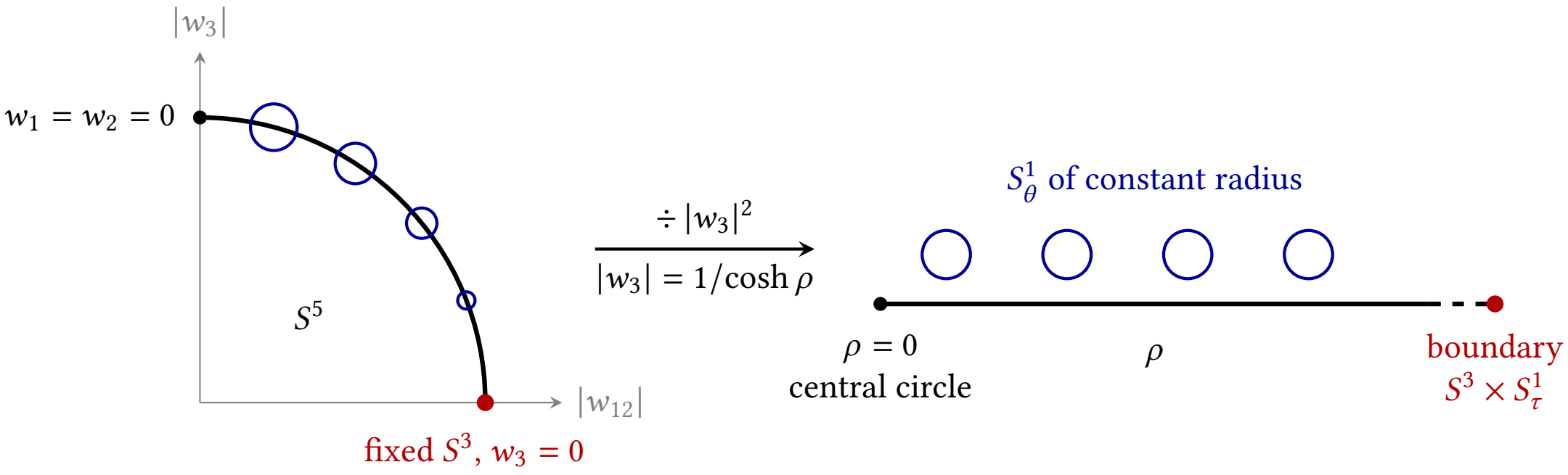
\begin{figure}[t]
\centering
\begin{tikzpicture}[scale=1.0,>=stealth,
  fib/.style={thick,blue!60!black},
  axis/.style={->,gray},
  lab/.style={font=\small}]
  \begin{scope}
    \def\R{2.6}
    \draw[axis] (0,0) -- (\R+0.7,0) node[right,lab] {$|w_{12}|$};
    \draw[axis] (0,0) -- (0,\R+0.6) node[above,lab] {$|w_3|$};
    \draw[very thick] (0,\R) arc (90:0:\R);
    \foreach \a in {75,57,39,21} {
      \pgfmathsetmacro{\x}{\R*cos(\a)}
      \pgfmathsetmacro{\y}{\R*sin(\a)}
      \pgfmathsetmacro{\s}{0.22*sin(\a)}
      \draw[fib] (\x,\y) circle (\s);
    }
    \fill (0,\R) circle (1.8pt);
    \fill[red!70!black] (\R,0) circle (2.2pt);
    \node[lab,anchor=east] at (-0.1,\R) {$w_1=w_2=0$};
    \node[lab,align=center,red!70!black,anchor=north] at (\R-0.1,-0.15) {fixed $S^3$, $w_3=0$};
    \node[lab] at (1.0,0.8) {$S^5$};
  \end{scope}
  \draw[->,thick] (3.6,1.4) -- node[above,lab] {$\div\,|w_3|^2$} node[below,lab] {$|w_3|=1/\cosh\rho$} (5.6,1.4);
  \begin{scope}[xshift=6.2cm,yshift=0.9cm]
    \def\L{5.0}
    \draw[very thick] (0,0) -- (\L,0);
    \draw[very thick,dashed] (\L,0) -- (\L+0.6,0);
    \node[lab,anchor=north] at (\L/2,-0.25) {$\rho$};
    \foreach \x in {0.6,1.7,2.8,3.9} {
      \draw[fib] (\x,0.45) circle (0.22);
    }
    \fill (0,0) circle (1.8pt);
    \node[lab,align=center,anchor=north] at (0,-0.15) {$\rho=0$\\central circle};
    \fill[red!70!black] (\L+0.6,0) circle (2.2pt);
    \node[lab,align=center,red!70!black,anchor=north] at (\L+0.6,-0.15) {boundary\\$S^3\times S^1_\tau$};
    \node[lab,blue!60!black,anchor=south] at (\L/2,0.8) {$S^1_\theta$ of constant radius};
  \end{scope}
\end{tikzpicture}
\caption{The conformal map of \Cref{sec:reduction}, with the thermal circle $S^1_\tau$ suppressed. Left: $S^5$, projected to
$(|w_{12}|,|w_3|)$ with $|w_{12}|^2=|w_1|^2+|w_2|^2$; the circle generated by $J_3+R_2$ (blue) shrinks on the fixed $S^3$ at
$w_3=0$. Right: after division by $|w_3|^2$, the radial direction $\rho$ of thermal $\mathrm{AdS}_5$, with $|w_{12}|=\tanh\rho$.
The circle has constant radius, the fixed $S^3$ has moved to the conformal boundary, where the Nahm pole is imposed, and the
rotations of $\mathbb C_1$ and $\mathbb C_2$ fix only $\rho=0$, the central circle $S^1_\tau$.}
\label{fig:reduction}
\end{figure}

\paragraph{Geometry.}
Write $w_3=re^{i\theta}$. Dividing the flat metric of $\mathbb R^6=\mathbb C^2\times\mathbb C$ by $r^2$ gives
\begin{equation}
  \frac{|dw_1|^2+|dw_2|^2+dr^2}{r^2}+d\theta^2 ,
\end{equation}
so $\mathbb R^6\setminus\{w_3=0\}$ is conformal to $H^5\times S^1_\theta$. Radial quantisation identifies $S^1_\tau\times S^5$
with $\mathbb R^6\setminus\{0\}$ modulo a dilatation, twisted by the fugacities, and the dilatation is an isometry of $H^5$.
So $S^1_\tau\times S^5$, with the fixed locus $S^1_\tau\times S^3$ of the circle removed, is conformal to a twisted
quotient of $H^5\times S^1_\theta$: thermal Euclidean $\mathrm{AdS}_5$ times $S^1_\theta$. The fugacities act as twists,
and the shift of $\theta$ together with the length of the thermal circle gives the instanton fugacity $Q$. Thermal
$\mathrm{AdS}_5$ has the metric
\begin{equation}
\label{eq:AdS5}
  ds^2=\cosh^2\!\rho\,d\tau^2+d\rho^2+\sinh^2\!\rho\,d\Omega_3^2 ,
\end{equation}
topologically $B^4\times S^1_\tau$. The fixed locus is now the conformal boundary $S^3\times S^1_\tau$
(\Cref{fig:reduction}). The
$\theta$-circle has constant radius, so the reduction gives the field content of 5d maximal SYM on thermal
$\mathrm{AdS}_5$ at fixed coupling, with an $R_2$-background along $\theta$. It preserves the eight Poincar\'e
supercharges with $J_3+R_2=0$. The instantons are Kaluza--Klein modes
\cite{Douglas2010,LambertPapageorgakisSchmidtSommerfeld2010,KimKimKohLeeLee2011}, and the fugacities are those of the
index, not their modular transforms (\Cref{sec:other}). We assume:
\begin{itemize}
  \item[(L0)] 5d maximal SYM, with the instantons as Kaluza--Klein modes, computes the BPS index exactly, although the
        $\theta$-circle has the $\mathrm{AdS}$ radius and is not small.
\end{itemize}
This is the standing assumption of the $S^5$ and $\mathbb{CP}^2$ computations
\cite{KimKim2012,KimKimKim2012,LockhartVafa2012,KimKimKimLee2013}; \cite{Witten2011} uses the opposite limit of a small
circle.

The reduction of \cite{Witten2011} is on $\mathbb R^4\times D$, with a cigar metric on $D=\mathbb R^2$. That background
is not conformal to $S^1\times S^5$, and it has no dilatation isometry over which to take the trace. Division by $r^2$
is the conformal substitute: the circle has constant size, and the tip of the cigar, where the circle degenerates, is
moved to the conformal boundary. Near the central circle $\rho=0$ the background is $\mathbb R^4\times T^2$, with
$T^2=S^1_\tau\times S^1_\theta$.

\paragraph{The boundary condition.}
Near the fixed locus the geometry is flat, $\mathbb R^4\times\mathbb C_3$, and the reduction along the rotation of
$\mathbb C_3$ is that of \cite{Witten2011}: 5d maximal SYM on $\mathbb R^4\times\mathbb R_+$, with $r=|w_3|\ge0$. At
$r=0$ the two scalars charged under the R-symmetry rotation in the circle, here $R_2$, vanish, and the three neutral ones,
rotated by an $SO(3)$ with Cartan $R_1$, have a regular Nahm pole \cite{GaiottoWitten2008,Witten2011},
\begin{equation}
\label{eq:Nahm}
  \phi_k=\frac{\xi(t_k)}{r}+\dots,\qquad k=1,2,3,
\end{equation}
with $\xi:\mathfrak{su}(2)\to\mathfrak g$ a principal embedding. We take the principal nilpotent $e=\xi(t_-)$ to be
$\sum_iE_{-\alpha_i}$, a sum of negative simple-root vectors. In the $\mathcal N=1^*$ language of \Cref{sec:localisation}, the three scalars are
the real scalar $\sigma$ of the vector multiplet and the complex scalar $\varphi$ of the adjoint hypermultiplet, with letter $x$.

In the $\mathrm{AdS}_5$ frame, $r\propto1/\cosh\rho$, up to the dilatation, is a defining function for the conformal boundary, so the rescaled scalars
$r\phi_k$ tend to the constants $\xi(t_k)$ there \cite{MazzeoWitten2013}. The Nahm pole is therefore a fixed asymptotic
value at the conformal boundary, as a Coulomb vev is at infinity on $\mathbb R^4$, and there is no integral over the
Coulomb branch. A related reduction of the $(2,0)$ theory, on $S^4$ with Nahm-pole boundary conditions at the fixed
points, gives Toda theory \cite{CordovaJafferis2016}.

\begin{remark}[A brane picture]
\label{rem:branes}
The combinations of $J_3$ with $R_1,R_2$ that commute with $\mathcal Q$ are $J_3+cR_2+(1-c)R_1$, and integrality on
fermions requires $c\in\mathbb Z$. For $c=0$ or $c=1$ the circle rotates two planes in eleven dimensions, and otherwise
three. The circle generated by $J_3+R_2$ rotates $\mathbb C_3$ and the plane rotated by $R_2$, and its
fixed locus is seven-dimensional: $\mathbb C_1\times\mathbb C_2$, the plane rotated by $R_1$, and the remaining transverse
line. As in \cite{Witten2011}, near the fixed locus the reduction gives a D6-brane on it, and the $N$ M5-branes become $N$
D4-branes ending on it; the three scalars with the Nahm pole describe the position of the D4-branes along the D6-brane.
The plane partitions of \Cref{sec:pp} live naturally on the D6-brane: with the complex structure on the plane rotated by
$R_1$ in which its coordinate is conjugate to $\varphi$, its three complex directions carry the weights $p_1,p_2,x^{-1}$ of
the box character \eqref{eq:Vpi}, the layers of $\pi$ running along that plane.
\end{remark}

\subsection{Localisation and the 5d \texorpdfstring{$\mathcal N=1^*$}{N=1*} partition function}
\label{sec:localisation}

The reduced theory is the 5d $\mathcal N=1$ theory with gauge group $U(N)$, a vector multiplet and an adjoint hypermultiplet of
mass $x$, in the Omega background. The rotations of $\mathbb C_1$ and $\mathbb C_2$ fix only the central circle $\rho=0$, so there is
a single Nekrasov factor; the other two fixed circles of the torus action on $S^5$, at $w_1=w_3=0$ and $w_2=w_3=0$, lie
in the removed locus and enter through the boundary condition. Near the central circle the theory is on $\mathbb R^4_{\epsilon_1,\epsilon_2}\times S^1$,
with parameters:
\begin{itemize}
  \item Omega-background parameters $p_1=e^{-\epsilon_1}$, $p_2=e^{-\epsilon_2}$;
  \item instanton fugacity $Q$;
  \item adjoint mass fugacity $x$;
  \item Coulomb parameters $v_i=e^{a_i}$, $i=1,\dots,N$, so that the positive root $\alpha_{ij}$ ($i<j$) has
        $e^{-\langle\alpha_{ij},a\rangle}=v_j/v_i$.
\end{itemize}
Let $\epsilon_+=\frac12(\epsilon_1+\epsilon_2)$, and let $m$ be the mass for which the adjoint hypermultiplet scalars have
$\mathcal Q^2$-eigenvalues $\epsilon_+\pm m$, and so fugacities $e^{-(\epsilon_+\pm m)}$; then $x=e^{-(m+\epsilon_+)}$. The square of the supercharge is
\begin{equation}
  \mathcal Q^2=\partial_\tau+\epsilon_1(J_1+R_2)+\epsilon_2(J_2+R_2)+(m+\epsilon_+)(R_1-R_2)+\mathrm{gauge}(a).
\end{equation}
Deform the action by a multiple of $\mathcal QV$, with $V=\sum(\mathcal Q\psi)^\dagger\psi$. The derivative with respect to
its coefficient is $\mathcal Q$-exact up to
a boundary term on $S^3$ at large $\rho$, and we assume:
\begin{itemize}
  \item[(L1)] the fluctuations are normalisable, so the boundary term vanishes;
  \item[(L2)] excision: the modes near the boundary, where a generic one-parameter subgroup of the torus acts without fixed points, are the same in instanton and vacuum
        backgrounds and cancel in the ratio;
  \item[(L3)] the integral then localises on anti-self-dual connections framed at the boundary, with the torus-fixed
        ones point-like at the centre and the local deformation theory of $\mathcal M_{N,k}$ on $\mathbb C^2$.
\end{itemize}
The result is
$Z_{\mathrm{pert}}\,Z^{U(N)}_{\mathrm{inst}}(v)$, at the Coulomb point fixed by the boundary data (\Cref{sec:principal}), with
the 5d $\mathcal N=1^*$ instanton partition function
\begin{equation}
\label{eq:ZUN}
  Z^{U(N)}_{\mathrm{inst}}(v) = \sum_{Y_1,\dots,Y_N} Q^{\sum_i|Y_i|}
  \prod_{i,j=1}^N\prod_{s\in Y_i}
  \frac{\big(1-X_{ij}(s)/x\big)\big(1-X_{ij}(s)x/(p_1p_2)\big)}
       {\big(1-X_{ij}(s)\big)\big(1-X_{ij}(s)/(p_1p_2)\big)},\qquad
  X_{ij}(s)=\frac{v_i}{v_j}\,p_1^{-L_{Y_j}(s)}\,p_2^{A_{Y_i}(s)+1},
\end{equation}
with arms and legs as in \Cref{sec:nested}; the factors $1-X/x$ and $1-Xx/(p_1p_2)$ are $1-Xe^{\epsilon_+\pm m}$.
The coefficient $Z_k$ of $Q^k$ in \eqref{eq:ZUN} is an equivariant Hirzebruch $\chi$-genus \cite{HollowoodIqbalVafa2003,NakajimaYoshioka2003a,GoettscheKool2017}
of the Gieseker space $\mathcal M_{N,k}$ of framed torsion-free sheaves on $\mathbb P^2$ of rank $N$ and $c_2=k$, of complex
dimension $2n$ with $n=Nk$. With the torus weights chosen so that the coordinate functions on $\mathbb C^2$ have characters
$p_1,p_2$,
\begin{equation}
\label{eq:chiy}
  Z_k=x^{\,n}\sum_j(-x)^{-j}\,\chi_T(\mathcal M_{N,k},\Omega^j),
\end{equation}
defined by localisation to the torus-fixed points. These are the $N$-tuples of Young diagrams, with cotangent characters
$\{X_{ij}(s),\,p_1p_2/X_{ij}(s)\}_{i,j;\,s\in Y_i}$
\citeloc{Theorem~2.11}{NakajimaYoshioka2003}, \cite{FlumePoghossian2002,BruzzoFucitoMoralesTanzini2002}, and a fixed point
with cotangent characters $c_1,\dots,c_{2n}$ contributes $x^{-n}\prod_\ell(x-c_\ell)/(1-c_\ell)$, the corresponding term of
\eqref{eq:ZUN}. For example, $\mathcal M_{1,1}=\mathbb C^2$ gives $(x-p_1)(x-p_2)/\big(x(1-p_1)(1-p_2)\big)$.

\subsection{The principal point}
\label{sec:principal}

The boundary data must be invariant under $\mathcal Q^2$, which acts on the pole scalars only through
$(m+\epsilon_+)R_1$ and the gauge rotation, since they are neutral under $J_1$, $J_2$ and $R_2$. A mode of eigenvalue $\lambda$
under $\mathcal Q^2-\partial_\tau$ has fugacity $e^{-\lambda}$, so the boundary value $e$ of $\varphi$ has fugacity $x$ from its
$R_1$-charge $1$, and its component $E_{-\alpha_i}$ has gauge fugacity $e^{-(a_{i+1}-a_i)}=v_i/v_{i+1}$. $\mathcal Q$-invariance
requires the product to be $1$ on every simple root:
\begin{equation}
  e^{a_{i+1}-a_i}=x,\qquad i=1,\dots,N-1 .
\end{equation}
That is, $v_i/v_j=x^{i-j}$, the point we write $v_*$. There the monomials $X_{ij}(s)$ of \eqref{eq:ZUN} become those of
\eqref{eq:Xprincipal}, so the terms of $Z^{U(N)}_{\mathrm{inst}}(v_*)$ are the weights $w(Y)$ of \eqref{eq:wY}, now summed
over all $N$-tuples. The gauge parameter in $\mathcal Q^2$ is the holonomy of $A_\tau$ combined with the boundary value $\xi(t_3)$ of
$\sigma$; only the combination is fixed.

At $v_*$ the adjoint hypermultiplet components of weights $v_i/v_{i+1}$ become massless: $v_*$ is the root of the Higgs
branch along $e$, a point of complete Higgsing. Choosing $e^T$ instead of $e$ reverses the nesting.

\subsection{Nesting}
\label{sec:nesting}

At $v_*$ no term of \eqref{eq:ZUN} has a pole, and the term of every $N$-tuple that is not a nested chain
$Y_1\subseteq Y_2\subseteq\cdots\subseteq Y_N$ vanishes (\Cref{prop:nesting} in \Cref{app:nesting}). So
$Z^{U(N)}_{\mathrm{inst}}(v_*)=\mathcal Z_N$, and \Cref{conj:main} says that the $(2,0)$ index is the 5d $\mathcal N=1^*$
partition function at $v_*$, with the prefactor of \eqref{eq:main} as the perturbative contribution of the modes that
survive the pole (\Cref{sec:pert-factor}).

The vanishing comes from the boundary value $e$ of $\varphi$. A box $s\in Y_i$ with $A_{Y_i}(s)=0$ and
$L_{Y_{i+1}}(s)=-1$ exists exactly when $Y_i\not\subseteq Y_{i+1}$, and for it the factor $1-X_{i,i+1}(s)\,x/(p_1p_2)$ of
\eqref{eq:ZUN} is $1-x\,v_i/v_{i+1}$: its monomial is the fugacity of the component $E_{-\alpha_i}$ of $\varphi$, which is $1$
at $v_*$. So the mode that $e$ makes invariant gives a zero at every tuple that is not a nested chain.

The mechanism is standard: a Nekrasov factor of a pair of diagrams, evaluated where its argument is $1$, vanishes unless
the first diagram is contained in the second (\Cref{lem:corner}). It underlies the truncations at Higgsing points with
fundamental matter \cite{GaiottoRastelliRazamat2012,DoreyHollowoodLee2011,ChenDoreyHollowoodLee2011}, and plane
partitions of height at most $N$ appear in representations of the quantum toroidal algebra of $\mathfrak{gl}_1$ and of $W_N$
\cite{FeiginJimboMiwaMukhin2011,BershteinFeiginMerzon2015,Prochazka2015,GaiottoRapcak2017,HaradaMatsuo2018}.
Geometrically, nested Hilbert schemes are degeneracy loci of the Carlsson--Okounkov class
\cite{GholampourThomas2017,GholampourThomas2019,GholampourSheshmaniYau2017,GholampourSheshmaniYau2017a} and arise from
nilpotent Higgs fields in Vafa--Witten theory \cite{Thomas2018,Laarakker2018}. The collapse of the Hirzebruch genus of
framed sheaves to nested Hilbert schemes appears in \cite{ArbesfeldKoolLaarakker2026}, and the reduction to plane
partitions of bounded height in \cite{KimuraNoshita2023}. Here the vanishing factor is that of the adjoint
hypermultiplet at generic mass, and we use the collapse at the principal point for the $(2,0)$ index.

At the instantonic chiral-algebra point $x=p_1p_2$ of \Cref{sec:chiral}, every fixed point contributes $1$ to
\eqref{eq:chiy}, because $\mathcal M_{N,k}$ is holomorphic symplectic. At generic $v$ this counts all $N$-tuples and
gives $\prod_n(1-Q^n)^{-N}$ \cite{BullimoreKim2014}; at $v_*$ nesting cuts the count down to plane partitions of height
at most $N$, whose generating function is the $W_{\mathfrak{gl}(N)}$ vacuum character (\Cref{prop:inst-W}). The limits
do not commute: \eqref{eq:main} sets $v=v_*$ before $x=p_1p_2$. This is
reminiscent of the action of $W$-algebras on the cohomology of instanton moduli spaces
\cite{AldayGaiottoTachikawa2009,SchiffmannVasserot2012,MaulikOkounkov2012}.

\subsection{The perturbative factor}
\label{sec:pert-factor}

For one M5-brane the reduction is exact at the free level: by the conformal map, the 5d spectrum is the $Q^0$ part of
the 6d one. The free tensor letter splits as $f=f_0+(f-f_0)$, where $f_0$, the part with $J_3+R_2=0$, is the letter of the 5d modes
allowed by the boundary condition, and the $U(1)$ instanton letter $f-f_0$ comes from the Kaluza--Klein modes: the bulk 5d
letter of a Cartan mode, $(x+p_1p_2/x-1-p_1p_2)/((1-p_1)(1-p_2))$, loses its terms $p_1p_2/x$ and $-1$ at the boundary,
where the $R_2$ scalars vanish. For $N$ M5-branes the pole Higgses
the gauge group. The modes along the orbit of $e$ become massive, and the remaining modes are the Slodowy slice, the
cokernel of $\mathrm{ad}_e$. Since $e$ has gauge weight $x^{-1}$, these carry $x^0,x^1,\dots,x^{N-1}$, each with the letter
$f_0$, so
\begin{equation}
  f_{\mathrm{pert}}=f_0\sum_{n=0}^{N-1}x^n ,
\end{equation}
the prefactor of \eqref{eq:main}, provided the massive modes along the orbit of $e$ contribute nothing. This proviso
is the gap in the derivation: it needs those modes to form long multiplets of the preserved superalgebra, which would
follow from the massive spectrum around the Nahm pole with the boundary condition above.

As an identity, the prefactor can also be written as the Cartan letter $Nf_0$ together with the bulk letter of the
positive roots at $v_*$, where the $N-n$ roots of height $n$ have fugacity $x^n$:
\begin{equation}
\label{eq:pert-collapse}
  \PE\Big[Nf_0+\sum_{n=1}^{N-1}(N-n)\,x^n\,\frac{x+p_1p_2/x-1-p_1p_2}{(1-p_1)(1-p_2)}\Big]
  =\PE\Big[f_0\sum_{n=0}^{N-1}x^n\Big].
\end{equation}
Indeed, with $n_k=N-k$ for $0\le k\le N$, the left-hand letter times $(1-p_1)(1-p_2)$ is
$\sum_{k\ge0}(n_k-n_{k+1})(x^{k+1}-p_1p_2x^k)$, and $n_k-n_{k+1}=1$ for $k\le N-1$. For a simply laced $\mathfrak g$ of
rank $r$ the same computation, with $n_0=r$ and $n_k$ the number of positive roots of height $k$, gives
$f_0\sum_ix^{m_i}$ over the exponents $m_i$, by a theorem of Kostant \cite{Kostant1959}. We use
\eqref{eq:pert-collapse} as an identity, not as a derivation of the prefactor: the Weyl-symmetric one-loop
factor, which also contains the negative roots, is singular at $v_*$, through the modes that the pole makes massive.

\section{Comparison with other approaches}
\label{sec:other}

We compare the formula with the giant-graviton expansion and with localisation on $\mathbb{CP}^2$ and on $S^5$. The
last two reduce the $(2,0)$ theory on circles different from that of \Cref{sec:instantons}.

\subsection{The giant-graviton expansion}
\label{sec:gg-comparison}

The finite-$N$ index of the $A_{N-1}$ theory can be computed independently of \Cref{conj:main}, from the
giant-graviton expansion of \cite{AraiFujiwaraImamuraMoriYokoyama2020} (see also \cite{GaiottoLee2021,Imamura2022}). We
compare in three tiers (\Cref{tab:tiers}).
\begin{itemize}
  \item \emph{One giant.} The single-giant expansion of \cite{AraiFujiwaraImamuraMoriYokoyama2020}, itself conjectural,
        gives the index through $t^{6N+8}$, since two giants first contribute at $t^{6N+9}$. This comparison involves
        no assumption of ours.
  \item \emph{Several giants.} A bootstrap (\Cref{app:bootstrap}) pushes the expansion to $t^{6N+17}$ under assumptions
        (G1)--(G4), and to $t^{6N+20}$ adding (G5) and (G6). It uses the ABJM index for two coincident giants
        \cite{Imamura2022} and the exact indices at $N=0$ and $N=1$, which hold for the formula by construction; the
        last three orders test the formula jointly with (G5) and (G6) (\Cref{app:independence}).
\end{itemize}
The formula agrees with the giant-graviton index at every order of every tier, at random points $(u,z_1,z_2)$ modulo
primes. For $A_4$ this is agreement of the fully refined index through $t^{50}$.

\begin{table}[h]
\centering
\begin{tabular}{@{}lllll@{}}
\toprule
 & $A_1$ & $A_2$ & $A_3$ & $A_4$ \\
\midrule
single-giant expansion \cite{AraiFujiwaraImamuraMoriYokoyama2020} & $t^{20}$ & $t^{26}$ & $t^{32}$ & $t^{38}$ \\
bootstrap, assumptions (G1)--(G4) & $t^{29}$ & $t^{35}$ & $t^{41}$ & $t^{47}$ \\
bootstrap, adding (G5), (G6) & $t^{32}$ & $t^{38}$ & $t^{44}$ & $t^{50}$ \\
\bottomrule
\end{tabular}
\caption{Orders through which the formula agrees with the giant-graviton index, by the assumptions the latter uses.
Both bootstrap rows also use (G7); in the middle row (G4) is an assumption, whose only derivation is the negative-$N$
argument of the last row (\Cref{app:independence}).}
\label{tab:tiers}
\end{table}

\label{sec:gg-predictions}
Beyond these orders the formula is a prediction. The bootstrap does not extend further as it stands: its mixed three-giant sectors differ from
the formula at G-order $21$, which first enters the $A_1$ index at $t^{39}$ (\Cref{app:bootstrap}). \Cref{tab:unrefined} in \Cref{app:data} lists the unrefined index
through $t^{50}$; the multiplet decomposition $F_N$ for $N=2,3,4$ has been computed to the same order
(\Cref{sec:decomposition}). Predictions for the individual giant-graviton sectors are in \PaperII{tab:Vn}.

\subsection{Five-dimensional SYM on \texorpdfstring{$\mathbb{CP}^2$}{CP2}}
\label{sec:CP2}

\paragraph{Setup.}
Reducing the $(2,0)$ theory on $S^1_\tau\times S^5$ along the Hopf fibre of $S^5\to\mathbb{CP}^2$, combined with an
R-symmetry rotation so that $\mathcal Q$ is preserved, gives 5d maximal SYM on
$S^1_\tau\times\mathbb{CP}^2$ \cite{KimLee2012,KimKimKimLee2013}. Its index localises on the three fixed points of the torus action on
$\mathbb{CP}^2$, each contributing a Nekrasov partition function on $\mathbb R^4\times S^1$, and becomes a sum over
magnetic fluxes $\mathfrak m\in\mathbb Z^N$ and a contour integral over holonomies $z$, schematically
\begin{equation}
\label{eq:CP2-index}
  \I_{U(N)}=\frac1{N!}\sum_{\mathfrak m\in\mathbb Z^N}\oint\prod_{i=1}^N\frac{dz_i}{2\pi i\,z_i}\;
  \prod_{\ell=1}^3Z^{\mathbb R^4\times S^1}_\ell\big(z,\mathfrak m\big),
\end{equation}
where each factor $Z_\ell$ is the perturbative and instanton part at the fixed point $\ell$, with its equivariant
parameters, Coulomb parameters and fluxes those seen from $\ell$ \cite{KimKimKimLee2013}. The authors organise the
result by a charge $d$, the power of $t^2$ at fixed $ut$: in our letters, $p_1,p_2,Q,x$ have $d=1$ and $y$ has $d=2$. Each
bracket, the part of the index of fixed $d$, is a finite Laurent polynomial in the remaining fugacities. The partial
unrefinement of \cite{KimKimKimLee2013} is the locus $x=Q$ of \Cref{sec:chiral}.

\paragraph{Comparison.}
\cite{KimKimKimLee2013} evaluate the brackets $d=1,2$ for every $N$ and $d=3$ for $U(2)$ and $U(3)$. Expanding the formula \eqref{eq:main} for
$U(2)$ in $d$, its brackets $d=1,2,3$ agree with \citeloc{(3.40), (3.51), (3.65)}{KimKimKimLee2013}. They observe that the brackets with
$d\le N$ equal those of the large-$N$ index $\I_{U(\infty)}$, and that the first deviation, for $U(2)$ at $d=3$, is a single
term, with coefficient $2$ rather than $3$. The formula explains both: by \eqref{eq:leading-finite-N}, which we have checked for $N\le10$, and a degree bound
(\Cref{app:contour}, given \Cref{conj:symmetry}), it equals $\I_{U(\infty)}$ for $d\le N$, and at $d=N+1$ the deviation
is the single term $-x^{N+1}$, which for $U(2)$ lowers the coefficient of $x^3$ from $3$ to $2$.

\paragraph{Beyond $d=3$.}
The integral \eqref{eq:CP2-index} needs a contour. As we read it, the prescription of \cite{KimKimKimLee2013} keeps, at
each fixed point, the residues with that point's $\epsilon_+$ formally positive, and in the flux sectors only $z=0$.
Our implementation of it reproduces their brackets up to $d=3$; at $d=4$, for $U(2)$, it gives a result that is not a
Laurent polynomial, as every bracket must be. The formula supplies the $d=4$ bracket, a Laurent polynomial of $36$
monomials. For $U(2)$ a single solid-angle weighting of the poles, in the manner of Brion's theorem
\cite{Brion1988,BrionVergne1999}, reproduces the brackets of the formula for every $d\le10$ (\Cref{app:contour}); its
flux weights were fitted through $d=9$, and $d=10$ is a prediction that holds. Applied root by root to $U(3)$ it fails
at $d=5$. Its derivation and its extension beyond $U(2)$ are open.

\subsection{Five-dimensional SYM on \texorpdfstring{$S^5$}{S5}}
\label{sec:S5}

Reducing the $(2,0)$ theory on $S^1_\tau\times S^5$ along the thermal circle $S^1_\tau$ gives 5d maximal SYM on $S^5$
\cite{KimKim2012,KimKimKim2012,LockhartVafa2012}. Its partition function localises on the Coulomb branch, with a Nekrasov
partition function on $\mathbb R^4\times S^1$ at each of the three fixed circles of the torus action on $S^5$,
schematically
\begin{equation}
\label{eq:S5-index}
  Z_{S^5}=\int d^N\lambda\;e^{-S_{\mathrm{cl}}(\lambda)}\prod_{\ell=1}^3Z^{\mathbb R^4\times S^1}_\ell(\lambda),
\end{equation}
where $Z_\ell$ carries the equivariant parameters seen from the $\ell$-th circle, which are modular transforms of the
fugacities of the index. Up to the supersymmetric Casimir energy \cite{BobevBullimoreKim2015}, $Z_{S^5}$ is the index.

The two reductions use the two circles of the local $T^2=S^1_\tau\times S^1_\theta$ of \Cref{sec:reduction}: the $S^5$
computation reduces on $S^1_\tau$, and \Cref{sec:instantons} on $S^1_\theta$. Their agreement is therefore a modular
statement, exchanging the two circles. For one M5-brane there is no integral \cite{LockhartVafa2012}, and the statement
is a theorem: $\I_{U(1)}=\PE[f]$ is the inverse of a multiple elliptic gamma function $G_2$, times a factor independent
of $x$. The modular property of $G_2$ \citeloc{Theorem~4.2}{Narukawa2004}, generalising \cite{FelderVarchenko2000},
writes it for generic $\tau_a$ as the exponential of a Bernoulli polynomial, the Casimir prefactor, times a product of
three $G_2$, one for each fixed circle, in the modular-transformed variables seen from that circle (see also
\cite{LeiVanLeuven2024}); the $x$-independent factor, the zero mode, is treated as in \cite{LockhartVafa2012}.

For $N\ge2$ the formula is again a single local factor. \cite{HaghighatIqbalKozcazLockhartVafa2013} write each factor of
\eqref{eq:S5-index}, after a modular transformation, as the $\mathbb R^4\times T^2$ partition function of the $(2,0)$
theory on its tensor branch. The sum over chains is the instanton part of one untransformed copy of it, at $v_*$,
where every tensor-branch fugacity $v_{i+1}/v_i$ is $x$. So the formula is the natural target of a modular identity for \eqref{eq:S5-index},
a non-abelian extension of Narukawa's theorem, in which the integral over the Coulomb branch is traded for the single
point $v_*$.

\section{Open problems}
\label{sec:status}

\begin{enumerate}
  \item \emph{The derivation.} Close the gap of \Cref{sec:pert-factor}: show that the modes along the orbit of the Nahm
        pole form long multiplets and contribute nothing to the prefactor. Justify the assumptions (L0)--(L3) on
        thermal $\mathrm{AdS}_5$, in particular (L0).
  \item \emph{The symmetry.} Prove invariance under $\tau_2$ and $\iota$ (\Cref{conj:symmetry}), which is equivalent to the
        agreement of the six reductions of \Cref{sec:instantons-physics}. One route is to extend the argument behind
        \Cref{prop:slice} away from $p_2=0$.
  \item \emph{Multiplets.} Prove that $\Delta_N/\Psi$, computed order by order in $Q$, is a power series in $t$. Given
        the formula and its symmetry this is equivalent to \Cref{conj:FN} (\Cref{prop:FN-reduction-full}).
  \item \emph{Modularity.} Prove a modular identity relating the
        formula to the $S^5$ localisation \eqref{eq:S5-index}, the non-abelian extension of the modular property of $G_2$. A
        closed form, exact in $Q$, of the M-string expansion resummed at $v_*$ would give it, together with the Cardy
        limit \cite{KimNahmgoong2017,ChoiKimKimNahmgoong2018,Nahmgoong2019,LeeNahmgoong2020} and the supersymmetric
        Casimir energy \cite{BobevBullimoreKim2015} of the formula.
  \item \emph{The $\mathbb{CP}^2$ contour.} Derive the solid-angle rule \eqref{eq:Omega-rule} from the localisation on
        $\mathbb{CP}^2$, and find its extension beyond $U(2)$, which must produce the negative weight $-1/4$ that
        $U(3)$ requires at $d=5$.
  \item \emph{Other types.} The formula admits a natural extension to the $(2,0)$ theories of types $D$ and $E$. For
        $\g$ simply laced of rank $\rk$ with exponents $m_i$, let $\Zinst=1+O(Q)$ be the $\mathcal N=1^*$ instanton
        partition function of the simply connected group of type $\g$, and $\astar=-\rho\log x$ the principal point
        of its Coulomb branch, where a root $\alpha$ has fugacity $x^{\langle\alpha,\rho\rangle}$. Then
        \begin{equation}
        \label{eq:main-ade}
          \I_\g=\PE\Big[f_0\sum_{i=1}^{\rk}x^{m_i}\Big]\;\Zinst(\astar;Q),
        \end{equation}
        which for $\g=A_{N-1}$ is \Cref{conj:main} divided by the free tensor index. We expect a similar extension to
        the index twisted by an outer automorphism of $\g$. Both will be explored elsewhere; all the evidence in this
        paper is for type $A$.
\end{enumerate}
The structure of the formula at finite $N$, and its relation to Hilbert schemes of points and to giant gravitons, are the
subject of \PaperII{sec:giants}.

\section*{Acknowledgements}
Claude Opus~5.5, Claude Fable~5.1 and Claude Fable~5.2 (Anthropic) were used extensively in this work, for
discovery, including that of the formula~\eqref{eq:main}, analysis, proofs, checks and writing. The authors are responsible for the content of the paper. The work of M.B. is funded by the European Union
(ERC, SYMSPEC, 101171750). The work of R.M. is funded by the UK Engineering and Physical Sciences Research Council (EPSRC), grant EP/Z000106/1.

\appendix
\section{Characters in the index}
\label{app:characters}

This appendix proves \Cref{thm:factorization} and \Cref{prop:halfbps}. We take as given the content of short
multiplets of $\mathfrak{osp}(8^*|4)$ in the Racah--Speiser form of \cite{BuicanHaylingPapageorgakis2016} and the
recombination rules of \cite{CordovaDumitrescuIntriligator2016}.

\subsection{The character formula}

A short multiplet with superconformal primary $\lambda=(E;J;R)$ is the primary tensored with the exterior
algebra of a set $S$ of active Poincar\'e supercharges, reflected into the dominant chamber of
$\mathfrak{so}(6)\oplus\mathfrak{so}(5)$ by the Racah--Speiser algorithm. Its character is then
\begin{equation}
\label{eq:RS}
  \chi_\lambda=\frac{\mathcal A\big[e^{\lambda+\rho}\prod_{\mathcal Q\in S}(1-e^{\mathcal Q})\big]}
  {\mathcal A[e^{\rho}]\,\prod_{P}(1-e^{P})},\qquad
  \mathcal A[f]=\sum_{w\in W(D_3)\times W(B_2)}\varepsilon(w)\,w\cdot f,
\end{equation}
where $\rho$ is the Weyl vector of $\mathfrak{so}(6)\oplus\mathfrak{so}(5)$, $P$ runs over the six momenta, and
$(-1)^F$ gives each supercharge a minus sign. For $\mathcal A$-type multiplets $S$ consists of all supercharges
except $\mathcal Q$, and \eqref{eq:RS} needs no further truncation.

Let $\delta=\{\mathcal Q,\mathcal Q^\dagger\}=E-(J_1+J_2+J_3)-2(R_1+R_2)$. The index \eqref{eq:index-grading}
equals $\Tr(-1)^Fs^{\delta}t^{3(R_1+R_2)+2\sum J}u^{R_1-R_2}z^J$ for any $s$, so it is the full character specialised to
\begin{equation}
  e^{E}=s,\qquad e^{J_a}=p_a/s,\qquad e^{R_1}=x/s^2,\qquad e^{R_2}=y/s^2 ,
\end{equation}
which we call the index point, and the final result must be independent of $s$. The supercharges have $E=\frac12$, $J=(\pm\frac12,\pm\frac12,\pm\frac12)$
with an odd number of minus signs, and $R=(\pm\frac12,\pm\frac12)$. Their characters at the index point are, with
$\{a,b,c\}=\{1,2,3\}$ and $c$ the position of the minus sign in the first three columns,
\begin{equation}
\begin{array}{c|ccc|c}
  R\backslash J & (\frac12,\frac12,-\frac12) & (\frac12,-\frac12,\frac12) & (-\frac12,\frac12,\frac12) & (-\frac12,-\frac12,-\frac12)\\
  \hline
  (\frac12,\frac12) & \multicolumn{3}{c|}{p_ap_b/s^2} & 1\\
  (\frac12,-\frac12) & \multicolumn{3}{c|}{x/p_c} & s^2/y\\
  (-\frac12,\frac12) & \multicolumn{3}{c|}{y/p_c} & s^2/x\\
  (-\frac12,-\frac12) & \multicolumn{3}{c|}{s^2/p_c} & s^4/e_3
\end{array}
\end{equation}
The entry $1$ is $\mathcal Q$. The momenta have characters $p_a$ and $s^2/p_a$.

\subsection{\texorpdfstring{$\mathcal A$}{A}-type multiplets}

\begin{proposition}
\label{prop:Atype}
Let $\mathcal A$ have $\mathfrak{so}(6)$ highest weight $\lambda_J=(J_1,J_2,J_3)$ in orthogonal coordinates and
$\mathfrak{so}(5)_R$ Dynkin labels $[a,b]$. Then
\begin{equation}
  \chi_{\mathcal A}=-(-1)^{2J_1}\,\chi_a(x,y)\,s_{\lambda_J+\frac b2(1,1,1)}(p_1,p_2,p_3)\,\Psi .
\end{equation}
\end{proposition}

The sign $(-1)^{2J_1}$ is the primary's own $(-1)^F$. It is invariant under $W(D_3)$, and
$\lambda_J+\frac b2(1,1,1)$ is integral because $2J_1\equiv b$ modulo $2$ for these multiplets.

\begin{proof}
\emph{Vanishing.} Every Weyl image $w\cdot\big(e^{\lambda+\rho}\prod_S(1-e^{\mathcal Q'})\big)$ contains
$1-e^{w\mathcal Q'}$ for every $\mathcal Q'\in S$. Since $e^{\mathcal Q}=1$, the term vanishes unless
$w^{-1}\mathcal Q\notin S$, that is, unless $w$ fixes $\mathcal Q$. The stabiliser of $\mathcal Q$ is
$S_3\times\mathbb Z_2$: $S_3$ permutes $J_1,J_2,J_3$, and $\mathbb Z_2$ exchanges $R_1$ and $R_2$. This is the Weyl
group of the Levi subalgebra $\mathfrak u(3)\oplus\mathfrak u(2)$.

\emph{Invariance of $S$.} $S_3$ permutes the first three columns of the table and fixes the fourth, and
$\mathbb Z_2$ exchanges the second and third rows and fixes the others. So $S$ is invariant under the surviving Weyl
elements, and $\prod_S(1-e^{\mathcal Q'})$ factors out of the alternating sum:
\begin{equation}
  \chi_{\mathcal A}=\frac{\prod_{\mathcal Q'\in S}(1-e^{\mathcal Q'})}{\prod_P(1-e^P)}\cdot
  \frac{\sum_{w\in S_3\times\mathbb Z_2}\varepsilon(w)\,e^{w(\lambda+\rho)}}{\Delta_{D_3}\,\Delta_{B_2}} ,
\end{equation}
with $\Delta$ the Weyl denominators.

\emph{The factor $\Psi$.} The supercharges in rows $2$--$4$ and columns $1$--$3$, together with the momenta, give
\begin{equation}
  \frac{\prod_a(1-x/p_a)(1-y/p_a)(1-s^2/p_a)}{\prod_a(1-p_a)(1-s^2/p_a)}=\frac{\Psi}{e_3^{\,2}} .
\end{equation}

\emph{Non-Levi roots.} Split each Weyl denominator into its Levi part and the rest:
$\Delta_{D_3}=\Delta_{\mathfrak u(3)}\prod_{a<b}[e_a+e_b]$ and $\Delta_{B_2}=\Delta_{\mathfrak u(2)}[e_1+e_2][e_1][e_2]$.
The row-$1$ supercharges $1-p_ap_b/s^2$ cancel the non-Levi factors of $\Delta_{D_3}$ up to $-e_3/s^3$, and the
column-$4$ supercharges $(1-s^2/y)(1-s^2/x)(1-s^4/e_3)$ cancel those of $\Delta_{B_2}$ up to $s^4/e_3$.

\emph{Levi characters.} What remains is a product of two Levi Weyl characters. The $\mathfrak u(3)$ part is
$s^{-|\lambda_J|-3}e_3\,s_{\lambda_J}(p)$, and the $\mathfrak u(2)$ part, with $R=(a+\frac b2,\frac b2)$, is
$(e_3/s^4)^{b/2+1}s^{-2a}\chi_a(x,y)$.

\emph{Collecting.} Altogether
\begin{equation}
  \chi_{\mathcal A}=-(-1)^{2J_1}\,\Psi\,\chi_a(x,y)\,s_{\lambda_J}(p)\,e_3^{\,b/2}\;
  s^{\,E-|\lambda_J|-2(a+b)-6}.
\end{equation}
The power of $s$ vanishes by the $\mathcal A$-type shortening condition $E=|\lambda_J|+2(a+b)+6$, and
$e_3^{\,b/2}s_{\lambda_J}=s_{\lambda_J+\frac b2(1,1,1)}$.
\end{proof}

\subsection{Recombination classes}

\begin{proof}[Proof of \Cref{thm:factorization}]
Along each recombination $\mathcal L\to\mathcal A\oplus\mathcal X'$ the index of $\mathcal L$ vanishes, so
$\chi_{\mathcal X'}=-\chi_{\mathcal A}$. Every member of a class containing an $\mathcal A$-type therefore has the
character of \Cref{prop:Atype} up to sign. In Dynkin labels $[d_1,d_2,d_3]$,
$\lambda_J=\big(d_1+\frac{d_2+d_3}2,\frac{d_2+d_3}2,\frac{d_3-d_2}2\big)$, so $\mu=\lambda_J+\frac b2(1,1,1)$ is as
stated. By \cite{CordovaDumitrescuIntriligator2016}, an $\mathcal A$-type with $d_3\ge1$ recombines with
$\mathcal A[d_1,d_2,d_3-1]^{[a,b+1]}$, which has the same $(a,\mu)$. At $d_3=0$ the partner is not of type
$\mathcal A$:
\begin{equation}
\begin{array}{lll}
  d_1\ge1: & \mathcal B[d_1-1,d_2,0]^{[a,b+2]}, & \\
  d_1=0<d_2: & \mathcal C[0,d_2-1,0]^{[a,b+3]}, & \\
  d_1=d_2=0: & \mathcal D[0,0,0]^{[a,b+4]}. &
\end{array}
\end{equation}
In terms of $\mu$ this is \Cref{tab:types}. Its sign is
$\chi_{\mathrm{rep}}=-\chi_{\mathcal A}=(-1)^{2J_1}\chi_as_\mu\Psi$ with $2J_1=2d_1+d_2$, so
$\varepsilon=(-1)^{d_2}=(-1)^{\mu_2-\mu_3}$. Since $(a,\mu)$ determines the chain, it determines the class.
\end{proof}

\begin{table}[h]
\centering
\begin{tabular}{@{}llll@{}}
\toprule
$\mu$ & representative & $b$ & $\varepsilon$ \\
\midrule
$\mu_1=\mu_2=\mu_3$ & $\mathcal D[0,0,0]^{[a,b]}$ & $2\mu_3+4$ & $+1$ \\
$\mu_1=\mu_2>\mu_3$ & $\mathcal C[0,\mu_2-\mu_3-1,0]^{[a,b]}$ & $2\mu_3+3+(\mu_2-\mu_3)$ & $(-1)^{\mu_2-\mu_3}$ \\
$\mu_1>\mu_2$ & $\mathcal B[\mu_1-\mu_2-1,\mu_2-\mu_3,0]^{[a,b]}$ & $2\mu_3+2+(\mu_2-\mu_3)$ & $(-1)^{\mu_2-\mu_3}$ \\
\bottomrule
\end{tabular}
\caption{The representative of the class labelled by $(a,\mu)$ in \Cref{thm:factorization}, and the sign
$\varepsilon$ of its character. The representative is the non-$\mathcal A$ end of the chain of recombinations,
determined by the rules of \cite{CordovaDumitrescuIntriligator2016}.}
\label{tab:types}
\end{table}

We have checked \Cref{prop:Atype} against an independent implementation of \eqref{eq:RS}, built from
\cite{CordovaDumitrescuIntriligator2016,BuicanHaylingPapageorgakis2016}, for all $2767$ $\mathcal A$-type multiplets whose
characters start at or below $t^{38}$, at three random rational points each.

\subsection{Half-BPS multiplets}

\begin{proof}[Proof of \Cref{prop:halfbps}]
For $\mathcal D[k,0]$ the active supercharges are those with $R_1=-\frac12$, rows $3$ and $4$ of the table. A Weyl
image survives unless its $W(B_2)$ part maps the half-space $\{R_1=-\frac12\}$ onto a set containing
$(\frac12,\frac12)$. Four of the eight elements survive: the identity and the sign change of $R_2$, which map the
half-space to itself, and the exchange $R_1\leftrightarrow R_2$ and its composite with the sign change, which map
it to $\{R_2=-\frac12\}$. All of $W(D_3)$ survives, and for $\lambda_J=0$ it gives $1$. In the sum, the momenta cancel
the row-$4$ supercharges $s^2/p_a$ and leave $1/\prod_a(1-p_a)$; the supercharge $s^4/e_3$ cancels the root
$e_1+e_2$ of $\Delta_{B_2}$; and the row-$3$ supercharges in columns $1$--$3$ contribute $\prod_a(1-y/p_a)$ on the
coset of the identity and, mapped to row $2$ by $R_1\leftrightarrow R_2$, $\prod_a(1-x/p_a)$ on the other. The
two cosets give
\begin{equation}
  N_{\mathcal D[k,0]}=\frac{x^{k+1}\prod_a(1-y/p_a)-y^{\,k+1}\prod_a(1-x/p_a)}{x-y},
\end{equation}
independent of $s$. This is \eqref{eq:ND}; we have checked it against the implementation of \eqref{eq:RS} for
$k\le12$.
\end{proof}

\section{Proofs}
\label{app:proofs}

The proofs follow the order of \Cref{sec:formula}, with three exceptions: nesting (\Cref{prop:nesting}) comes second, since later proofs use it; \Cref{cor:twisted} is proved together with \Cref{prop:slice}; and \Cref{prop:degree-zero} comes after the slice, with which it shares \Cref{lem:Zk-form}. The numerical checks of the statements proved here are listed in \Cref{app:data}.

\subsection{The expansion in \texorpdfstring{$t$}{t}}
\label{app:expansion}

This subsection proves \Cref{lem:nopoles,prop:degree}.

\begin{proof}[Proof of \Cref{lem:nopoles}]
With $A=A_{Y_i}(s)\ge0$ and $L=L_{Y_j}(s)$, the four monomials are
\begin{equation*}
  X_{ij}=x^{i-j}p_1^{-L}p_2^{A+1},\qquad \frac{X_{ij}}{x}=x^{i-j-1}p_1^{-L}p_2^{A+1},\qquad
  \frac{X_{ij}}{p_1p_2}=x^{i-j}p_1^{-L-1}p_2^{A},\qquad \frac{X_{ij}\,x}{p_1p_2}=x^{i-j+1}p_1^{-L-1}p_2^{A}.
\end{equation*}
The first two contain $p_2^{A+1}\ne1$. The last two equal $1$ only if $A=0$ and $L=-1$, with $j=i$ or $j=i+1$ respectively. But
$L=-1$ means $s\notin Y_j$, while $s\in Y_i\subseteq Y_j$ for $j\ge i$.
\end{proof}

\begin{proof}[Proof of \Cref{prop:degree}]
In $t$, $p_a$ and $Q$ have degree $2$ and $x$ degree $3$. A factor $(1-m)^{\pm1}$ starts at $t^{\pm\min(0,\deg m)}$, with a
non-zero leading coefficient, since $m\ne1$ by \Cref{lem:nopoles}. With $d=3(i-j)+2(A_{Y_i}(s)-L_{Y_j}(s))$, the four
monomials of the factor of $(i,j,s)$ in \eqref{eq:wY}, $X_{ij}/x$, $X_{ij}x/(p_1p_2)$, $X_{ij}$ and $X_{ij}/(p_1p_2)$, have
degrees $d-1$, $d+1$, $d+2$ and $d-2$. So the factor starts at $t^{c(d)}$, with
$c(d)=\min(0,d-1)+\min(0,d+1)-\min(0,d+2)-\min(0,d-2)$, which is $1$ for $|d|\le1$ and $0$ otherwise. Summing over
$(i,j,s)$ and adding $2k$ from $Q^k$ gives $2k+c(Y)$. A removable corner $s$ of a non-empty $Y_i$ has $A_{Y_i}(s)=L_{Y_i}(s)=0$,
so $(i,i,s)$ has $d=0$ and $c(Y)\ge1$.
\end{proof}

The bound is attained: for $N=1$ by \eqref{eq:ZN1}, and for $N=2,3,4$ the coefficient of $t^{2k+1}$ in the $Q^k$ term is
non-zero for every $k\le14$, $12$ and $10$ respectively.

\subsection{Nesting}
\label{app:nesting}

\begin{proposition}
\label{prop:nesting}
At $v_i/v_j=x^{i-j}$, no term of \eqref{eq:ZUN} has a pole. The term of every $N$-tuple
that is not a nested chain $Y_1\subseteq Y_2\subseteq\cdots\subseteq Y_N$ vanishes,
because it contains a factor $1-X_{ij}(s)x/(p_1p_2)$ equal to zero.
\end{proposition}

The proof rests on the following lemma.

\begin{lemma}
\label{lem:corner}
Let $Y,Y'$ be Young diagrams with $Y\not\subseteq Y'$. Then there is a box $s\in Y$ with
\begin{equation}
  A_Y(s)=0 \qquad\text{and}\qquad L_{Y'}(s)=-1 .
\end{equation}
That is, $s$ is the last box of its row in $Y$, and $s$ is the box directly below the
bottom of its column in $Y'$.
\end{lemma}

\begin{proof}
Let $\lambda,\lambda'$ be the row and column lengths of $Y$, and $\eta,\eta'$ those of $Y'$.
Since $Y\not\subseteq Y'$, some column of $Y$ is longer than the same column of $Y'$. Let
$c$ be the largest index with $\lambda'_c>\eta'_c$, and set $r=\eta'_c+1$ and $s=(r,c)$.

Then $r\le\lambda'_c$, so $s\in Y$, and $L_{Y'}(s)=\eta'_c-r=-1$.

It remains to show $A_Y(s)=\lambda_r-c=0$. Since $s\in Y$, we have $\lambda_r\ge c$.
Suppose $\lambda_r>c$. Then $(r,c+1)\in Y$, so $\lambda'_{c+1}\ge r$. By the maximality of
$c$, $\lambda'_{c+1}\le\eta'_{c+1}$. Since $Y'$ is a Young diagram, $\eta'_{c+1}\le\eta'_c=r-1$.
Together these give $\lambda'_{c+1}\le r-1$, a contradiction.
\end{proof}

\begin{proof}[Proof of \Cref{prop:nesting}]
\emph{No poles.} The argument for the denominators in \Cref{lem:nopoles} uses only $s\in Y_i$, so it applies to every
$N$-tuple: no denominator monomial is $1$ at $v_*$.

\emph{Vanishing.} By the monomials displayed in the proof of \Cref{lem:nopoles}, the only numerator monomial that can
equal $1$ is $X_{ij}(s)\,x/(p_1p_2)$, and it does if and only if $j=i+1$, $L_{Y_{i+1}}(s)=-1$ and $A_{Y_i}(s)=0$. If
$Y_i\subseteq Y_{i+1}$ for all $i$, then $s\in Y_{i+1}$ and $L_{Y_{i+1}}(s)\ge0$, so no factor vanishes. If
$Y_i\not\subseteq Y_{i+1}$ for some $i$, \Cref{lem:corner} with $Y=Y_i$ and $Y'=Y_{i+1}$ gives such a box.
\end{proof}

\subsection{Invariance under \texorpdfstring{$\tau_1$}{tau1}}
\label{app:tau1}

This subsection proves \Cref{prop:tau1}. It uses the following identity of Laurent polynomials
\citeloc{Theorem~2.11}{NakajimaYoshioka2003}, \cite{FlumePoghossian2002,BruzzoFucitoMoralesTanzini2002,CarlssonOkounkov2008},
proved there by summing the character of the deformation complex over rows and columns.

\begin{lemma}[Arms and legs]
\label{lem:armleg}
For Young diagrams $Y,Y'$, with $V_Y=\sum_{(r,c)\in Y}p_1^{\,r-1}p_2^{\,c-1}$ and $\bar V_Y$ its image under inverting every monomial,
\begin{equation}
\label{eq:armleg}
  \sum_{s\in Y}p_1^{-L_{Y'}(s)}p_2^{A_Y(s)+1}+\sum_{s\in Y'}p_1^{L_Y(s)+1}p_2^{-A_{Y'}(s)}
  =\bar V_{Y'}+p_1p_2\,V_Y-(1-p_1)(1-p_2)\,V_Y\bar V_{Y'} .
\end{equation}
\end{lemma}

\begin{proof}[Proof of \Cref{prop:tau1}]
For each $(i,j,s)$, the four factors of \eqref{eq:wY} depend only on the monomial $X=X_{ij}(s)$, and they are unchanged
when $X$ is replaced by $p_1p_2/X$:
\begin{equation*}
  \frac{\big(1-p_1p_2/(Xx)\big)\big(1-x/X\big)}{\big(1-p_1p_2/X\big)\big(1-1/X\big)}
  =\frac{\big(1-X/x\big)\big(1-X\,x/(p_1p_2)\big)}{\big(1-X\big)\big(1-X/(p_1p_2)\big)},
\end{equation*}
as one sees by multiplying the numerator and the denominator on the left by $X^2/(p_1p_2)$. Transposition exchanges the
arm and leg of each box: $A_{Y^T}(s^T)=L_Y(s)$ and $L_{Y^T}(s^T)=A_Y(s)$.

For $i=j$, transposition followed by $\tau_1$ sends $X_{ii}(s)=p_1^{-L_{Y_i}(s)}p_2^{A_{Y_i}(s)+1}$ to
$p_1^{L_{Y_i}(s)+1}p_2^{-A_{Y_i}(s)}=p_1p_2/X_{ii}(s)$, so the four factors of each box are invariant.

For $i\ne j$, arms and legs also exchange roles between $Y_i$ and $Y_j$, so consider $(i,j)$ and $(j,i)$ together.
Replacing each monomial $X_{ji}(s)$, $s\in Y_j$, by $p_1p_2/X_{ji}(s)=x^{i-j}p_1^{L_{Y_i}(s)+1}p_2^{-A_{Y_j}(s)}$, the
factors of the pair are those of $x^{i-j}$ times the monomials on the left of \eqref{eq:armleg}, for $(Y,Y')=(Y_i,Y_j)$.
The right of \eqref{eq:armleg} is invariant under transposing $Y$ and $Y'$ together with $p_1\leftrightarrow p_2$, since
transposition exchanges the rows and columns counted by $V_Y$. The left is a sum of monomials with coefficient $1$, so its
list of monomials, and with it the product of the factors of $(i,j)$ and $(j,i)$, is invariant.

Transposition is a bijection on nested chains that preserves $|Y|$, which gives the last statement.
\end{proof}

The proof does not use the nesting, except through \Cref{lem:nopoles}, which makes $w(Y)$ well defined.

\subsection{The slice \texorpdfstring{$p_2=0$}{p2=0}}
\label{app:slice}

This subsection proves \Cref{prop:slice,cor:twisted}. Both proofs, and that of \Cref{prop:degree-zero}, use the
following form of the instanton coefficients.

\begin{lemma}
\label{lem:Zk-form}
For every $k$, the coefficient $Z_k(v)$ of $Q^k$ in the instanton sum \eqref{eq:ZUN} is $P_k/H_k$, with $P_k$ a Laurent
polynomial in $p_1,p_2,x$ and $v$, and $H_k$ a product of factors $1-g$, each $g$ being $p_1^ap_2^b$ with $a,b\ge0$, $a+b\ge1$, or
$(v_\alpha/v_\beta)^{\pm1}p_1^{a+1}p_2^{b+1}$ with $a,b\ge0$.
\end{lemma}

\begin{proof}
By \eqref{eq:chiy}, $Z_k(v)$ is a combination of the characters
$\chi_T(\mathcal M_{N,k},\Omega^{\bullet})$ of the sheaves of forms. The map from $\mathcal M_{N,k}$ to the Uhlenbeck space $\mathcal M_0$ is proper and
$\mathcal M_0$ is affine \cite{Nakajima1999,NakajimaYoshioka2003}, so each is the character of a finitely generated
$\mathbb C[\mathcal M_0]$-module. Hence $Z_k(v)=P_k/H_k$, with $P_k$ a Laurent polynomial and $H_k$ a product of factors
$1-g$, over the characters $g$ of a set of generators of $\mathbb C[\mathcal M_0]$. The ring $\mathbb C[\mathcal M_0]$ of
invariants of the ADHM data $(B_1,B_2,i,j)$ is generated by the traces of words in $B_1,B_2$ and by the matrix entries
of $j\,w\,i$, for words $w$ \cite{LeBruynProcesi1990,Lusztig1998}. Their characters are $p_1^ap_2^b$ with $a,b\ge0$, $a+b\ge1$, and
$(v_\alpha/v_\beta)^{\pm1}p_1^{a+1}p_2^{b+1}$ with $a,b\ge0$, since $ij$ has the character of $B_1B_2$.
\end{proof}

\begin{proof}[Proof of \Cref{prop:slice}]
Let $Z(v)=\sum_kQ^kZ_k(v)$ be the instanton sum \eqref{eq:ZUN} at generic Coulomb parameters $v$, and write $q=p_1$.

\emph{The weight at $p_2=0$.} For $s\in Y_i$ let $A=A_{Y_i}(s)\ge0$. The monomials $X_{ij}(s)$ and $X_{ij}(s)/x$ contain
$p_2^{A+1}$, and $X_{ij}(s)/(p_1p_2)$ and $X_{ij}(s)\,x/(p_1p_2)$ contain $p_2^{A}$. So every term of \eqref{eq:ZUN}, and in particular of
\eqref{eq:main}, is regular at $p_2=0$, and only the boxes with $A=0$, the last box of each row of $Y_i$, survive:
\begin{equation}
\label{eq:w0}
  w_0(Y;v)=\prod_{i,j=1}^N\prod_{\substack{s\in Y_i\\ A_{Y_i}(s)=0}}\frac{1-x\,m_{ij}(s)}{1-m_{ij}(s)},\qquad
  m_{ij}(s)=\frac{v_i}{v_j}\,q^{-L_{Y_j}(s)-1}.
\end{equation}

\emph{Independence of $v$.} By \Cref{lem:Zk-form}, every
$v$-dependent factor of $H_k$ tends to $1$ at $p_2=0$. Since $Z_k(v)|_{p_2=0}$ exists, $P_k$ has a limit there, and
$Z_k(v)|_{p_2=0}$ is a Laurent polynomial in $v$ divided by a product of factors $1-q^a$.

Now set $v_i=\lambda^{n_i}$, with $n\in\mathbb Z^N$ chosen so that distinct monomials in $v$ have distinct degrees in
$\lambda$. As $\lambda\to0$ or $\infty$, every $m_{ij}(s)$ with $i\ne j$ tends to $0$ or $\infty$, and every factor of
\eqref{eq:w0} to $1$ or $x$, so $Z_k(v)|_{p_2=0}$ has finite limits at both ends. A Laurent polynomial in $\lambda$ with
finite limits at $0$ and $\infty$ is constant. So $Z_k(v)|_{p_2=0}$ does not depend on $v$.

\emph{The principal point.} At $v_*$, $m_{ij}(s)=x^{i-j}q^{-L_{Y_j}(s)-1}$ is never $1$: for $i\ne j$ it contains
$x^{i-j}$, and for $i=j$, $s\in Y_i$ gives $L_{Y_i}(s)\ge0$. So every term of \eqref{eq:w0} is regular at $v_*$. The
vanishing factor of a non-nested tuple in \Cref{prop:nesting} has $A=0$, so it survives at $p_2=0$ and the term still
vanishes. Hence $\mathcal Z_N|_{p_2=0}=\sum_Yw_0(Y;v_*)=Z(v)|_{p_2=0}$ for any $v$.

\emph{Far apart.} Let $v_i/v_j\to\infty$ for all $i<j$. Then the factor of $(i,j,s)$ tends to $x$ for $i<j$ and to $1$
for $i>j$. Each $Y_i$ has one box with $A=0$ in each row, so the sum over $N$-tuples becomes a product of $N$ sums over
single diagrams, the $i$-th with each row weighted by $x^{N-i}$. In a single diagram the last box of a row has
$L=\#\{$rows below it of the same length$\}$, so a block of $m$ rows of length $k$ contributes
$\prod_{l=1}^m(x-q^l)/(1-q^l)$. By the $q$-binomial theorem,
\begin{equation}
  \sum_{m\ge0}\frac{(q/x;q)_m}{(q;q)_m}\big(x^{n+1}Q^k\big)^m
  =\frac{(q\,x^nQ^k;q)_\infty}{(x^{n+1}Q^k;q)_\infty}=\PE\Big[\frac{x^n(x-q)\,Q^k}{1-q}\Big].
\end{equation}
The product over $k\ge1$ and $n=0,\dots,N-1$ is
\begin{equation*}
  \mathcal Z_N\big|_{p_2=0}=\PE\Big[\frac{(x-q)\,Q}{(1-q)(1-Q)}\sum_{n=0}^{N-1}x^n\Big],
\end{equation*}
and multiplying by the prefactor of \eqref{eq:main} at $p_2=0$, $\PE\big[x\sum_{n=0}^{N-1}x^n/(1-q)\big]$, gives
\eqref{eq:slice}.
\end{proof}

\begin{proof}[Proof of \Cref{cor:twisted}]
By \Cref{lem:Zk-form}, at $v_*$ every factor of $H_k$ is $1-g$ with $g$ a monomial of positive degree in $p_1,p_2$,
so $H_k(v_*)\ne0$; with \Cref{prop:nesting}, the $Q^k$ coefficient of $\mathcal Z_N$ is $P_k(v_*)/H_k(v_*)$, and
$H_k(v_*)=1$ at $p_1=p_2=0$. The coefficient is regular
at $p_2=0$, and by $\tau_1$ at $p_1=0$, so $P_k(v_*)$ has no negative powers of $p_1,p_2$, and the coefficient is regular
at $p_1=p_2=0$: the two limits may be taken in either order. For $a=Q$, \eqref{eq:slice} at $p_1=0$ is
$\PE\big[x\sum_{n=0}^{N-1}x^n/(1-Q)\big]$, which is \eqref{eq:twisted}. For $a=p_2$, the terms $Q^k$, $k\ge1$, vanish as
$Q\to0$, and the prefactor at $p_1=0$ is $\PE\big[x\sum_{n=0}^{N-1}x^n/(1-p_2)\big]$; the case $a=p_1$ follows by $\tau_1$.
\end{proof}

\subsection{Poles of degree zero}
\label{app:degree}

\begin{proposition}
\label{prop:degree-zero}
For every $N$ and every $k$, the $Q^k$ term of $\mathcal Z_N$ is a ratio of a Laurent polynomial in $p_1,p_2,x$ and a
product of factors $1-g$ with $g$ monomials of positive $t$-degree. So every coefficient of its $t$-expansion is a Laurent
polynomial in $(u,z_1,z_2)$.
\end{proposition}

We work in the Laurent polynomial ring $\mathbb Q[p_1^{\pm1},p_2^{\pm1},x^{\pm1}]$, a unique factorisation domain. A
monomial is \emph{primitive} if its exponent vector is not a proper multiple of an integer vector.

\begin{lemma}
\label{lem:binomial-coprime}
Let $m,g\ne1$ be monomials, and let $f$ be an irreducible element dividing both $1-m$ and $1-g$. Then $m$ and $g$ are
powers of a single primitive monomial.
\end{lemma}

\begin{proof}
The zero set of $f$ in the torus $(\mathbb C^*)^3$ is a hypersurface contained in $\{m=1\}\cap\{g=1\}$. If the exponent
vectors of $m$ and $g$ are linearly independent, this intersection is a finite union of translates of a subtorus of
codimension two, which contains no hypersurface.
\end{proof}

\begin{lemma}
\label{lem:directions}
Let $g=x^{-2m}p_1^{\alpha}p_2^{\beta}$ with $m\ge1$ and $\alpha,\beta\ge1$. For every nested chain $Y$, every $i,j$ and
$s\in Y_i$, neither denominator monomial of \eqref{eq:wY}, $X_{ij}(s)$ or $X_{ij}(s)/(p_1p_2)$, is a power $g^c$ with
$c\in\mathbb Q\setminus\{0\}$.
\end{lemma}

\begin{proof}
With $A=A_{Y_i}(s)\ge0$ and $L=L_{Y_j}(s)$, the two monomials are $x^{i-j}p_1^{-L}p_2^{A+1}$ and $x^{i-j}p_1^{-L-1}p_2^{A}$.
If $c>0$, the power of $x$ gives $i<j$, so $s\in Y_i\subseteq Y_j$ and $L\ge0$; the power of $p_1$ is then at most $0$,
whereas it should be $c\alpha>0$. If $c<0$, the power of $p_2$ should be $c\beta<0$, whereas it is $A+1$ or $A$, both
non-negative.
\end{proof}

\begin{proof}[Proof of \Cref{prop:degree-zero}]
By \Cref{lem:Zk-form}, $Z_k(v)=P_k/H_k$, with $P_k$ a Laurent polynomial and $H_k$ a product of factors $1-g$, with
$g=p_1^ap_2^b$, $a+b\ge1$, or $g=(v_\alpha/v_\beta)^{\pm1}p_1^{a+1}p_2^{b+1}$, $a,b\ge0$. At $v_*$ these are $p_1^ap_2^b$, of degree $2(a+b)\ge2$, and
$x^np_1^{a+1}p_2^{b+1}$ with $|n|\le N-1$, of degree $3n+2(a+b)+4$; none is $1$. By \Cref{prop:nesting} the terms of
\eqref{eq:ZUN} are regular at $v_*$, so the $Q^k$ term of $\mathcal Z_N$ is $P_k(v_*)/H_k(v_*)$. Write $H_k(v_*)=H_0H_+$,
where $H_0$ collects the factors $1-g$ with $g$ of degree zero, namely
\begin{equation*}
  g=x^{-2m}p_1^{a+1}p_2^{b+1},\qquad a,b\ge0,\quad a+b=3m-2,\quad 1\le 2m\le N-1,
\end{equation*}
and $H_+$ the factors with $g$ of non-zero degree; replacing $1-g$ by $-g(1-g^{-1})$ where the degree is negative,
$H_+$ is a monomial times a product of factors $1-g$ with $g$ of positive degree. For $N\le2$ there are no factors of
degree zero and $H_0=1$.

Write the $Q^k$ term in lowest terms as $R/d$. It is also the sum of the $w(Y)$ over nested chains with $|Y|=k$, so $d$
divides the product $D$ of the denominators of \eqref{eq:wY} over these chains, as well as $H_0H_+$. Let $f$ be an
irreducible factor of $d$ that divides $H_0$, so $f$ divides some $1-g$ of $H_0$ and some factor $1-m$ of $D$, with $m$ a
denominator monomial of a nested chain. By \Cref{lem:binomial-coprime}, $m$ and $g$ are powers of one primitive monomial,
so $m=g^c$ for some rational $c\ne0$, which \Cref{lem:directions} excludes. So $d$ is coprime to $H_0$ and divides $H_+$,
and the $Q^k$ term is $R\,(H_+/d)/H_+$.
\end{proof}

The poles at $z_1^c=z_2^c$, which single chains do have, are covered as well: $H_k(v_*)$ has no factor of degree zero
without $x$. From $k=9$ on, for $N\ge3$, single chains also have denominators of degree zero that contain $x$, the first
being $X_{13}(s)=x^{-2}p_2^3$ for $Y=((3),(3),(3))$; by \Cref{lem:directions} none lies in the direction of a factor of
$H_0$, so they cancel in the sum.

\subsection{The chiral-algebra limits}
\label{app:perturbative}

\begin{proof}[Proof of \Cref{prop:perturbative}]
At $x=p_1$, each factor $1-m$ of the summand has $m$ a monomial in $p_1,p_2$. Since $A_{Y_i}(s)\ge0$, the monomials of
$1-X_{ij}(s)$ and $1-X_{ij}(s)/x$ contain $p_2^{A+1}\ne1$, so these factors never vanish. The remaining factors are
\begin{equation}
  1-\frac{X_{ij}(s)\,x}{p_1p_2}=1-x^{i-j+1}p_1^{-L-1}p_2^{A},\qquad
  1-\frac{X_{ij}(s)}{p_1p_2}=1-x^{i-j}p_1^{-L-1}p_2^{A},
\end{equation}
with $A=A_{Y_i}(s)$ and $L=L_{Y_j}(s)$. None is identically zero on a nested chain: the first would need $j=i+1$ and
$L_{Y_{i+1}}(s)=-1$, i.e.\ $s\notin Y_{i+1}$, and the second $i=j$ and $L_{Y_i}(s)=-1$. So each factor that vanishes at
$x=p_1$ has a non-zero power of $x$ and a simple zero there. The order of vanishing of the summand is $n_{\mathrm{zero}}-n_{\mathrm{pole}}$, where
\begin{align}
  n_{\mathrm{zero}}&=\#\{(i,j,s):s\in Y_i,\ A_{Y_i}(s)=0,\ L_{Y_j}(s)=i-j\},\\
  n_{\mathrm{pole}}&=\#\{(i,j,s):s\in Y_i,\ A_{Y_i}(s)=0,\ L_{Y_j}(s)=i-j-1\}.
\end{align}

We map each pole $(i,j,s)$ to the zero $(i-1,j,s)$. A pole has $j<i$: for $j\ge i$, nesting gives
$Y_i\subseteq Y_j$, so $L_{Y_j}(s)\ge L_{Y_i}(s)\ge0>i-j-1$. Then $L_{Y_j}(s)=i-j-1\ge0$, so $s\in Y_j\subseteq Y_{i-1}$. The row of $s$ in $Y_{i-1}$ is at most as long as in
$Y_i$, where $s$ ends it, so $A_{Y_{i-1}}(s)=0$. Finally $L_{Y_j}(s)=(i-1)-j$, so $(i-1,j,s)$ is a zero. The map is
injective, so $n_{\mathrm{zero}}\ge n_{\mathrm{pole}}$. A zero $(i,j,s)$ is in its image exactly when $i<N$ and $A_{Y_{i+1}}(s)=0$, so
\begin{equation}
  n_{\mathrm{zero}}-n_{\mathrm{pole}}=\#\{\text{zeros }(i,j,s):\ i=N\ \text{or}\ A_{Y_{i+1}}(s)>0\}.
\end{equation}
For every removable corner $s$ of $Y_N$, $(N,N,s)$ is a zero with $i=N$. A non-empty chain has $Y_N\ne\emptyset$, so
$n_{\mathrm{zero}}-n_{\mathrm{pole}}\ge1$. The coefficient of $Q^k$ in $\mathcal Z_N$ is a finite sum of such summands for $k\ge1$, so it
vanishes at $x=p_1$. By \Cref{prop:tau1} the same holds at $x=p_2$.
\end{proof}

\begin{proof}[Proof of \Cref{prop:inst-W}]
At $x=p_1p_2$, each block of four factors in \eqref{eq:wY} becomes
\begin{equation}
  \frac{\big(1-m/(p_1p_2)\big)\big(1-m\big)}{\big(1-m\big)\big(1-m/(p_1p_2)\big)},
  \qquad m=X_{ij}(s)=(p_1p_2)^{i-j}p_1^{-L_{Y_j}(s)}p_2^{A_{Y_i}(s)+1}.
\end{equation}
This equals $1$ provided its denominator does not vanish. Suppose $m=1$. Then
$A_{Y_i}(s)=j-i-1$ and $L_{Y_j}(s)=i-j$. The first gives $i<j$, so nesting gives $s\in Y_j$ and
$L_{Y_j}(s)\ge0$, contradicting $L_{Y_j}(s)=i-j<0$. Suppose $m=p_1p_2$. Then
$A_{Y_i}(s)=j-i$ and $L_{Y_j}(s)=i-j-1$. The first gives $i\le j$, so again $s\in Y_j$,
contradicting $L_{Y_j}(s)<0$. Hence every nested chain has weight $1$ at $x=p_1p_2$.

Nested chains are in bijection with plane partitions of height at most $N$ (\Cref{sec:pp}), and the last equality is
MacMahon's generating function for such plane partitions \cite{MacMahon1915}, \cite{StanleyEC2}.
\end{proof}

\subsection{The weights at large \texorpdfstring{$N$}{N}}
\label{app:closed}

This subsection proves \Cref{prop:closed}. Let $A(s)$ be the arm of a box $s$ of $\pi$ in its layer.

\begin{lemma}[An empty layer]
\label{lem:layer}
For every plane partition $\pi$ and every $N\ge h(\pi)$,
\begin{equation*}
  \frac{w_{N+1}(\pi)}{w_N(\pi)}=\prod_{s=(r,c,k)\in\pi}
  \frac{\big(1-m_s/x\big)\big(1-m_s\,x/(p_1p_2)\big)}{\big(1-m_s\big)\big(1-m_s/(p_1p_2)\big)},\qquad
  m_s=x^{N+1-k}\,p_1^{\,r}\,p_2^{\,A(s)+1}.
\end{equation*}
\end{lemma}

\begin{proof}[Proof of \Cref{lem:layer}]
The chain of $\pi$ of length $N+1$ is the chain of length $N$ with an empty diagram added at the top. Relabel its
diagrams so that the old $Y_i$ becomes $Y_{i+1}$ and the new empty diagram is $Y_1$. The factors of \eqref{eq:wY} with
both $Y_i$ and $Y_j$ old are unchanged, since they depend on $i$ and $j$ only through $i-j$, and the empty diagram has no
boxes. The new factors pair each box $s=(r,c)$ of an old $Y_i$ with the empty diagram, for which $L(s)=-r$; in the new
labelling the difference of indices is $i$, and the box lies in layer $k=N+1-i$. So the new factor is that of
\eqref{eq:wY} with $X_{ij}(s)$ replaced by $m_s=x^{N+1-k}p_1^{\,r}p_2^{\,A(s)+1}$.
\end{proof}

\begin{proof}[Proof of \Cref{prop:closed}]
For a box $s=(r,c,k)$ of $\pi$ with arm $A=A(s)$ in its layer, let
\begin{equation*}
  \zeta_N(s)=\frac{1-x^{N+1-k}p_1^{\,r-1}p_2^{\,A}}{1-x^{N-k}p_1^{\,r}p_2^{\,A+1}} .
\end{equation*}
With $m=x^{N+1-k}p_1^{\,r}p_2^{\,A+1}$,
\begin{equation*}
  \frac{\zeta_{N+1}(s)}{\zeta_N(s)}=\frac{1-mx/(p_1p_2)}{1-m}\cdot\frac{1-m/x}{1-m/(p_1p_2)},
\end{equation*}
the factor of the box $s$ in \Cref{lem:layer}. So by \Cref{lem:layer} the ratio $w_N(\pi)/\prod_s\zeta_N(s)$ does not depend on $N\ge h(\pi)$. Along a row of length
$\lambda$ in a layer, the arms take the values $0,\dots,\lambda-1$, as $c-1$ does, so $\prod_s\zeta_N(s)=\zeta_N(\pi)$.
Hence $w_N(\pi)=w_\infty(\pi)\zeta_N(\pi)$ for every $N\ge h(\pi)$, with $w_\infty(\pi)=w_{h(\pi)}(\pi)/\zeta_{h(\pi)}(\pi)$.
Finally, $w_{h(\pi)}(\pi)$ is a non-zero rational function by \Cref{lem:nopoles}, and no factor of $\zeta_{h(\pi)}(\pi)$
vanishes or is singular: the monomials in the numerators carry $x^{h(\pi)+1-k}$ with $k\le h(\pi)$, and those in the
denominators contain $p_1p_2$. So $w_\infty(\pi)$ is a non-zero rational function.
\end{proof}

\subsection{The large-\texorpdfstring{$N$}{N} limit}
\label{app:largeN}

This subsection proves \Cref{thm:sugra}: part (i) from the absence of poles of degree zero, and part (ii) from
Okounkov's theorem. Part (ii) needs $w_\infty(\pi)$ in the language of Donaldson--Thomas theory, which is the only
place in this paper where the characters of plane partitions enter.

\paragraph{The limit: part (i).}
Part (i) rests on the following lemma, which uses \Cref{prop:degree-zero} and \Cref{lem:binomial-coprime} of
\Cref{app:degree}, and no characters. We work in the Laurent polynomial ring $L=\mathbb Q[p_1^{\pm1},p_2^{\pm1},x^{\pm1}]$
and in $L[X]$, both unique factorisation domains, with $t$-degrees $2,2,3$ for $p_1,p_2,x$.

\begin{lemma}
\label{lem:Rk}
For $k\ge1$, let $\zeta(\pi;X)$ be $\zeta_N(\pi)$ of \eqref{eq:closed} with $x^N$ replaced by a variable $X$, and
$R_k(X)=\sum_{|\pi|=k}w_\infty(\pi)\,\zeta(\pi;X)$, so that $R_k(x^N)$ is the $Q^k$ term of $\mathcal Z_N$ for $N\ge k$
(\Cref{cor:XN}) and $R_k(0)=\sum_{|\pi|=k}w_\infty(\pi)$. Then $R_k(X)$ can be written as
\begin{equation*}
  R_k(X)=\frac{A_k(X)}{H_k\,\prod_j\big(1-X\,m_j\big)},
\end{equation*}
with $A_k\in L[X]$, $H_k$ a finite product of factors $1-g$ with $g$ a monomial of positive $t$-degree, and finitely many
$m_j=x^{-k_j}p_1^{a_j}p_2^{b_j}$ with $1\le k_j\le k$ and $a_j,b_j\ge1$.
\end{lemma}

\begin{proof}
By \eqref{eq:closed} and the definition of $w_\infty(\pi)$ through \eqref{eq:wY}, each $w_\infty(\pi)\zeta(\pi;X)$ is a product of factors
$(1-g)^{\pm1}$, with $g\ne1$ a monomial in $p_1,p_2,x$, and of factors $(1-Xx^{-k'}p_1^{\,r}p_2^{\,c})^{-1}$ and
$1-Xx^{1-k'}p_1^{\,r-1}p_2^{\,c-1}$ for the boxes $(r,c,k')$ of $\pi$. Write $R_k=A/D$ in lowest terms in $L[X]$. Every
irreducible factor of $D$ divides some $1-g$ or some $1-Xx^{-k'}p_1^{\,r}p_2^{\,c}$. Call an irreducible factor $f$ of $D$
\emph{bad} if it does not involve $X$ and divides some $1-g$ with $g$ of $t$-degree zero. We show that there is none. Let
$f$ be bad.
\begin{enumerate}[label=(\alph*)]
  \item $f$ divides no $1-g'$ with $g'$ of non-zero $t$-degree: by \Cref{lem:binomial-coprime}, $g'$ and $g$ would be
        powers of one primitive monomial, which then has degree zero, and so would $g'$.
  \item $x$ is not a root of unity modulo $f$: if $f$ divides $1-x^n$, then by \Cref{lem:binomial-coprime} $g$ is a power
        of $x$, of degree zero, so $g=1$.
  \item For $N\ge k$, $R_k(x^N)$ is the $Q^k$ term of $\mathcal Z_N$ (\Cref{cor:XN}). By \Cref{prop:degree-zero} its
        denominator in lowest terms is a product of factors of binomials $1-g'$ with $g'$ of positive degree, so by (a) it is
        prime to $f$. Since $f$ divides $D(x^N)\ne0$ and $A(x^N)=R_k(x^N)\,D(x^N)$, it follows that $f$ divides
        $A(x^N)$.
  \item Let $K$ be the field of fractions of $L/(f)$, and $\bar A\in K[X]$ the reduction of $A$. By (c), $\bar A$
        vanishes at $\bar x^N$ for every $N\ge k$, and by (b) these are pairwise distinct. So $\bar A=0$, that is, $f$
        divides every coefficient of $A$, which contradicts lowest terms.
\end{enumerate}
So every irreducible factor of $D$ either divides some $1-Xx^{-k'}p_1^{\,r}p_2^{\,c}$, or divides some $1-g$ with $g$ of
non-zero degree, and then also $1-g^{-1}=-g^{-1}(1-g)$, so we may take $g$ of positive degree. Multiplying $A$ and $D$ by the
complementary factors gives the stated form.
\end{proof}

\begin{proof}[Proof of \Cref{thm:sugra}(i)]
Fix $D$. By \Cref{prop:degree}, for every $N$ the $Q^k$ term of $\mathcal Z_N$ contributes only from $t^{2k+1}$ on, so
through $t^D$ only $k\le(D-1)/2$ contribute. Fix such a $k$ and let $N\ge k$, so that this term is $Q^kR_k(x^N)$. By
\Cref{lem:Rk},
\begin{equation*}
  R_k(x^N)-R_k(0)=\frac{A_k(x^N)-A_k(0)\prod_j(1-x^Nm_j)}{H_k\prod_j(1-x^Nm_j)} .
\end{equation*}
Every monomial of the numerator contains $x^N$, so has $t$-degree at least $3N-c_k$, with $c_k$ independent of $N$. In the
denominator, every factor of $H_k$ and every $1-x^Nm_j$, of degree at least $3(N-k)+4$, is $1$ minus a monomial of positive
degree, so it expands as $1+O(t)$. Hence $R_k(x^N)$ and $R_k(0)$ agree through $t^{3N-c_k-1}$. In
particular $R_k(0)$ has an expansion in $t$ with Laurent polynomial coefficients, and since $Q^kR_k(x^N)$ starts at
$t^{2k+1}$ for every $N\ge k$, so does $Q^kR_k(0)$; so the sum \eqref{eq:Iinf} converges order by order in $t$, and only
$k\le(D-1)/2$ contribute to it through $t^D$. Finally, the prefactors $\PE[f_0(1-x^N)/(1-x)]$ and $\PE[f_0/(1-x)]$ agree
through $t^{3N+2}$, since $f_0$ starts at $t^3$. Taking $N_0\ge(D-1)/2$ with $3N_0-c_k>D$ for every $k\le(D-1)/2$ and
$3N_0+2\ge D$ proves (i).
\end{proof}

We have checked \Cref{lem:Rk} directly for $k\le5$, by exact factorisation of the reduced denominator of $R_k(X)$: no
factor of degree zero survives, although single weights $w_\infty(\pi)$ have the factor $1-p_1/p_2$ from $k=2$ on.

\paragraph{Characters: part (ii).}
Set $t_1=p_1$, $t_2=p_2$, $t_3=x^{-1}$ (equivariant weights, not the fugacity $t$), and $\kappa=t_1t_2t_3=p_1p_2/x$. The box
character of a plane partition $\pi$ is
\begin{equation}
\label{eq:Vpi}
  V_\pi=\sum_{(r,c,k)\in\pi}t_1^{\,r-1}t_2^{\,c-1}t_3^{\,k-1},
\end{equation}
$\bar V_\pi=V_\pi(t^{-1})$ is its image under inverting every monomial, and $\det V$ is the product of the monomials of a
character $V$. For a finite character $\sum_gm_g\,g$ with no trivial monomial, $\PE[\sum_gm_g\,g]=\prod_g(1-g)^{-m_g}$ and
$\hat a\big(\sum_g m_gg\big)=\prod_g\big(g^{1/2}-g^{-1/2}\big)^{-m_g}$. Let
\begin{equation}
\label{eq:Tvir}
  T^{\mathrm{vir}}_\pi=V_\pi-\frac{\bar V_\pi}{\kappa}
  +\frac{(1-t_1)(1-t_2)(1-t_3)}{\kappa}\,V_\pi\bar V_\pi
\end{equation}
be the virtual tangent character of the Hilbert scheme of points of $\mathbb C^3$ at the fixed point
$\pi$ \cite{MaulikNekrasovOkounkovPandharipande2006}. The input from Young diagrams is \Cref{lem:armleg}.

\begin{proposition}
\label{prop:vertex}
For every plane partition $\pi$, with $P=(1-t_1)(1-t_2)(1-t_3)$, the character
$C^0_\pi=\kappa V_\pi-\bar V_\pi+PV_\pi\bar V_\pi$ has no trivial monomial, and
\begin{equation}
\label{eq:Winf-vertex}
  w_\infty(\pi)=(-1)^{|\pi|}\det(\bar V_\pi)\,\PE\big[-C^0_\pi\big]=\big(-\kappa^{1/2}\big)^{|\pi|}\,\hat a\big(T^{\mathrm{vir}}_\pi\big).
\end{equation}
\end{proposition}

\begin{proof}
Let $N\ge h(\pi)$. For a monomial $m$, $\PE\big[(1-x^{-1})(m+p_1p_2/m)\big]$ is $x^{-1}$ times the four factors of
\eqref{eq:wY} with $X_{ij}(s)$ replaced by $m$, so
$w_N(\pi)=x^{N|\pi|}\PE[(1-x^{-1})T]$ with $T=\sum_{i,j}\sum_{s\in Y_i}\big(X_{ij}(s)+p_1p_2/X_{ij}(s)\big)$. Collect the terms of $T$
with a given $x^{i-j}$: they are $\sum_{s\in Y_i}X_{ij}(s)$ and $\sum_{s\in Y_j}p_1p_2/X_{ji}(s)$. By \Cref{lem:armleg} with $Y=Y_i$,
$Y'=Y_j$,
\begin{equation*}
  T=\sum_{i,j=1}^Nx^{i-j}\Big(\bar V_{Y_j}+p_1p_2V_{Y_i}-(1-p_1)(1-p_2)V_{Y_i}\bar V_{Y_j}\Big).
\end{equation*}
The diagram $Y_j$ is the layer $k=N+1-j$ of $\pi$, so $\sum_jx^{-j}\bar V_{Y_j}=x^{-N}\bar V_\pi$ and
$\sum_ix^{i}V_{Y_i}=x^NV_\pi$, where the sums run over all $N$ layers, empty or not. Summing the geometric series,
\begin{equation*}
  (x^{-1}-1)\,T=x^{-N}\bar V_\pi+C^0_\pi-\kappa\,x^N V_\pi .
\end{equation*}
The left side has no trivial monomial by \Cref{lem:nopoles}: its monomials are $X_{ij}(s)$, $p_1p_2/X_{ij}(s)$,
$X_{ij}(s)/x$ and $p_1p_2/(xX_{ij}(s))$. Neither has $x^{-N}\bar V_\pi$, whose monomials carry $x^{k-1-N}$ with
$k\le N$, nor $\kappa x^NV_\pi$, whose monomials contain $p_1p_2$. So $C^0_\pi$ has no trivial monomial. Splitting the
plethystic exponential accordingly, and using
$x^{N|\pi|}\PE[-x^{-N}\bar V_\pi]=\prod_{g\in\bar V_\pi}(x^N-g)=(-1)^{|\pi|}\det(\bar V_\pi)\,\PE[-x^NV_\pi]$,
\begin{equation*}
  w_N(\pi)=(-1)^{|\pi|}\det(\bar V_\pi)\,\PE\big[-C^0_\pi\big]\;\PE\big[x^N(\kappa-1)V_\pi\big].
\end{equation*}
The last factor is $\zeta_N(\pi)$, since $V_\pi$ has the monomials $x^{1-k}p_1^{\,r-1}p_2^{\,c-1}$.
Comparing with \Cref{prop:closed} gives the first equality in \eqref{eq:Winf-vertex}.

For the second, $C^0_\pi=\kappa\,T^{\mathrm{vir}}_\pi$. Since $\prod_a(1-t_a^{-1})=-\kappa^{-1}\prod_a(1-t_a)$, the
character \eqref{eq:Tvir} satisfies $(T^{\mathrm{vir}}_\pi)^\vee=-\kappa\,T^{\mathrm{vir}}_\pi$. Hence
$\PE[-\kappa T^{\mathrm{vir}}_\pi]=\prod_g(1-g^{-1})^{-m_g}=\det(T^{\mathrm{vir}}_\pi)^{1/2}\,
\hat a(T^{\mathrm{vir}}_\pi)$. Finally $\det(\bar V_\pi)=\det(V_\pi)^{-1}$, and
$\det(T^{\mathrm{vir}}_\pi)=\kappa^{|\pi|}\det(V_\pi)^2$, because the signed product of the monomials of
$(1-t_1)(1-t_2)(1-t_3)$ is $1$.
\end{proof}

The K-theoretic vertex is invariant under permutations of $(t_1,t_2,t_3)$ acting on $\pi$, so in particular
$w_\infty(\pi^T)=\tau_1w_\infty(\pi)$ for the layer-wise transpose $\pi^T$.

\begin{theorem}[Nekrasov, Okounkov]
\label{thm:DT}
\begin{equation}
\label{eq:ZDT}
  Z_\infty:=\sum_\pi\big(-\kappa^{1/2}Q\big)^{|\pi|}\,\hat a\big(T^{\mathrm{vir}}_\pi\big)
  =\PE\Big[\frac{xQ\,(1-p_1/x)(1-p_2/x)(1-p_1p_2)}{(1-x)(1-p_1)(1-p_2)(1-Q)(1-y)}\Big].
\end{equation}
\end{theorem}

\begin{proof}
$Z_\infty$ is the K-theoretic Donaldson--Thomas partition function of points on $\mathbb C^3$ with equivariant weights
$(p_1,p_2,x^{-1})$. Its closed form was conjectured by Nekrasov \cite{Nekrasov2005} and proved by
Okounkov \citeloc{Theorem~3.3.6}{Okounkov2015}; in our variables it is \eqref{eq:ZDT}.
\end{proof}

As a check of conventions, we have verified \eqref{eq:ZDT} with the weights $w_\infty(\pi)$ of \eqref{eq:closed} in exact
rational arithmetic at a random rational point $(p_1,p_2,x)$, through $Q^9$. This is the only input from Donaldson--Thomas theory in this paper; its geometric meaning, and the
Calabi--Yau fivefold of \cite{NekrasovOkounkov2014}, are discussed in \PaperII{sec:enumerative}.

\begin{proof}[Proof of \Cref{thm:sugra}(ii)]
By \eqref{eq:Iinf}, \Cref{prop:vertex} and \eqref{eq:ZDT}, $\I_{U(\infty)}$ is the plethystic exponential of
$f_0/(1-x)$ plus the letter in \eqref{eq:ZDT}. The sum of these two letters equals the letter of \eqref{eq:sugra}
identically, as a rational function of $p_1,p_2,Q,x$. Summing \eqref{eq:ND} as geometric series in $x$ and $y$
gives the generating function
\begin{equation}
\label{eq:ND-gen}
  \frac{\prod_{a<b}(1-zp_ap_b)}{(1-zx)(1-zy)}=1-z\,e_3+\sum_{k\ge1}z^k\,N_{\mathcal D[k,0]} ,
\end{equation}
whose left side at $z=1$ is $\PE[x+y-e_2]$; the term $z\,e_3$ is the Dirac equation, a null state of the free multiplet
$\mathcal D[1,0]$ only. So the numerator of the letter in \eqref{eq:sugra} is $\sum_{k\ge1}N_{\mathcal D[k,0]}$.
\end{proof}

\subsection{The reduction of \Cref{conj:FN}}
\label{app:reduction}

We need two rings. Every monomial of the index is
$m=p_1^{\alpha}p_2^{\beta}Q^{\gamma}x^{\nu}$, with $(\alpha,\beta,\gamma,\nu)\in\mathbb Z^4$, of $t$-degree
$d(m)=2(\alpha+\beta+\gamma)+3\nu$. Let $R$ be the ring of formal sums of such monomials with integer
coefficients, finitely many in each $t$-degree and $t$-degrees bounded below. Through
$t^{d}u^{\nu}z_1^{\alpha-\gamma}z_2^{\beta-\gamma}$ it is a subring of $\mathbb Z[u^{\pm1},z_1^{\pm1},z_2^{\pm1}]((t))$,
so it is a domain. It contains the index and every character. The second ring is $\mathfrak B[[Q]]$, with
$\mathfrak B=\mathbb Z[[x,p_1,p_2]][x^{-1}]$: power series in $Q$ whose coefficients are power series in
$x,p_1,p_2$ with finitely many negative powers of $x$. It is also a domain. Write
$D_k=[Q^k]\,\Delta_N$, and $\Theta=(x-p_1)(x-p_2)(x-p_1p_2)$.

\begin{proposition}[Reduction of \Cref{conj:FN}, precise form]
\label{prop:FN-reduction-full}
Assume \Cref{conj:symmetry}.
\begin{enumerate}[label=(\roman*)]
  \item $\Psi=e_3^{\,2}\,\Psi^\circ$ with $\Psi^\circ$ a unit of $R$. So $F_N:=\Delta_N/\Psi\in R$ exists and is
        $S_3\times\mathbb Z_2$-invariant, and it has a unique expansion \eqref{eq:FN} with $f_N(a,\mu)\in\mathbb Z$,
        $a\ge0$ and $\mu\in\mathbb Z^3$ dominant ($\mu_1\ge\mu_2\ge\mu_3$), finitely many in each $t$-degree.
  \item \Cref{conj:FN} holds if and only if every monomial of $F_N$ has $\gamma\ge0$.
  \item Every monomial of $\Delta_N$ satisfies
        \begin{equation*}
          \alpha,\beta,\gamma\ge1,\qquad \nu\ge1-\min(\alpha,\beta,\gamma).
        \end{equation*}
        In particular, $D_k$ lies in $p_1p_2\,x^{1-k}\,\mathbb Z[[x,p_1,p_2]]$.
  \item \Cref{conj:FN} holds if and only if
        \begin{enumerate}[label=(\alph*)]
          \item for every $k\ge1$, $D_k$ vanishes at $x=p_1$, at $x=p_2$ and at $x=p_1p_2$; and
          \item the unique $F^Q_N\in\mathfrak B[[Q]]$ with $\Psi F^Q_N=\Delta_N$, which exists by (a) and (iii), has finitely many
                terms in each $t$-degree, and $t$-degrees bounded below.
        \end{enumerate}
\end{enumerate}
\end{proposition}

\begin{proof}[Proof of \Cref{prop:FN-reduction-full}]
(i) In $t$, $x-p_a=-t^2z_a(1-tu/z_a)$ and $y-p_a=-t^2z_a\big(1-t/(uz_a)\big)$, and $z_1z_2z_3=1$, so
$\Psi=t^{12}\prod_a(1-tu/z_a)\big(1-t/(uz_a)\big)/(1-t^2z_a)$, which is $e_3^2$ times a unit of $R$. By \Cref{prop:degree,prop:degree-zero} $\Delta_N\in R$; by \Cref{conj:symmetry} it is invariant, and so is $\Psi$. Each $t$-degree of $F_N$ is an invariant
Laurent polynomial in $(x,p_1,p_2,p_3)$. The group $S_3\times\mathbb Z_2$, with $\mathbb Z_2$ acting as
$x\mapsto e_3/x$, is the Weyl group of $\{(g,h)\in U(3)\times U(2):\det g=\det h\}$, whose maximal torus has
coordinates $(p_1,p_2,p_3;x,y)$ with $xy=e_3$. Its irreducible characters are $\chi_a(x,y)\,s_\mu(p)$ with
$a\ge0$ and $\mu$ dominant, and they form a $\mathbb Z$-basis of the invariants. Each is homogeneous in $t$, of degree
$3a+2|\mu|$.

(ii) If every $\mu_3\ge0$, then every term of \eqref{eq:FN} is a polynomial in $p_1,p_2,p_3$ and $y=e_3/x$,
so $\gamma\ge0$. Conversely, fix a $t$-degree and let $m$ be the least $\mu_3$ occurring in it. The terms with
$\mu_3=m$ contribute $Q^m(p_1p_2)^m\sum f_N(a,\mu)\,x^a s_{(\mu_1-m,\mu_2-m)}(p_1,p_2)$ to the coefficient of $Q^m$, and
the other terms contribute only to higher powers of $Q$. Since the $x^as_\lambda(p_1,p_2)$ are linearly independent,
$m<0$ gives a monomial with $\gamma<0$.

(iii) Every monomial of $\Delta_N$ has $\gamma\ge1$: every monomial of the $Q^k$ term of $\mathrm{PLog}\,\I_{U(N)}$ has $\gamma=k$, and $\Delta_N=O(Q)$
(\Cref{prop:level0}). $S_3$ permutes $(\alpha,\beta,\gamma)$ at fixed $\nu$, and $\iota$ maps
$(\alpha,\beta,\gamma,\nu)$ to $(\alpha+\nu,\beta+\nu,\gamma+\nu,-\nu)$. Applying both to the bound $\gamma\ge1$ gives the
claim.

(iv) In $\mathfrak B[[Q]]$,
\begin{equation}
\label{eq:Psi-Qadic}
  \Psi=-Q\,p_1p_2\,\Theta\,U,\qquad
  U=\frac{(1-Q/x)(1-p_1Q/x)(1-p_2Q/x)}{(1-p_1)(1-p_2)(1-Q)},
\end{equation}
because $x-Q=x(1-Q/x)$, $(y-p_1)(y-p_2)=p_1p_2(1-p_2Q/x)(1-p_1Q/x)$ and
$y-Q=-Q(x-p_1p_2)/x$. $U$ is a unit of $\mathfrak B[[Q]]$.

Suppose (a) and (b). By (iii), $g_k:=x^{k-1}D_k=p_1p_2h_k$ with $h_k\in\mathbb Z[[x,p_1,p_2]]$. For $c\in\{p_1,p_2,p_1p_2\}$, which lies
in the maximal ideal of $\mathbb Z[[x,p_1,p_2]]$, the substitution $x=c$ is a well-defined homomorphism to the domain
$\mathbb Z[[p_1,p_2]]$, and $g|_{x=c}=0$ implies $(x-c)\mid g$ in $\mathbb Z[[x,p_1,p_2]]$: write $g=\sum_\nu g_\nu x^\nu$ with $\nu\ge0$ and use
$x^\nu-c^\nu=(x-c)(x^{\nu-1}+\dots+c^{\nu-1})$. Condition (a) is a statement about the rational function $D_k$, regular at the three points; it gives
$g_k|_{x=c}=0$. Indeed, write $g_k=A/B$ in lowest terms, with $A,B$ polynomials and $B(c)\ne0$. The $t$-expansion of
$A/B$ is $g_k$, so $Bg_k=A$ in $R$, hence in $\mathbb Z[[x,p_1,p_2]]$, and the substitution gives $B(c)\,g_k|_{x=c}=A(c)=0$.
Since $\mathbb Z[[p_1,p_2]]$ is a domain, $h_k$ vanishes at the three points. Dividing successively by
$x-p_1$, $x-p_2$, $x-p_1p_2$, using $p_2-p_1\ne0$ and $(p_1p_2-p_1)(p_1p_2-p_2)\ne0$, gives
$g_k\in p_1p_2\Theta\,\mathbb Z[[x,p_1,p_2]]$, so $D_k\in p_1p_2\Theta\mathfrak B$. Then $F^Q_N=-U^{-1}\sum_{k\ge1}Q^{k-1}D_k/(p_1p_2\Theta)$
lies in $\mathfrak B[[Q]]$, and all its monomials have $\alpha,\beta,\gamma\ge0$. By (b) it lies in $R$. The products
$\Psi F^Q_N$ in $R$ and in $\mathfrak B[[Q]]$ are the same finite sums, so $\Psi F^Q_N=\Delta_N$ in $R$ and
$F^Q_N=F_N$. Hence $F_N$ has $\gamma\ge0$, and \Cref{conj:FN} follows by (ii).

Conversely, assume \Cref{conj:FN}. Every term $\chi_as_\mu$ with $\mu_3\ge0$ has $\alpha,\beta,\gamma\ge0$ and
$\nu\ge-\gamma$, so $F_N\in R\cap\mathfrak B[[Q]]$. As before $\Psi F_N=\Delta_N$ holds in $\mathfrak B[[Q]]$, so
$F^Q_N=F_N$, which gives (b). By \eqref{eq:Psi-Qadic}, $D_k=-p_1p_2\Theta\,[Q^{k-1}](UF_N)$, which gives (a).
\end{proof}

\begin{proof}[Proof that condition (iv)(a) holds for every $N$]
Each summand of $D_k$ is regular at the three points (\Cref{prop:perturbative,prop:inst-W}), and by the same
propositions every $Q^k$ coefficient of $\mathcal Z_N$, $k\ge1$, vanishes at $x=p_1$ and at $x=p_2$,
and at $x=p_1p_2$ it is that of $\chi_{W_{\mathfrak{gl}(N)}}$. The prefactor of \eqref{eq:main} does not depend on $Q$. For the
Casimirs, at $x=p_1$ one factor of $\prod_a(1-x/p_a)$ in the first form of \eqref{eq:ND} vanishes, and $y=p_2Q$, so
$\chi_{\mathcal D[k,0]}|_{x=p_1}=p_1^k/(1-p_1)$; at $x=p_1p_2$ one factor of $\prod_a(1-y/p_a)$ vanishes, $y=Q$, and
$\chi_{\mathcal D[k,0]}|_{x=p_1p_2}=Q^k/(1-Q)$. So at $x=p_1$ the $Q^k$ coefficients of $\sum_{l\le N}\chi_{\mathcal D[l,0]}$
vanish, and at $x=p_1p_2$ they are $\min(k,N)$, those of $\mathrm{PLog}\,\chi_{W_{\mathfrak{gl}(N)}}=\sum_n\min(n,N)Q^n$. Hence
$D_k$ vanishes at the three points; by $\tau_1$, $x=p_2$ follows from $x=p_1$.
\end{proof}

Of the six zeros of $\Psi$, $x=p_1$, $x=p_2$ and $x=p_1p_2$ give condition (a). In the
$Q$-expansion the other three factors $x-Q$, $y-p_1$, $y-p_2$ are $x$, $-p_1$, $-p_2$ times units of
$\mathfrak B[[Q]]$, by \eqref{eq:Psi-Qadic}. The first gives no condition, since $x$ is invertible in $\mathfrak B$, and the
other two require $D_k$ to be divisible by $p_1p_2$, which holds by (iii) and is \Cref{prop:slice} on the slices $p_1=0$ and
$p_2=0$.

\subsection{The instanton expansion of \texorpdfstring{$F_N$}{F\_N}}
\label{app:level1}
\label{sec:layers}
\label{sec:instanton-levels}

This subsection proves \eqref{eq:level1-gf}, which uses no conjecture, and then, assuming \Cref{conj:FN}, gives the
multiplets that first appear at one and at two instantons (\Cref{prop:triangular,prop:layer0}). Write $F_N=\sum_{j\ge0}F_N^{[j]}$, with
$F_N^{[j]}$ the terms of \eqref{eq:FN} with $\mu_3=j$, and
\begin{equation}
  \mathfrak F_N^{[j]}(x;p_1,p_2)=\sum_{\mu_3=j}f_N(a,\mu)\,x^a\,s_{(\mu_1-j,\mu_2-j)}(p_1,p_2)
\end{equation}
for the generating function of the classes with $\mu_3=j$, which first appear at $j+1$ instantons. The lowest term of
$F_N^{[j]}$ in $Q$ is $Q^j(p_1p_2)^j\,\mathfrak F_N^{[j]}$. Each $\mathfrak F_N^{[j]}$ is a finite computation with
rational functions of $x,p_1,p_2$.

\begin{lemma}[The $Q$-expansion fixes the classes]
\label{prop:triangular}
Assume \Cref{conj:FN}. For every $k\ge1$, $F_N^{[k-1]}$ is determined by $[Q^1]\mathcal Z_N,\dots,[Q^k]\mathcal Z_N$
and the $F_N^{[j]}$ with $j<k-1$. Explicitly,
\begin{gather}
  [Q^k]\,\Delta_N=\Psi_1\,(p_1p_2)^{k-1}\,\mathfrak F_N^{[k-1]}+\big(\text{terms from }F_N^{[j]},\ j<k-1\big),\\
  \Psi_1=[Q^1]\,\Psi=-\frac{p_1p_2\,(x-p_1)(x-p_2)(x-p_1p_2)}{(1-p_1)(1-p_2)} ,\notag
\end{gather}
and $F_N^{[k-1]}$ is recovered from $\mathfrak F_N^{[k-1]}$ by $x^a\mapsto\chi_a(x,y)$ and
$s_{(\lambda_1,\lambda_2)}(p_1,p_2)\mapsto s_{(\lambda_1+k-1,\,\lambda_2+k-1,\,k-1)}(p_1,p_2,p_3)$.
\end{lemma}

\begin{proof}
$\Psi=Q\Psi_1+O(Q^2)$, and $F_N^{[j]}=O(Q^j)$ with lowest term $Q^j(p_1p_2)^j\mathfrak F_N^{[j]}$. Hence the only
contribution of $F_N^{[k-1]}$ to $[Q^k]\Delta_N$ is the displayed one. The left side is determined by
$[Q^1]\mathcal Z_N,\dots,[Q^k]\mathcal Z_N$, through the plethystic logarithm, and by the $Q$-expansions of the $\chi_{\mathcal D[l,0]}$, $l\le N$. Since the $x^a s_\lambda(p_1,p_2)$ are linearly
independent, $\mathfrak F_N^{[k-1]}$ fixes the integers $f_N(a,\mu)$ with $\mu_3=k-1$, and hence $F_N^{[k-1]}$.
\end{proof}

\begin{proposition}[One-instanton multiplets]
\label{prop:layer0}
Assume \Cref{conj:FN}. For every $N\ge2$, the classes of $\Delta_N$ with $\mu_3=0$ are, with multiplicities,
\begin{gather}
\label{eq:tower}
  \mathcal T_N=\sum_{m\ge0}(-1)^{m+1}\sum_{j=0}^{N-2}\mathcal E_m\big[(m+1)(N-1)-1+j\big],\\
  \mathcal E_0[a]=\mathcal D[0,0,0]^{[a,4]},\qquad \mathcal E_m[a]=\mathcal C[0,m-1,0]^{[a,m+3]}\quad(m\ge1).\notag
\end{gather}
\end{proposition}

The tower begins
$-\sum_{a=N-2}^{2N-4}\mathcal D[0,0,0]^{[a,4]}+\sum_{a=2N-3}^{3N-5}\mathcal C[0,0,0]^{[a,4]}-\cdots$.

\begin{proof}[Proof of \eqref{eq:level1-gf} and of \Cref{prop:layer0}]
The prefactor of \eqref{eq:main} does not depend on $Q$ and $\mathcal Z_N=1+O(Q)$, so
$[Q^1]\,\mathrm{PLog}\,\I_{U(N)}=[Q^1]\,\mathcal Z_N$. From \eqref{eq:ND}, since the $y$-part of its second form is $O(Q^k)$,
$[Q^1]\chi_{\mathcal D[k,0]}=x^{k-3}(x-p_1)(x-p_2)(x-p_1p_2)/\big((1-p_1)(1-p_2)\big)$ for $k\ge2$, and
$(x-p_1)(x-p_2)/\big(x(1-p_1)(1-p_2)\big)$ for $k=1$. Subtracting these from \eqref{eq:Z1} gives \eqref{eq:level1-gf},
which uses no conjecture. Given \Cref{conj:FN}, dividing by $\Psi_1$,
\begin{equation*}
  \mathfrak F_N^{[0]}=-\frac{x^{N-2}\,(1-x^{N-1})}{(1-x)(1-x^{N-1}p_1p_2)}
  =-\sum_{m\ge0}(p_1p_2)^m\sum_{j=0}^{N-2}x^{(m+1)(N-1)-1+j} .
\end{equation*}
Since $(p_1p_2)^m=s_{(m,m)}(p_1,p_2)$, $f_N(a,(m,m,0))=-1$ for $a$ in the $m$-th block, and $f_N(a,\mu)=0$ for every
other $\mu$ with $\mu_3=0$. The multiplicity of a class is $\varepsilon f_N$; by \Cref{tab:types} the representative of
$(a,(m,m,0))$ is $\mathcal E_m[a]$, with $\varepsilon=(-1)^m$, which gives \eqref{eq:tower}.
\end{proof}

\begin{corollary}
\label{cor:layer0}
Given \Cref{conj:FN}, the classes with $\mu_3=0$ contribute to $F_N$
\begin{equation}
\label{eq:layer0}
  F_N^{[0]}=-\frac{x\,S(x)-y\,S(y)}{x-y},\qquad
  S(v)=\frac{v^{N-2}\,(1-v^{N-1})}{(1-v)\prod_{b<c}(1-v^{N-1}p_bp_c)} .
\end{equation}
\end{corollary}

\begin{proof}
By \Cref{prop:triangular}, $F_N^{[0]}=-\sum\chi_a\,s_{(m,m,0)}$ over the labels of \eqref{eq:tower}. Now
$s_{(m,m,0)}(p_1,p_2,p_3)$ is the complete symmetric polynomial $h_m$ of $(p_1p_2,p_1p_3,p_2p_3)$, so the sum over $m$ is
$1/\prod_{b<c}(1-zp_bp_c)$ at $z=v^{N-1}$, and $\sum_a c_a\chi_a=(x\,g(x)-y\,g(y))/(x-y)$ for
$g(v)=\sum_ac_av^a$.
\end{proof}

\paragraph{Two instantons.}
By \Cref{cor:XN}, for $N\ge2$, $[Q^2]\,\mathrm{PLog}\,\I_{U(N)}$ is determined by the single box and the three plane
partitions with $|\pi|=2$, and depends on $N$ only through $x^N$; so do the $Q^2$ terms of the Casimir characters, up to
terms in $y$ that enter only for $k\le2$. $F_N^{[0]}$ enters $[Q^2]\,\Delta_N$ through $\Psi F_N^{[0]}$. In
\eqref{eq:layer0} the part $x\,S(x)$ depends on $N$ only through $x^N$, while $y\,S(y)$ is of order $y^{N-1}=O(Q^{N-1})$, so its contribution to $\Psi F_N^{[0]}$, with $\Psi=O(Q)$, is $O(Q^N)$ and
enters at $Q^2$ only for $N=2$. So, by \Cref{prop:triangular}, $\mathfrak F_N^{[1]}$ is a single rational function of
$x,p_1,p_2,x^N$ for every $N\ge3$; for $N=2$ the term
$y\,S(y)$ also enters.

\section{The giant-graviton bootstrap}
\label{app:bootstrap}

This appendix describes the giant-graviton computation of the $A_{N-1}$ index used in \Cref{sec:gg-comparison}. It does
not use \Cref{conj:main} as input; how far each tier is independent of it is discussed in \Cref{app:independence}.

\subsection{The expansion}
Write $\I_{A_{N-1}}=(\I_{U(\infty)}/\I_{U(1)})\,E_N$. The giant-graviton expansion of
\cite{AraiFujiwaraImamuraMoriYokoyama2020} organises $E_N$ by M2-brane giants wrapping one of two two-spheres in $S^4$:
\begin{equation}
\label{eq:twocycle-app}
  E_N=\sum_{k,l\ge0}x^{kN}\,y^{\,lN}\,G_{kl},
\end{equation}
with $G_{kl}$ independent of $N$, and $G_{00}=1$. The terms with $k+l=n$ form the $n$-giant sector. We call the order
of a term of $G_{kl}$ relative to its leading power $t^{3nN}$ its G-order.

\subsection{Assumptions}
\begin{itemize}
  \item[(G1)] The two-cycle form \eqref{eq:twocycle-app}.
  \item[(G2)] The exact values $E_0=1/\I_{U(\infty)}$ and $E_1=\I_{U(1)}/\I_{U(\infty)}$, the indices of the empty theory
        and of one free tensor multiplet; at $N=0$ we use the convention $\I_{A_{-1}}=1/\I_{U(1)}$, that is
        $\I_{U(0)}=1$.
  \item[(G3)] $G_{20}$ is the index of the $U(2)_1\times U(2)_{-1}$ ABJM theory, the worldvolume theory of two coincident giants,
        continued to the 6d fugacities \cite{Imamura2022}; see \cite{ChenDoreyMoriyamaMoulandSanli2026} for a relation
        between the ABJM and $(2,0)$ indices.
  \item[(G4)] There is no three-giant term below G-order $15$.
  \item[(G5)] $E_{-M}=0$ for every $M\ge1$, as observed for the expansion in \cite{GaiottoLee2021,Imamura2022}.
  \item[(G6)] No term with four or more giants contributes to the equations $E_{-M}=0$ at the orders read in the
        three-giant extraction. At $N\le-2$ this does not follow from (G7).
  \item[(G7)] For $n\ge4$, the $n$-giant sector has no term below G-order $6n-3$, the onset that holds for $n=1,2$
        and is (G4) for $n=3$.
\end{itemize}

\subsection{Construction}
\begin{enumerate}
  \item \emph{One giant.} $G_{10}$ is the continued single-giant index of
        \cite{AraiFujiwaraImamuraMoriYokoyama2020}, and $G_{01}$ its image under $u\to u^{-1}$.
  \item \emph{Two giants.} $G_{20}$ is computed from (G3) through G-order $20$, and $G_{02}$ is its Weyl image. The mixed
        sector $G_{11}$ is then fixed by the $N=1$ equation of (G2). Through G-order $17$, (G4) says that no three-giant
        term enters that equation. This fixes the two-giant sector through G-order $17$, and $E_N$ through $t^{6N+17}$. The $N=0$
        equation is an independent test through $t^{14}$; at $t^{15}$--$t^{17}$ it also receives three-giant terms
        and is tested jointly with the next step.
  \item \emph{G-orders 18--20.} Here the $N=1$ equation also receives three-giant terms. These are fixed from the
        equations $E_{-M}=0$, $M=1,\dots,4$, of (G5), which determine the three-giant sector through G-order $17$. Through them,
        the two-giant sector is fixed through G-order $20$ and $E_N$ through $t^{6N+20}$.
\end{enumerate}
By (G4), three giants first enter $E_N$ at $t^{9N+15}$, and by (G7) four or more at $t^{12N+21}$ or later, beyond every
range used at $N\ge0$; at negative $N$ the higher sectors are excluded by (G6). The two-giant sector of $E_N$ at G-order $d$
enters at $t^{6N+d}$, which gives the tiers of \Cref{tab:tiers}. The three-giant sector obtained from negative $N$ is
independently tested against the continued $U(3)$ ADHM index at G-orders $15$--$17$. At G-order $21$ the mixed
three-giant sectors read from the negative-$N$ equations, again assuming no term with four or more giants, disagree
with the formula \PaperII{sec:en-t21}. This order lies beyond every range of \Cref{tab:tiers}: it first enters the
$A_1$ index at $t^{39}$.

\paragraph{The continuation of (G3).}
At the 6d point one adjoint letter of the ABJM theory has negative degree, so its localisation formula does not converge
and must be continued: the flux lattice is split into chambers and rays, the rays are resummed in closed form, and the
residues at tachyonic poles that cross the contour are added. The continued index reproduces the exact 4d $\mathcal N=4$
$U(2)$ sector and the direct flux sum wherever no tachyon is present. The dictionary between its fields and the 6d
fugacities is given in \PaperII{sec:en-adhm}.

\subsection{Independence}
\label{app:independence}

The first tier of \Cref{tab:tiers}, the single-giant expansion, is independent of the formula. For the other tiers
three caveats bear on independence.
\begin{enumerate}
  \item The giant-graviton expansion (G1) is itself conjectural, so agreement supports both sides.
  \item One input of the bootstrap holds for the formula by construction: (G2), since \eqref{eq:main} is $1$ at
        $N=0$ and $\PE[f]$ at $N=1$ (\Cref{sec:nested}).
        The bootstrap also imposes the Weyl symmetry $u\to u^{-1}$ on the giants of the second cycle; for the formula
        this is $\iota$, which is part of \Cref{conj:symmetry}, so the comparison also tests it. The external inputs
        beyond the single giant are (G1) and (G3).
  \item The formula's own continuation in $N$ vanishes at negative $N$ \PaperII{sec:Phi}, but identifying it with the
        continuation used in (G5) needs (G1). That the formula has the form (G1) is a conjecture in \PaperII{conj:Vn}, proved there
        only for a single column. So the last tier tests the formula jointly with (G5) and (G6). The middle tier uses (G5) only
        through (G4), whose only derivation is at negative $N$, from (G5) and (G6), and which
        cannot be tested at $N=0$ or $N=1$.
\end{enumerate}

\section{The \texorpdfstring{$\mathbb{CP}^2$}{CP2} comparison}
\label{app:contour}

This appendix gives the degree bound and the contour rule used in \Cref{sec:CP2}.

\paragraph{The degree bound.}
A monomial of $t$-degree $T$ and $u$-degree $\nu$ has $d=(T-\nu)/2$. The letters
$x$, $y$ and $p_a$ satisfy $|\nu|\le d$, and so do all monomials of the index: those of the Casimir characters, which are
polynomials in these letters over $(1-p_1)(1-p_2)(1-Q)$ by \eqref{eq:ND-gen}, and, given \Cref{conj:symmetry}, those of
$\Delta_N$ by \Cref{prop:FN-reduction-full}(iii). So $T\le3d$, and the deviation $-\chi_{N+1}(x,y)+O(t^{3N+4})$ of
\eqref{eq:leading-finite-N}, checked for $N\le10$, has $d\ge N+1$: \eqref{eq:main} equals $\I_{U(\infty)}$ for $d\le N$. At $d=N+1$ the deviation
is the single term $-x^{N+1}$; for $U(2)$ it lowers the coefficient of $x^3$ from the $3$ partitions of $3$ in
$\I_{U(\infty)}$ to $2$.
We have computed the $U(2)$ brackets of the formula through $d=10$.

\paragraph{The contour rule.}
The prescription of \cite{KimKimKimLee2013}, as we read it, keeps at each fixed point the residues with that point's
$\epsilon_+$ formally positive, and in the flux sectors only $z=0$. At $d=4$, for $U(2)$, this does not give a Laurent
polynomial. The $d=4$ bracket of the formula lies within the single-giant tier of \Cref{sec:gg-comparison}, with which
it agrees. Searching for a contour that reproduces the
formula's brackets, we find the following. No weighting of the zero-flux residues alone gives the $d=4$ bracket, so
the flux sector $(1,-1)$ must contribute beyond $z=0$. A single rule reproduces the $U(2)$ brackets for every $d\le10$.
In the flux sector labelled $n$, with $n=2$ for $(1,-1)$ and $n=0$ for zero flux, keep $z=0$, and give each pole of each
term the weight
\begin{equation}
\label{eq:Omega-rule}
  \sum_{\ell\in C}\Omega_n(A_\ell,B_\ell),
\end{equation}
summed over the set $C$ of fixed points $\ell$ whose factors carry the pole, which sits at
$z_\ell=q_{\ell,1}^{A_\ell}q_{\ell,2}^{B_\ell}$ in the flux-shifted variable and equivariant parameters of $\ell$. Here
$\Omega_n$ is the solid angle of the cone $\{A\ge n,\ B\ge n\}$, each cone of the fan of $\mathbb{CP}^2$ counting as
$120^\circ$: $1/3$ at its apex, $1/2$ on its edges, $1$ inside and $0$ outside. The flux weights through $d=9$ were read off
fits; the zero-flux rule, the additivity over the fixed points and all of $d=10$ are predictions that hold. The rule
agrees with that of \cite{KimKimKimLee2013} for $d\le3$, and gives weight $0$ to the Higgsing poles of the one-loop
factor. For $U(3)$, applied root by root, it holds at $d=4$, where the weights of \cite{KimKimKimLee2013} fail, and fails
at $d=5$, where one class of poles, in the flux sector $(2,0,-2)$, needs weight $-1/4$.

The weights \eqref{eq:Omega-rule} are those of a solid-angle sum, of Brion type \cite{Brion1988}, over the tangent cones of the fixed
points pushed out by the flux; for $U(2)$ they are the Brion--Vergne average \cite{BrionVergne1999} over the resolutions of the wall where the
three $\epsilon_+$ cannot all be positive. Such averages are non-negative, so the weight $-1/4$ that $U(3)$ needs at $d=5$ is not an average of this kind; it, and a
derivation of \eqref{eq:Omega-rule} from the localisation on $\mathbb{CP}^2$, are open. Consistently with
\Cref{sec:principal}, the vacuum fluxes of \cite{KimKimKimLee2013} are given by twice the Weyl vector, along the diagonal part of
the Nahm pole.

\section{Data and checks}
\label{app:data}

The computational statements in the text were obtained in one of two ways. Exact statements were checked in rational
arithmetic, symbolically or at random rational points. Statements order by order in $t$ were checked by expanding both
sides at random points $(u,z_1,z_2)$ modulo random $31$-bit primes, with several independent pairs of point and prime (four for the direct symmetry tests); a false
identity of Laurent polynomials passes at a random point with probability of order (degree)/(prime). The
ranges are given where each statement is made. Integer data, such as the multiplicities $f_N(a,\mu)$, were obtained from
overdetermined linear systems at many such points and two primes, which gave the same integers.

Besides the tests of conjectures reported in the text, we have checked several statements that are proved for every
$N$, as a control on the proofs and on the code:
\begin{itemize}
  \item the absence of poles of $t$-degree zero (\Cref{prop:degree-zero}), in exact arithmetic at $z_1=z_2$, where
        single terms do have poles, and on the candidate loci of \Cref{app:degree}, for $N=3,4,5$ and $k\le8,7,5$;
  \item \Cref{prop:slice}, in exact arithmetic at a rational point $(p_1,x)$, through $Q^8,Q^6,Q^5,Q^4$ for $N=1,2,3,4$;
  \item \Cref{cor:twisted}, for $N=2,3,4$ through $Q^{12},Q^{10},Q^8$;
  \item \Cref{lem:layer,prop:closed}, in exact arithmetic, for every plane partition with $|\pi|\le6$ and
        $N=h(\pi),\dots,h(\pi)+3$.
\end{itemize}

\begin{table}[h]
\centering
\begin{tabular}{@{}lccc@{}}
\toprule
$N$ & (i) direct, all of $S_3\times\mathbb Z_2$, mod $p$ & (ii) direct, $\tau_2,\iota$, exact & (iii) indirect: multiplet fits \\
\midrule
$2$ & $t^{32}$ & $t^{30}$ & $t^{50}$ \\
$3$ & $t^{38}$ & $t^{24}$ & $t^{50}$ \\
$4$ & --- & $t^{20}$ & $t^{50}$ \\
$5,\dots,8$ & --- & --- & $t^{38}$ \\
\bottomrule
\end{tabular}
\caption{Orders in $t$ through which \Cref{conj:symmetry} has been tested.}
\label{tab:sym-tests}
\end{table}

\begin{table}[h]
\centering
\small
\begin{tabular}{@{}rrrr@{\qquad}rrrr@{}}
\toprule
$n$ & $A_1$ & $A_2$ & $A_3$ & $n$ & $A_1$ & $A_2$ & $A_3$ \\
\midrule
12 & 53 & 26 & 31 & 32 & \textit{310704} & \textit{101574} & 165039 \\
13 & $-$72 & $-$36 & $-$48 & 33 & \textbf{$-$465914} & \textit{$-$145560} & \textit{$-$246690} \\
14 & 108 & 69 & 93 & 34 & \textbf{694713} & \textit{212691} & \textit{366261} \\
15 & $-$178 & $-$130 & $-$166 & 35 & \textbf{$-$1031262} & \textit{$-$314394} & \textit{$-$538194} \\
16 & 309 & 240 & 285 & 36 & \textbf{1525546} & \textit{465381} & \textit{783816} \\
17 & $-$510 & $-$372 & $-$414 & 37 & \textbf{$-$2251356} & \textit{$-$682752} & \textit{$-$1134138} \\
18 & 845 & 560 & 603 & 38 & \textbf{3319524} & \textit{988695} & \textit{1640175} \\
19 & $-$1374 & $-$786 & $-$852 & 39 & \textbf{$-$4894012} & \textbf{$-$1410556} & \textit{$-$2377996} \\
20 & 2172 & 1077 & 1245 & 40 & \textbf{7214919} & \textbf{1986714} & \textit{3461181} \\
21 & \textit{$-$3308} & $-$1434 & $-$1832 & 41 & \textbf{$-$10633584} & \textbf{$-$2775060} & \textit{$-$5049990} \\
22 & \textit{4980} & 2034 & 2868 & 42 & \textbf{15664415} & \textbf{3871313} & \textit{7371888} \\
23 & \textit{$-$7464} & $-$3048 & $-$4530 & 43 & \textbf{$-$23052468} & \textbf{$-$5424180} & \textit{$-$10734450} \\
24 & \textit{11157} & 4782 & 7139 & 44 & \textbf{33869967} & \textbf{7659345} & \textit{15561270} \\
25 & \textit{$-$16644} & $-$7482 & $-$10842 & 45 & \textbf{$-$49659716} & \textbf{$-$10901908} & \textbf{$-$22441102} \\
26 & \textit{25083} & 11667 & 16173 & 46 & \textbf{72645273} & \textbf{15603819} & \textbf{32227644} \\
27 & \textit{$-$38136} & \textit{$-$17668} & $-$23640 & 47 & \textbf{$-$106022862} & \textbf{$-$22357332} & \textbf{$-$46164798} \\
28 & \textit{58197} & \textit{25929} & 34392 & 48 & \textbf{154381729} & \textbf{31921459} & \textbf{66085264} \\
29 & \textit{$-$88824} & \textit{$-$36858} & $-$50004 & 49 & \textbf{$-$224325588} & \textbf{$-$45263034} & \textbf{$-$94658574} \\
30 & \textit{135463} & \textit{51625} & 73749 & 50 & \textbf{325375320} & \textbf{63653670} & \textbf{135741039} \\
31 & \textit{$-$205776} & \textit{$-$72018} & $-$109950 & & & & \\
\bottomrule
\end{tabular}
\caption{Coefficient of $t^n$ in the unrefined index $\I_{A_{N-1}}(t;u=z_a=1)$ from \Cref{conj:main}.
Roman: also given by the single-giant expansion of \cite{AraiFujiwaraImamuraMoriYokoyama2020}. Italic: beyond
it, and in agreement with the giant-graviton bootstrap of \Cref{app:bootstrap}; the top three italic orders of each
column use (G5), (G6) (\Cref{tab:tiers}). Bold: predictions of \Cref{conj:main} alone. Orders $t^0$--$t^{11}$ are $1,0,0,0,0,0,3,-6,12$ followed by
$-18,27,-36$ ($A_1$) and $-14,18,-18$ ($A_2$, $A_3$).}
\label{tab:unrefined}
\end{table}

The multiplet fits of \Cref{sec:sym-tests,sec:decomposition} use $320$ random points for $N\le8$ through $t^{38}$, and
$160$ points together with their Adams powers (all fugacities raised to the same power, as needed to evaluate
plethystic logarithms) for $N\le4$ through $t^{50}$, modulo each of two primes.

The checks of \eqref{eq:leading-finite-N}, of the twisted limits keeping $y$ and of \eqref{eq:ZDT} were re-run for
this version.

\bibliographystyle{alphaurl}
\bibliography{refs}

\newcommand{\etalchar}[1]{$^{#1}$}
\begin{thebibliography}{CDM{\etalchar{+}}26}

\bibitem[AFI{\etalchar{+}}20]{AraiFujiwaraImamuraMoriYokoyama2020}
Reona Arai, Shota Fujiwara, Yosuke Imamura, Tatsuya Mori, and Daisuke Yokoyama.
\newblock Finite-{N} corrections to the {M}-brane indices.
\newblock {\em JHEP}, 11:093, 2020.
\newblock \href {https://arxiv.org/abs/2007.05213} {\path{arXiv:2007.05213}},
  \href {https://doi.org/10.1007/JHEP11(2020)093}
  {\path{doi:10.1007/JHEP11(2020)093}}.

\bibitem[AGT10]{AldayGaiottoTachikawa2009}
Luis~F. Alday, Davide Gaiotto, and Yuji Tachikawa.
\newblock {L}iouville correlation functions from four-dimensional gauge
  theories.
\newblock {\em Lett. Math. Phys.}, 91:167--197, 2010.
\newblock \href {https://arxiv.org/abs/0906.3219} {\path{arXiv:0906.3219}},
  \href {https://doi.org/10.1007/s11005-010-0369-5}
  {\path{doi:10.1007/s11005-010-0369-5}}.

\bibitem[AKL26]{ArbesfeldKoolLaarakker2026}
Noah Arbesfeld, Martijn Kool, and Ties Laarakker.
\newblock {Vafa-Witten invariants from wall-crossing for framed sheaves}, 2
  2026.
\newblock \href {https://arxiv.org/abs/2602.07898} {\path{arXiv:2602.07898}}.

\bibitem[BBK15]{BobevBullimoreKim2015}
Nikolay Bobev, Mathew Bullimore, and Hee-Cheol Kim.
\newblock Supersymmetric {C}asimir energy and the anomaly polynomial.
\newblock {\em JHEP}, 09:142, 2015.
\newblock \href {https://arxiv.org/abs/1507.08553} {\path{arXiv:1507.08553}},
  \href {https://doi.org/10.1007/JHEP09(2015)142}
  {\path{doi:10.1007/JHEP09(2015)142}}.

\bibitem[BBMR08]{BhattacharyaBhattacharyyaMinwallaRaju2008}
Jyotirmoy Bhattacharya, Sayantani Bhattacharyya, Shiraz Minwalla, and Suvrat
  Raju.
\newblock Indices for superconformal field theories in 3, 5, and 6 dimensions.
\newblock {\em JHEP}, 02:064, 2008.
\newblock \href {https://arxiv.org/abs/0801.1435} {\path{arXiv:0801.1435}},
  \href {https://doi.org/10.1088/1126-6708/2008/02/064}
  {\path{doi:10.1088/1126-6708/2008/02/064}}.

\bibitem[BFM18]{BershteinFeiginMerzon2015}
M.~Bershtein, B.~Feigin, and G.~Merzon.
\newblock Plane partitions with a ``pit'': generating functions and
  representation theory.
\newblock {\em Selecta Math. (N.S.)}, 24(1):21--62, 2018.
\newblock \href {https://arxiv.org/abs/1512.08779} {\path{arXiv:1512.08779}},
  \href {https://doi.org/10.1007/s00029-018-0389-z}
  {\path{doi:10.1007/s00029-018-0389-z}}.

\bibitem[BFMT03]{BruzzoFucitoMoralesTanzini2002}
Ugo Bruzzo, Francesco Fucito, Jose~F. Morales, and Alessandro Tanzini.
\newblock Multi-instanton calculus and equivariant cohomology.
\newblock {\em JHEP}, 05:054, 2003.
\newblock \href {https://arxiv.org/abs/hep-th/0211108}
  {\path{arXiv:hep-th/0211108}}, \href
  {https://doi.org/10.1088/1126-6708/2003/05/054}
  {\path{doi:10.1088/1126-6708/2003/05/054}}.

\bibitem[BGT24]{BeccariaGiombiTseytlin2023}
Matteo Beccaria, Simone Giombi, and Arkady~A. Tseytlin.
\newblock {(2,0) theory on S5 {\texttimes} S1 and quantum M2 branes}.
\newblock {\em Nucl. Phys. B}, 998:116400, 2024.
\newblock \href {https://arxiv.org/abs/2309.10786} {\path{arXiv:2309.10786}},
  \href {https://doi.org/10.1016/j.nuclphysb.2023.116400}
  {\path{doi:10.1016/j.nuclphysb.2023.116400}}.

\bibitem[BHP16]{BuicanHaylingPapageorgakis2016}
Matthew Buican, Joseph Hayling, and Constantinos Papageorgakis.
\newblock Aspects of superconformal multiplets in {D}>4.
\newblock {\em JHEP}, 11:091, 2016.
\newblock \href {https://arxiv.org/abs/1606.00810} {\path{arXiv:1606.00810}},
  \href {https://doi.org/10.1007/JHEP11(2016)091}
  {\path{doi:10.1007/JHEP11(2016)091}}.

\bibitem[BK15]{BullimoreKim2014}
Mathew Bullimore and Hee-Cheol Kim.
\newblock The superconformal index of the (2,0) theory with defects.
\newblock {\em JHEP}, 05:048, 2015.
\newblock \href {https://arxiv.org/abs/1412.3872} {\path{arXiv:1412.3872}},
  \href {https://doi.org/10.1007/JHEP05(2015)048}
  {\path{doi:10.1007/JHEP05(2015)048}}.

\bibitem[BM26a]{BullimoreMouland2026II}
Mathew Bullimore and Rishi Mouland.
\newblock {The Exact M5-brane Index II: Giant Gravitons and Enumerative
  Geometry}.
\newblock to appear, 2026.

\bibitem[BM26b]{BullimoreMouland2026S}
Mathew Bullimore and Rishi Mouland.
\newblock {The Exact M5-brane Superconformal Index}.
\newblock to appear, 2026.

\bibitem[Bri88]{Brion1988}
Michel Brion.
\newblock Points entiers dans les poly\`edres convexes.
\newblock {\em Ann. Sci. \'Ecole Norm. Sup. (4)}, 21(4):653--663, 1988.
\newblock \href {https://doi.org/10.24033/asens.1572}
  {\path{doi:10.24033/asens.1572}}.

\bibitem[BRvR15]{BeemRastellivanRees2014}
Christopher Beem, Leonardo Rastelli, and Balt~C. van Rees.
\newblock {$\mathcal{W}$} symmetry in six dimensions.
\newblock {\em JHEP}, 05:017, 2015.
\newblock \href {https://arxiv.org/abs/1404.1079} {\path{arXiv:1404.1079}},
  \href {https://doi.org/10.1007/JHEP05(2015)017}
  {\path{doi:10.1007/JHEP05(2015)017}}.

\bibitem[BV99]{BrionVergne1999}
Michel Brion and Mich{\`e}le Vergne.
\newblock Arrangements of hyperplanes {I}: rational functions and
  {J}effrey--{K}irwan residue.
\newblock {\em Ann. Sci. \'Ecole Norm. Sup.}, 32:715--741, 1999.
\newblock \href {https://arxiv.org/abs/math/9903178}
  {\path{arXiv:math/9903178}}.

\bibitem[CDHL11]{ChenDoreyHollowoodLee2011}
Heng-Yu Chen, Nick Dorey, Timothy~J. Hollowood, and Sungjay Lee.
\newblock A new 2d/4d duality via integrability.
\newblock {\em JHEP}, 09:040, 2011.
\newblock \href {https://arxiv.org/abs/1104.3021} {\path{arXiv:1104.3021}},
  \href {https://doi.org/10.1007/JHEP09(2011)040}
  {\path{doi:10.1007/JHEP09(2011)040}}.

\bibitem[CDI19]{CordovaDumitrescuIntriligator2016}
Clay C{\'o}rdova, Thomas~T. Dumitrescu, and Kenneth Intriligator.
\newblock Multiplets of superconformal symmetry in diverse dimensions.
\newblock {\em JHEP}, 03:163, 2019.
\newblock \href {https://arxiv.org/abs/1612.00809} {\path{arXiv:1612.00809}},
  \href {https://doi.org/10.1007/JHEP03(2019)163}
  {\path{doi:10.1007/JHEP03(2019)163}}.

\bibitem[CDM{\etalchar{+}}26]{ChenDoreyMoriyamaMoulandSanli2026}
Heng-Yu Chen, Nick Dorey, Sanefumi Moriyama, Rishi Mouland, and Canberk Sanli.
\newblock {An M2/M5 duality from the giant graviton expansion}.
\newblock {\em JHEP}, 07:025, 2026.
\newblock \href {https://arxiv.org/abs/2601.17114} {\path{arXiv:2601.17114}},
  \href {https://doi.org/10.1007/JHEP07(2026)025}
  {\path{doi:10.1007/JHEP07(2026)025}}.

\bibitem[CJ17]{CordovaJafferis2016}
Clay Cordova and Daniel~L. Jafferis.
\newblock {Toda Theory From Six Dimensions}.
\newblock {\em JHEP}, 12:106, 2017.
\newblock \href {https://arxiv.org/abs/1605.03997} {\path{arXiv:1605.03997}},
  \href {https://doi.org/10.1007/JHEP12(2017)106}
  {\path{doi:10.1007/JHEP12(2017)106}}.

\bibitem[CKKN26]{ChoiKimKimNahmgoong2018}
Sunjin Choi, Joonho Kim, Seok Kim, and June Nahmgoong.
\newblock Large {AdS} black holes from {QFT}.
\newblock {\em J. Korean Phys. Soc.}, 89:697--729, 2026.
\newblock \href {https://arxiv.org/abs/1810.12067} {\path{arXiv:1810.12067}},
  \href {https://doi.org/10.1007/s40042-026-01671-z}
  {\path{doi:10.1007/s40042-026-01671-z}}.

\bibitem[CNO14]{CarlssonNekrasovOkounkov2013}
Erik Carlsson, Nikita Nekrasov, and Andrei Okounkov.
\newblock Five dimensional gauge theories and vertex operators.
\newblock {\em Moscow Math. J.}, 14:39--61, 2014.
\newblock \href {https://arxiv.org/abs/1308.2465} {\path{arXiv:1308.2465}},
  \href {https://doi.org/10.17323/1609-4514-2014-14-1-39-61}
  {\path{doi:10.17323/1609-4514-2014-14-1-39-61}}.

\bibitem[CO12]{CarlssonOkounkov2008}
Erik Carlsson and Andrei Okounkov.
\newblock Exts and vertex operators.
\newblock {\em Duke Math. J.}, 161(9):1797--1815, 2012.
\newblock \href {https://arxiv.org/abs/0801.2565} {\path{arXiv:0801.2565}},
  \href {https://doi.org/10.1215/00127094-1593380}
  {\path{doi:10.1215/00127094-1593380}}.

\bibitem[DLH11]{DoreyHollowoodLee2011}
Nick Dorey, Sungjay Lee, and Timothy~J. Hollowood.
\newblock {Quantization of Integrable Systems and a 2d/4d Duality}.
\newblock {\em JHEP}, 10:077, 2011.
\newblock \href {https://arxiv.org/abs/1103.5726} {\path{arXiv:1103.5726}},
  \href {https://doi.org/10.1007/JHEP10(2011)077}
  {\path{doi:10.1007/JHEP10(2011)077}}.

\bibitem[DM24]{DoreyMouland2023}
Nick Dorey and Rishi Mouland.
\newblock {Conformal quantum mechanics, holomorphic factorisation, and
  ultra-spinning black holes}.
\newblock {\em JHEP}, 02:086, 2024.
\newblock \href {https://arxiv.org/abs/2302.14850} {\path{arXiv:2302.14850}},
  \href {https://doi.org/10.1007/JHEP02(2024)086}
  {\path{doi:10.1007/JHEP02(2024)086}}.

\bibitem[Dou11]{Douglas2010}
Michael~R. Douglas.
\newblock On {$D=5$} super {Y}ang--{M}ills theory and (2,0) theory.
\newblock {\em JHEP}, 02:011, 2011.
\newblock \href {https://arxiv.org/abs/1012.2880} {\path{arXiv:1012.2880}},
  \href {https://doi.org/10.1007/JHEP02(2011)011}
  {\path{doi:10.1007/JHEP02(2011)011}}.

\bibitem[FJMM12]{FeiginJimboMiwaMukhin2011}
B.~Feigin, M.~Jimbo, T.~Miwa, and E.~Mukhin.
\newblock Quantum toroidal $\mathfrak{gl}_1$ algebra: plane partitions.
\newblock {\em Kyoto J. Math.}, 52(3):621--659, 2012.
\newblock \href {https://arxiv.org/abs/1110.5310} {\path{arXiv:1110.5310}},
  \href {https://doi.org/10.1215/21562261-1625217}
  {\path{doi:10.1215/21562261-1625217}}.

\bibitem[FP03]{FlumePoghossian2002}
R.~Flume and R.~Poghossian.
\newblock An algorithm for the microscopic evaluation of the coefficients of
  the {S}eiberg--{W}itten prepotential.
\newblock {\em Int. J. Mod. Phys. A}, 18:2541, 2003.
\newblock \href {https://arxiv.org/abs/hep-th/0208176}
  {\path{arXiv:hep-th/0208176}}, \href
  {https://doi.org/10.1142/S0217751X03013685}
  {\path{doi:10.1142/S0217751X03013685}}.

\bibitem[FV00]{FelderVarchenko2000}
Giovanni Felder and Alexander Varchenko.
\newblock {The Elliptic Gamma Function and SL(3,~Z){\ensuremath{\ltimes}}Z3}.
\newblock {\em Adv. Math.}, 156(1):44--76, 2000.
\newblock \href {https://arxiv.org/abs/math/9907061}
  {\path{arXiv:math/9907061}}, \href {https://doi.org/10.1006/aima.2000.1951}
  {\path{doi:10.1006/aima.2000.1951}}.

\bibitem[GK20]{GoettscheKool2017}
Lothar G{\"o}ttsche and Martijn Kool.
\newblock {Virtual Refinements of the Vafa{\textendash}Witten Formula}.
\newblock {\em Commun. Math. Phys.}, 376(1):1--49, 2020.
\newblock \href {https://arxiv.org/abs/1703.07196} {\path{arXiv:1703.07196}},
  \href {https://doi.org/10.1007/s00220-020-03748-7}
  {\path{doi:10.1007/s00220-020-03748-7}}.

\bibitem[GL24]{GaiottoLee2021}
Davide Gaiotto and Ji~Hoon Lee.
\newblock {The giant graviton expansion}.
\newblock {\em JHEP}, 08:025, 2024.
\newblock \href {https://arxiv.org/abs/2109.02545} {\path{arXiv:2109.02545}},
  \href {https://doi.org/10.1007/JHEP08(2024)025}
  {\path{doi:10.1007/JHEP08(2024)025}}.

\bibitem[GR19]{GaiottoRapcak2017}
Davide Gaiotto and Miroslav Rap{\v c}{\'a}k.
\newblock Vertex algebras at the corner.
\newblock {\em JHEP}, 01:160, 2019.
\newblock \href {https://arxiv.org/abs/1703.00982} {\path{arXiv:1703.00982}},
  \href {https://doi.org/10.1007/JHEP01(2019)160}
  {\path{doi:10.1007/JHEP01(2019)160}}.

\bibitem[GRR13]{GaiottoRastelliRazamat2012}
Davide Gaiotto, Leonardo Rastelli, and Shlomo~S. Razamat.
\newblock Bootstrapping the superconformal index with surface defects.
\newblock {\em JHEP}, 01:022, 2013.
\newblock \href {https://arxiv.org/abs/1207.3577} {\path{arXiv:1207.3577}},
  \href {https://doi.org/10.1007/JHEP01(2013)022}
  {\path{doi:10.1007/JHEP01(2013)022}}.

\bibitem[GSY20a]{GholampourSheshmaniYau2017a}
Amin Gholampour, Artan Sheshmani, and Shing-Tung Yau.
\newblock Localized {D}onaldson--{T}homas theory of surfaces.
\newblock {\em Amer. J. Math.}, 142(2):405, 2020.
\newblock \href {https://arxiv.org/abs/1701.08902} {\path{arXiv:1701.08902}},
  \href {https://doi.org/10.1353/ajm.2020.0011}
  {\path{doi:10.1353/ajm.2020.0011}}.

\bibitem[GSY20b]{GholampourSheshmaniYau2017}
Amin Gholampour, Artan Sheshmani, and Shing-Tung Yau.
\newblock Nested {H}ilbert schemes on surfaces: virtual fundamental class.
\newblock {\em Adv. Math.}, 365:107046, 2020.
\newblock \href {https://arxiv.org/abs/1701.08899} {\path{arXiv:1701.08899}},
  \href {https://doi.org/10.1016/j.aim.2020.107046}
  {\path{doi:10.1016/j.aim.2020.107046}}.

\bibitem[GT20a]{GholampourThomas2017}
Amin Gholampour and Richard~P. Thomas.
\newblock Degeneracy loci, virtual cycles and nested {H}ilbert schemes {I}.
\newblock {\em Tunisian J. Math.}, 2:633--665, 2020.
\newblock \href {https://arxiv.org/abs/1709.06105} {\path{arXiv:1709.06105}},
  \href {https://doi.org/10.2140/tunis.2020.2.633}
  {\path{doi:10.2140/tunis.2020.2.633}}.

\bibitem[GT20b]{GholampourThomas2019}
Amin Gholampour and Richard~P. Thomas.
\newblock Degeneracy loci, virtual cycles and nested {H}ilbert schemes {II}.
\newblock {\em Compos. Math.}, 156:1623--1663, 2020.
\newblock \href {https://arxiv.org/abs/1902.04128} {\path{arXiv:1902.04128}},
  \href {https://doi.org/10.1112/S0010437X20007290}
  {\path{doi:10.1112/S0010437X20007290}}.

\bibitem[GW09]{GaiottoWitten2008}
Davide Gaiotto and Edward Witten.
\newblock {Supersymmetric Boundary Conditions in N=4 Super Yang-Mills Theory}.
\newblock {\em J. Statist. Phys.}, 135:789--855, 2009.
\newblock \href {https://arxiv.org/abs/0804.2902} {\path{arXiv:0804.2902}},
  \href {https://doi.org/10.1007/s10955-009-9687-3}
  {\path{doi:10.1007/s10955-009-9687-3}}.

\bibitem[HIK{\etalchar{+}}15]{HaghighatIqbalKozcazLockhartVafa2013}
Babak Haghighat, Amer Iqbal, Can Koz{\c{c}}az, Guglielmo Lockhart, and Cumrun
  Vafa.
\newblock {M}-strings.
\newblock {\em Commun. Math. Phys.}, 334:779--842, 2015.
\newblock \href {https://arxiv.org/abs/1305.6322} {\path{arXiv:1305.6322}},
  \href {https://doi.org/10.1007/s00220-014-2139-1}
  {\path{doi:10.1007/s00220-014-2139-1}}.

\bibitem[HIV08]{HollowoodIqbalVafa2003}
Timothy~J. Hollowood, Amer Iqbal, and Cumrun Vafa.
\newblock Matrix models, geometric engineering and elliptic genera.
\newblock {\em JHEP}, 03:069, 2008.
\newblock \href {https://arxiv.org/abs/hep-th/0310272}
  {\path{arXiv:hep-th/0310272}}, \href
  {https://doi.org/10.1088/1126-6708/2008/03/069}
  {\path{doi:10.1088/1126-6708/2008/03/069}}.

\bibitem[HM19]{HaradaMatsuo2018}
Koichi Harada and Yutaka Matsuo.
\newblock Plane partition realization of (web of) {W}-algebra minimal models.
\newblock {\em JHEP}, 02:050, 2019.
\newblock \href {https://arxiv.org/abs/1810.08512} {\path{arXiv:1810.08512}},
  \href {https://doi.org/10.1007/JHEP02(2019)050}
  {\path{doi:10.1007/JHEP02(2019)050}}.

\bibitem[HNO24]{HayashiNosakaOkazaki2024}
Hirotaka Hayashi, Tomoki Nosaka, and Tadashi Okazaki.
\newblock {M2-M5} giant graviton expansions.
\newblock {\em JHEP}, 12:109, 2024.
\newblock \href {https://arxiv.org/abs/2409.13239} {\path{arXiv:2409.13239}},
  \href {https://doi.org/10.1007/JHEP12(2024)109}
  {\path{doi:10.1007/JHEP12(2024)109}}.

\bibitem[Ima22]{Imamura2022}
Yosuke Imamura.
\newblock {Analytic continuation for giant gravitons}.
\newblock {\em PTEP}, 2022(10):103B02, 2022.
\newblock \href {https://arxiv.org/abs/2205.14615} {\path{arXiv:2205.14615}},
  \href {https://doi.org/10.1093/ptep/ptac127}
  {\path{doi:10.1093/ptep/ptac127}}.

\bibitem[KK13]{KimKim2012}
Hee-Cheol Kim and Seok Kim.
\newblock {M5}-branes from gauge theories on the 5-sphere.
\newblock {\em JHEP}, 05:144, 2013.
\newblock \href {https://arxiv.org/abs/1206.6339} {\path{arXiv:1206.6339}},
  \href {https://doi.org/10.1007/JHEP05(2013)144}
  {\path{doi:10.1007/JHEP05(2013)144}}.

\bibitem[KKK{\etalchar{+}}11]{KimKimKohLeeLee2011}
Hee-Cheol Kim, Seok Kim, Eunkyung Koh, Kimyeong Lee, and Sungjay Lee.
\newblock {On instantons as Kaluza-Klein modes of M5-branes}.
\newblock {\em JHEP}, 12:031, 2011.
\newblock \href {https://arxiv.org/abs/1110.2175} {\path{arXiv:1110.2175}},
  \href {https://doi.org/10.1007/JHEP12(2011)031}
  {\path{doi:10.1007/JHEP12(2011)031}}.

\bibitem[KKK12]{KimKimKim2012}
Hee-Cheol Kim, Joonho Kim, and Seok Kim.
\newblock Instantons on the 5-sphere and {M5}-branes, 2012.
\newblock \href {https://arxiv.org/abs/1211.0144} {\path{arXiv:1211.0144}}.

\bibitem[KKKL13]{KimKimKimLee2013}
Hee-Cheol Kim, Seok Kim, Sung-Soo Kim, and Kimyeong Lee.
\newblock The general {M5}-brane superconformal index, 2013.
\newblock \href {https://arxiv.org/abs/1307.7660} {\path{arXiv:1307.7660}}.

\bibitem[KL13]{KimLee2012}
Hee-Cheol Kim and Kimyeong Lee.
\newblock {Supersymmetric M5 Brane Theories on R x CP2}.
\newblock {\em JHEP}, 07:072, 2013.
\newblock \href {https://arxiv.org/abs/1210.0853} {\path{arXiv:1210.0853}},
  \href {https://doi.org/10.1007/JHEP07(2013)072}
  {\path{doi:10.1007/JHEP07(2013)072}}.

\bibitem[KN17]{KimNahmgoong2017}
Seok Kim and June Nahmgoong.
\newblock {Asymptotic M5-brane entropy from S-duality}.
\newblock {\em JHEP}, 12:120, 2017.
\newblock \href {https://arxiv.org/abs/1702.04058} {\path{arXiv:1702.04058}},
  \href {https://doi.org/10.1007/JHEP12(2017)120}
  {\path{doi:10.1007/JHEP12(2017)120}}.

\bibitem[KN24]{KimuraNoshita2023}
Taro Kimura and Go~Noshita.
\newblock {Gauge origami and quiver W-algebras}.
\newblock {\em JHEP}, 05:208, 2024.
\newblock \href {https://arxiv.org/abs/2310.08545} {\path{arXiv:2310.08545}},
  \href {https://doi.org/10.1007/JHEP05(2024)208}
  {\path{doi:10.1007/JHEP05(2024)208}}.

\bibitem[Kos59]{Kostant1959}
Bertram Kostant.
\newblock The principal three-dimensional subgroup and the {B}etti numbers of a
  complex simple {L}ie group.
\newblock {\em Amer. J. Math.}, 81:973--1032, 1959.
\newblock \href {https://doi.org/10.2307/2372999} {\path{doi:10.2307/2372999}}.

\bibitem[Laa20]{Laarakker2018}
Ties Laarakker.
\newblock {Monopole contributions to refined Vafa{\textendash}Witten
  invariants}.
\newblock {\em Geom. Topol.}, 24(6):2781--2828, 2020.
\newblock \href {https://arxiv.org/abs/1810.00385} {\path{arXiv:1810.00385}},
  \href {https://doi.org/10.2140/gt.2020.24.2781}
  {\path{doi:10.2140/gt.2020.24.2781}}.

\bibitem[LBP90]{LeBruynProcesi1990}
Lieven Le~Bruyn and Claudio Procesi.
\newblock Semisimple representations of quivers.
\newblock {\em Trans. Amer. Math. Soc.}, 317(2):585--598, 1990.
\newblock \href {https://doi.org/10.1090/S0002-9947-1990-0958897-0}
  {\path{doi:10.1090/S0002-9947-1990-0958897-0}}.

\bibitem[LN21]{LeeNahmgoong2020}
Kimyeong Lee and June Nahmgoong.
\newblock Cardy limits of {6d} superconformal theories.
\newblock {\em JHEP}, 05:118, 2021.
\newblock \href {https://arxiv.org/abs/2006.10294} {\path{arXiv:2006.10294}},
  \href {https://doi.org/10.1007/JHEP05(2021)118}
  {\path{doi:10.1007/JHEP05(2021)118}}.

\bibitem[LPSS11]{LambertPapageorgakisSchmidtSommerfeld2010}
N.~Lambert, C.~Papageorgakis, and M.~Schmidt-Sommerfeld.
\newblock {M5}-branes, {D4}-branes and quantum {5D} super-{Y}ang--{M}ills.
\newblock {\em JHEP}, 01:083, 2011.
\newblock \href {https://arxiv.org/abs/1012.2882} {\path{arXiv:1012.2882}},
  \href {https://doi.org/10.1007/JHEP01(2011)083}
  {\path{doi:10.1007/JHEP01(2011)083}}.

\bibitem[Lus98]{Lusztig1998}
George Lusztig.
\newblock On quiver varieties.
\newblock {\em Adv. Math.}, 136(1):141--182, 1998.
\newblock \href {https://doi.org/10.1006/aima.1998.1729}
  {\path{doi:10.1006/aima.1998.1729}}.

\bibitem[LV18]{LockhartVafa2012}
Guglielmo Lockhart and Cumrun Vafa.
\newblock Superconformal partition functions and non-perturbative topological
  strings.
\newblock {\em JHEP}, 10:051, 2018.
\newblock \href {https://arxiv.org/abs/1210.5909} {\path{arXiv:1210.5909}},
  \href {https://doi.org/10.1007/JHEP10(2018)051}
  {\path{doi:10.1007/JHEP10(2018)051}}.

\bibitem[LvL24]{LeiVanLeuven2024}
Yang Lei and Sam van Leuven.
\newblock {Modularity in d {\ensuremath{>}} 2 free conformal field theory}.
\newblock {\em JHEP}, 11:023, 2024.
\newblock \href {https://arxiv.org/abs/2406.01567} {\path{arXiv:2406.01567}},
  \href {https://doi.org/10.1007/JHEP11(2024)023}
  {\path{doi:10.1007/JHEP11(2024)023}}.

\bibitem[Mac16]{MacMahon1915}
Percy~A. MacMahon.
\newblock {\em Combinatory Analysis}.
\newblock Cambridge University Press, 1915--1916.

\bibitem[MNOP06]{MaulikNekrasovOkounkovPandharipande2006}
Davesh Maulik, Nikita Nekrasov, Andrei Okounkov, and Rahul Pandharipande.
\newblock {G}romov--{W}itten theory and {D}onaldson--{T}homas theory, {I}.
\newblock {\em Compos. Math.}, 142:1263--1285, 2006.
\newblock \href {https://arxiv.org/abs/math/0312059}
  {\path{arXiv:math/0312059}}, \href
  {https://doi.org/10.1112/S0010437X06002302}
  {\path{doi:10.1112/S0010437X06002302}}.

\bibitem[MO19]{MaulikOkounkov2012}
Davesh Maulik and Andrei Okounkov.
\newblock Quantum groups and quantum cohomology.
\newblock {\em Ast\'erisque}, 408:1--212, 2019.
\newblock \href {https://arxiv.org/abs/1211.1287} {\path{arXiv:1211.1287}},
  \href {https://doi.org/10.24033/ast.1074} {\path{doi:10.24033/ast.1074}}.

\bibitem[MW13]{MazzeoWitten2013}
Rafe Mazzeo and Edward Witten.
\newblock {The Nahm Pole Boundary Condition}, 11 2013.
\newblock \href {https://arxiv.org/abs/1311.3167} {\path{arXiv:1311.3167}}.

\bibitem[Nah21]{Nahmgoong2019}
June Nahmgoong.
\newblock {6d} superconformal {C}ardy formulas.
\newblock {\em JHEP}, 02:092, 2021.
\newblock \href {https://arxiv.org/abs/1907.12582} {\path{arXiv:1907.12582}},
  \href {https://doi.org/10.1007/JHEP02(2021)092}
  {\path{doi:10.1007/JHEP02(2021)092}}.

\bibitem[Nak99]{Nakajima1999}
Hiraku Nakajima.
\newblock {\em Lectures on {H}ilbert Schemes of Points on Surfaces}, volume~18
  of {\em University Lecture Series}.
\newblock Amer. Math. Soc., Providence, RI, 1999.
\newblock \href {https://doi.org/10.1090/ulect/018}
  {\path{doi:10.1090/ulect/018}}.

\bibitem[Nar04]{Narukawa2004}
Atsushi Narukawa.
\newblock The modular properties and the integral representations of the
  multiple elliptic gamma functions.
\newblock {\em Adv. Math.}, 189(2):247--267, 2004.
\newblock \href {https://arxiv.org/abs/math/0306164}
  {\path{arXiv:math/0306164}}, \href
  {https://doi.org/10.1016/j.aim.2003.11.009}
  {\path{doi:10.1016/j.aim.2003.11.009}}.

\bibitem[Nek05]{Nekrasov2005}
Nikita Nekrasov.
\newblock {\`A} la recherche de la {M}-th{\'e}orie perdue. {Z}-theory: chasing
  m/f theory.
\newblock {\em C. R. Phys.}, 6(2):261--269, 2005.
\newblock \href {https://arxiv.org/abs/hep-th/0412021}
  {\path{arXiv:hep-th/0412021}}, \href
  {https://doi.org/10.1016/j.crhy.2004.12.011}
  {\path{doi:10.1016/j.crhy.2004.12.011}}.

\bibitem[NO16]{NekrasovOkounkov2014}
Nikita Nekrasov and Andrei Okounkov.
\newblock Membranes and sheaves.
\newblock {\em Algebr. Geom.}, 3:320--369, 2016.
\newblock \href {https://arxiv.org/abs/1404.2323} {\path{arXiv:1404.2323}},
  \href {https://doi.org/10.14231/AG-2016-015}
  {\path{doi:10.14231/AG-2016-015}}.

\bibitem[NY03]{NakajimaYoshioka2003a}
Hiraku Nakajima and Kota Yoshioka.
\newblock {Lectures on instanton counting}.
\newblock In {\em {CRM Workshop on Algebraic Structures and Moduli Spaces}}, 11
  2003.
\newblock \href {https://arxiv.org/abs/math/0311058}
  {\path{arXiv:math/0311058}}.

\bibitem[NY05]{NakajimaYoshioka2003}
Hiraku Nakajima and K{\={o}}ta Yoshioka.
\newblock Instanton counting on blowup. {I}. 4-dimensional pure gauge theory.
\newblock {\em Invent. Math.}, 162:313--355, 2005.
\newblock \href {https://arxiv.org/abs/math/0306198}
  {\path{arXiv:math/0306198}}, \href
  {https://doi.org/10.1007/s00222-005-0444-1}
  {\path{doi:10.1007/s00222-005-0444-1}}.

\bibitem[Oko17]{Okounkov2015}
Andrei Okounkov.
\newblock Lectures on {K}-theoretic computations in enumerative geometry.
\newblock In {\em Geometry of Moduli Spaces and Representation Theory},
  volume~24 of {\em IAS/Park City Math. Ser.}, pages 251--380. Amer. Math.
  Soc., Providence, RI, 2017.
\newblock \href {https://arxiv.org/abs/1512.07363} {\path{arXiv:1512.07363}},
  \href {https://doi.org/10.1090/pcms/024/05} {\path{doi:10.1090/pcms/024/05}}.

\bibitem[Pro16]{Prochazka2015}
Tom{\'a}{\v s} Proch{\'a}zka.
\newblock {W}-symmetry, topological vertex and affine {Y}angian.
\newblock {\em JHEP}, 10:077, 2016.
\newblock \href {https://arxiv.org/abs/1512.07178} {\path{arXiv:1512.07178}},
  \href {https://doi.org/10.1007/JHEP10(2016)077}
  {\path{doi:10.1007/JHEP10(2016)077}}.

\bibitem[Sta99]{StanleyEC2}
Richard~P. Stanley.
\newblock {\em Enumerative Combinatorics, Volume 2}, volume~62 of {\em
  Cambridge Studies in Advanced Mathematics}.
\newblock Cambridge University Press, first edition, 1999.

\bibitem[SV13]{SchiffmannVasserot2012}
Olivier Schiffmann and Eric Vasserot.
\newblock Cherednik algebras, {W}-algebras and the equivariant cohomology of
  the moduli space of instantons on {$\mathbb A^2$}.
\newblock {\em Publ. Math. Inst. Hautes \'Etudes Sci.}, 118:213--342, 2013.
\newblock \href {https://arxiv.org/abs/1202.2756} {\path{arXiv:1202.2756}},
  \href {https://doi.org/10.1007/s10240-013-0052-3}
  {\path{doi:10.1007/s10240-013-0052-3}}.

\bibitem[Tho20]{Thomas2018}
Richard~P. Thomas.
\newblock Equivariant {K}-theory and refined {V}afa--{W}itten invariants.
\newblock {\em Commun. Math. Phys.}, 378:1451--1500, 2020.
\newblock \href {https://arxiv.org/abs/1810.00078} {\path{arXiv:1810.00078}},
  \href {https://doi.org/10.1007/s00220-020-03821-1}
  {\path{doi:10.1007/s00220-020-03821-1}}.

\bibitem[Wit12]{Witten2011}
Edward Witten.
\newblock Fivebranes and knots.
\newblock {\em Quantum Topol.}, 3:1--137, 2012.
\newblock \href {https://arxiv.org/abs/1101.3216} {\path{arXiv:1101.3216}},
  \href {https://doi.org/10.4171/QT/26} {\path{doi:10.4171/QT/26}}.

\end{thebibliography}

\end{document}